\documentclass[
  master,
  american
]{ThesisPUC}

\usepackage[nointegrals]{wasysym}

\usepackage[T1]{fontenc}
  \usepackage{tabularx}
  \usepackage{multirow}
  \usepackage{multicol}
  \usepackage{colortbl}
  \usepackage[%
    dvipsnames,
    svgnames,
    x11names,
    fixpdftex
  ]{xcolor}
  \usepackage{numprint}
  \usepackage{textcomp}
  \usepackage{booktabs}
  \usepackage{amsmath}
  \usepackage{enumitem}
  \usepackage{amssymb}
  \usepackage{textcomp}
\usepackage{multirow}
\usepackage{bussproofs}
\usepackage{amssymb}
\usepackage{latexsym}
\usepackage{amsmath}
\usepackage{ragged2e}

\newenvironment{bprooftree}
  {\leavevmode\hbox\bgroup}
  {\DisplayProof\egroup}

\npthousandsep{.}
\npdecimalsign{,}

\newcolumntype{L}{>{\raggedright \arraybackslash}X}
\newcolumntype{R}{>{\raggedleft \arraybackslash}X}
\newcolumntype{C}{>{\centering \arraybackslash}X}
\newcolumntype{M}[1]{>{\centering\hspace{0pt}}m{#1}}

\usecolour{false}

\author{Victor Luis Barroso Nascimento }
\authorR{Nascimento, Victor Luis Barroso}

\advisor{Luiz Carlos Pinheiro Dias Pereira}{Prof.}
\advisorR{Pereira, Luiz Carlos P. D}

\title{Ecumenismo lógico}

\titleuk{Logical Ecumenism}

\day{13}
\month{April}
\year{2018}

\city{Rio de Janeiro}
\CDD{100}
\department{Philosophy}
\year{2018}
\program{Philosophy}
\school{Center of Theology and Humanities}
\university{Pontifical Catholic University of Rio de Janeiro}
\uni{PUC-Rio}

\jury{%
  \jurymember{Edward Hermann Haeusler}{Prof.}
    {Department of Computer Science}{Pontifical Catholic University of Rio de Janeiro}
  \jurymember{Bruno Lopes Vieira}{Prof.}
    {Department of Computer Science}{Fluminente Federal University}
  \jurymember{Jefferson de Barros Santos}{Prof.}
    {Department of Computer Science}{Getúlio Vargas Foundation}
  \schoolhead{Monah Winograd}{Profa.}
}

\resume{%
Bachelor of Law from the Rio de Janeiro State University (UERJ). Currently a legal practitioner; however, his academic production covers other areas. Currently focused on the study of Mathematical Logic and Philosophy.}

\acknowledgment{%
  \noindent I thank my advisor, Luiz Carlos Pinheiro Dias Pereira, for the honor and privilege of being advised by one the few people I truly admire, both personally and intellectually.
  \bigskip

  \noindent I express my sincere gratitude to CNPQ and to PUC-Rio for their aid, which was crucial for the development of the present work.

  \bigskip
  
  \noindent Finally yet importantly, I thank Patricia de Carvalho Cezar Siqueira, the best companion and my greatest inspiration, who always supports me, encourages my studies and, when necessary, gives me the strength to carry on.

   \bigskip
  
  \noindent This master's dissertation was translated from the original in Portuguese by Patricia de Carvalho Cezar Siqueira.
  
}

\catalogprekeywords{%
  \catalogprekey{Filosofia}%
}


\keywordsuk{%
  \key{Logical ecumenism}%
  \key{Intuitionistic logic}%
  \key{Minimal logic}%
  \key{Classical logic}%
}

\abstract{%
A história recente da Lógica Matemática foi marcada por alguns conflitos entre diferentes correntes filosóficas, cada uma buscando contextualizar a atividade matemática a partir de seu próprio prisma analítico e, por meio disso, tentando conquistar para si mesma o pódio fundacional das Ciências Formais Tais discussões, perenes o bastante para ainda quedarem sem solução, foram fortemente impactadas pela apropriação semântica de alguns resultados técnicos obtidos no campo da teoria da prova, o que redefiniu a relação existente entre as abordagens clássica e intuicionista na matemática.  Neste contexto, a presente dissertação tem por finalidade realizar uma descrição da emergente literatura de propostas integrativas entre diferentes sistemas lógicos e matemáticos (apelidadas por Dag Prawitz de "ecumenismo lógico"), além de investigar alguns impactos que mudanças formais poderiam ocasionar nas concepções filosóficas de algumas teorias matemáticas. No capítulo introdutório, traçamos um panorama geral desta nova proposta ecumênica e analisamos com mais atenção o conflito entre as lógicas Clássica, Intuicionista e Minimal, considerado por muitos como um dos mais influentes na literatura contemporânea. No segundo capítulo, este trabalho fornece uma contribuição original para a literatura ao criar uma nova abordagem ecumênica, além de provar algumas equivalências no interior do sistema Clássico-Intuicionista recentemente criado por Prawitz e compará-lo com uma lógica que criamos usando esta nova abordagem. No terceiro capítulo, contribuímos tanto com a abordagem tradicional quanto com nossa abordagem original ao criar e comparar dua lógicas ecumênicas Minimal-Intuicionistas. Por fim, realizamos uma breve revisão do tímido estado da arte no último capítulo, oferecendo um novo esquema conceitual de interpretação dos sistemas ecumênicos e comentando alguns aspectos promissores do campo, que poderão vir a ser melhor trabalhados no futuro.
}

\abstractuk{%
  The recent history of Mathematical Logic was marked by some conficts between different philosophical positions, each trying to contextualize mathematical activity from its own analytical viewpoint and, with this, trying to conquer the foundational podium of the formal sciences for itself. Such discussions, lasting enough to remain without a solution, were strongly impacted by the semantical appropriation of some technical results obtained in the field of proof theory, which redefined the relation between the classical and intuitionistic approaches to mathematics. In this context, the present dissertation aims to describe the emergent literature about the integration of different logical and mathematical systems (nicknamed "logical ecumenism" by Dag Prawitz), in addition to investigating some impacts that those formal changes could have on the philosophical conceptions of some mathematical theories. In the introductory chapter, we have outlined a general overview of this new ecumenical proposal and analysed in greater depht the conflicts between Classical, Intuitionistic and Minimal logic, considered by many as one of the most influent on the contemporary literature. In the second chapter, this work provides an original contribution to the literature by creating a new ecumenical approach, in addition to proving some equivalencies within Prawitz's recently created Classical-Intuitionist system, and compares it with the logical system we have created using this new approach. In the third chapter, we contribute both to the traditional approach and our original approach by creating and comparing two Minimal-Intuitionist ecumenical logics. Finally, we briefly review the timid state of the art in the last chapter, offering a new conceptual framework for interpreting ecumenical systems, as well as commenting on some promising aspects of the field, which may be better analyzed in the future.}

\dedication{%
  To Patricia Cezar, the best companion and my greatest inspiration.
}

\epigraph{%
Once when there was a discussion about the arguments which
young people should hear from philosophers in order to master what
they are learning, Musonius said that rather than seeking many proofs
on each subject, we should seek practical and clear ones. It is not the
doctor who brings many drugs to sick people who deserves praise, he
said, but rather the one who helps them in a noteworthy manner with
the few drugs which he prescribes. The philosopher who teaches his
listeners with many proofs is not to be praised either, but rather the
one who guides them to where he wants them with a few.
}
\epigraphauthor{Musonius Rufus}
\epigraphbook{Musonius Rufus: Lectures and Sayings}

\begin{document}


\chapter{Introduction}

\section{Monism and Pluralism in Logic}

Since the foundation of the discipline in antiquity until at least the end of the last century, all systematized studies on the subject of logic focused almost exclusively on the formal system contemporarily called \textit{classical logic}. Throughout that time, academic productions involving logic were permeated by explicit or implicit intentions of favoring classical ways of reasoning and representation; there wasn't any point in adding the “classic” qualification as a distinguishing feature, since this system was generally regarded as the sole object of study in the field.
 
This hegemony, however, has recently ended with the emergence of new proposals which sought to point out flaws and inadequacies within the classical system. They also intended to use such flaws as arguments for the need of complementing classical logic with other formal systems or, in some instances, for its complete replacement by new formal systems through “revisionist” logical programs, which are usually based on philosophical conceptions somewhat conflicting with classical conceptions. And, although the classical system is currently still regarded as the prevalent one, those initial defying acts have given rise to a generalized debate on the purposes and nature of what is studied in the traditional field of “Logic”, whose alleged unity is questioned by this new world of multiple formal systems.

Due to scattered criticism, providing a full analysis of all the controversial aspects of this debate is a truly challenging endeavor. Despite that, the various points of view can be categorized, overall, in two different perspectives: the \textit{monist} perspective and the \textit{pluralist} perspective. Monists believe there is only one “correct” or “appropriate” logical system, and argue that any other system incur in some error or is, somehow, inadequate. Pluralists, on the other hand, believe in the existence of at least two approaches that have some merit and deserve recognition, so that no single system can claim for itself the whole field of study.

We must consider the literal meaning of this definition in order to highlight that, although monism is often seen being employed in defense of the classical system, there is no necessary connection between monism and this traditionalist perspective. Monism consists in the absolutization of \textit{any} perspective in the logical context, and thus can be adopted by any philosophical current that tries to claim for itself the entirety of the logical object. \textit{A contrario sensu}, pluralism consists in rejecting this unitary absolutism in favor of relativism or, alternatively, in favor of some kind of multiple absolutism, in which the absolute value is now attributed to a select \textit{set} of systems. Hence, we must not confuse pluralism with \textit{relativism}, which consists in the (more radical) perspective of denying any kind of preponderance between different logical systems.

As such, those who believe classical logic holds the monopoly on truth are monists, but not every monist argues that classical logic is the one holding this monopoly. In the same way, every relativist is a pluralist, but not all pluralists are relativists. Relativists commit themselves to completely rejecting hierarchies among logical systems, whereas the remaining pluralists, who stand for somewhat broad oligopolistic perspectives, habitate a vast spectrum that separates both the monist extreme (heterogeneous, due to different monist perspectives) and the relativist extreme (homogeneous, since hierarchical nihilism is a necessary and sufficient condition to make the author fit in this perspective).

Additionally, Roy T. Cook provides us with the following clarification at the beginning of his article on the different forms of logical pluralism, indicating that there are even more nuances in the perspectives we have just described:

\begin{quote}
    
”Logical pluralism is the view that there is more than one ‘correct’, ‘best’, or ‘legitimate’
logic, while logical monism is the view that there is only one such logic. Of course, this
simple description is of little help until we know what a logic is, what the study of logics
is meant to accomplish, and what counts as being ‘correct’, ‘best’, or ‘legitimate’.”\cite[pg.~492]{1}
\end{quote}

Therefore, in addition to the divergences over which logic(s) should be on the top of the hierarchy established by monism and by non-relativist pluralism, the very criterion used to validate judgments of superiority is controversial, which in turn creates even more prominent divisions both between monism and pluralism and between the various arguments in favor of monism and pluralism. Two pluralists may conclude that a certain set of logics is the “correct” one through completely different and even self-excluding lines of reasoning, provided they adopt different value criteria or define the object and purposes of logic itself in different ways\footnote{A fair exposition of specific internal divergences in pluralism can be found on  \cite{2}.}.

The appearance of pluralist currents and logical systems that differ from the classical one managed to create a considerable rupture in the logical literature. There is an evident dispersion of approaches, and the number of logical systems currently being studied is increasing at such a high rate that drawing a picture of every new approach is an impossible task. Although classical logic is still widely used and retains a great fraction of its prestigious status, the growing interest in formal systems with peculiar characteristics – such as intuitionist logic, relevance logics, multivalued logics and paraconsistent logics – is engaging traditional lines of study in an increasing competition with new trends on the field.

Faced with these circumstances, some authors started to develop an interest in studying the differences and similarities among the many logical systems and, on a deeper level, comparing the very philosophical systems that often justify and underlie such systems. This catalyzed the appearance of new approaches that merge different philosophies and logical systems, which are integrated, compared, and jointly analyzed in a variety of ways. The specific approach we intend to develop and analyze in this thesis, \textit{logical ecumenism}, had its origins in this context.

\section{The ecumenic proposal}

Before explaining the meaning behind \textit{logical ecumenism} or the \textit{ecumenical approach to logic}, we need to make a slight reservation about the present status of this approach in the relevant literature.

Although the referred term has already been used in articles that clearly intend to explore ecumenical systems\footnote{ See \cite{3} and, more subtly, \cite[pg.~30]{4}}, a significant part of similar independently developed studies, which we shall consider an integral part of the ecumenical approach in our exposition, do not explicitly adopt the nomenclature we used here. As an example, we can mention Krauss's article \cite{5}, whose clear goal is to promote a “constructive refinement of classical sequent calculus”, and Dowek's article, which seeks to “provide constructive definitions of classical connectives and quantifiers”. The authors never use the term “ecumenism” to qualify their approaches.

For this reason, ecumenism must be seen not as a descriptor of distinct efforts under a common name, such as the defenses of pluralism and intuitionism in their many forms, but as a concept made to enclose a series of somewhat harmonic works that, directly or indirectly, come together to study the same object. Therefore, articles should be classified as ecumenical or non-ecumenical according to their object of study, not their philosophical affiliation or stated purpose.

In this regard, we can define ecumenical approach as the one whose goal is to define operators, formulae and/or other elements that integrate a certain formal system into another formal system, so as to allow elements from the first system to be incorporated in the second while allowing the elements of both systems to maintain some sort of interaction. Considering this, we can clearly notice how Krauss’ and Dowek’s works set objectives that are in alignment with the goals of logical ecumenism and, thus, must be considered as examples of ecumenical approaches in logic.

The emergence of logical pluralism and formal systems other than the classical, of course, had to precede the advent of logical ecumenism, since we cannot speak of integrating logical systems if there are not, at least, two logical systems that can be integrated. However, ecumenism brings some peculiar consequences on both pluralism and monism. If taken to its extremes, ecumenism may even put an end to the distinction between these two opposing positions.

If a monist approves of a logic that includes elements from other logical systems and, more importantly, starts defining these elements in its own terms, the referred monist will be compelled to recognize some kind of validity on the “deviant” system, since his own logic can give meaning to the constants, operators or inferences from other systems. The monist, at the risk of rejecting his own logic, would need to accept that the difference between one and another is purely conventional or purely linguistic. Furthermore, unless one goes on to say both logical systems are in fact a single one, he will be compelled to recognize some of the merits of the pluralist view of logic.

On the other hand, non-relativist pluralist positions will collapse into a monist position whenever the ecumenical approach may transform the many logical systems considered as “valid” by a certain pluralist current into a single logical system that can encompass all the commendable aspects of his selected logics. If the best traits of the multiple logics are contained in this new logic, the pluralist, at the risk of abandoning the favorable judgment his specific type of pluralism has given to the original systems, will be compelled to recognize that this unitary logic is a seemingly “correct” logic for every purpose. This results, of course, in the equalization of the pluralism initially adopted as a new specific kind of monism. 

If we take logical ecumenism to its extreme, it is conceivable that even the relativist pluralist proposal will collapse into a monist position, which might be accomplished through the creation of some kind of “universal ecumenical logic” or, simply, of a “universal logic”. A unified framework for every existing logic – or, more interestingly, for every conceivable formal system – would make this “system” contain all the formal systems, and anyone who defends the “correctness” or “legitimacy” of this unitary system would also be defending that every existing (or conceivable) logical system is also “correct” or “legitimate”. Such a position could paradoxically be seen as both monistic and relativistic\footnote{However, the very possibility of promoting something of the sort is called into question in the literature. In a critical analysis of other proposals that share the same pretensions, Jean-Yves Béziau  \cite[pgs.~1-2]{6}, defending his own “universalist proposal”, which argues that there would be a general theory encompassing every logical system and that would also not be a logical system in itself, states that:

“In fact, from the viewpoint of universal logic the existence of one universal logic is not even possible, and
this is a result that can easily be shown. One might thus say somehow
ironically the following: according to universal logic there is no universal
logic. 

Some people in some countries have always tried to elaborate a universal
system that would account for any sort of reasoning, or reasoning
as a whole. Aristotelian logic was depicted itself as a universal one. More
recently, first-order classical logic appeared to some as a universal system
accounting for mathematical reasoning as well as current one, that is, the
one used to buy your bread at the bakery.

But first-order classical logic was also criticized at length, whether
concerning its claim to describe mathematical reasoning or physical, computational,
current, philosophical ones, and the like. Many new logics were
further developed, namely: intuitionistic logic, combinatory logic, linear
logic, quantum logic, erotetic logic, modal logic, paraconsistent logic, polar
logic, relevant logic and so many others, all the more that each of these is often to be divided into a disparate multiplicity, as in the case of modal
logics.

Among advocates of these logics, some forcefully believe that their
own logic is the best one, that it explains everything, solves everything,
so that their logic is universal, as was formerly the case with Stanislaw
Lesniewski or, more recently, with Jean-Yves Girard and its linear logic,
Jaakko Hintikka and its IF logic, and, even more explicitly, Ross Brady
with its relevant logic he squarely dubbed a “universal logic”.

Such a view is not shared by people working in quantum logic, for
example; indeed, these only want to account for one particular reasoning
related to one particular area, without ever claiming that such is the reasoning
we are using or should use whenever we go at the bakery. Now is
such a view consistent? Are we entitled to say the following: to each area,
to each situation, its own logic, or even to each group of persons, to each
individual, its own logic. So there would be a logic of chemistry, logic of
clouds, logic of sex, logic of women, logic of dogs, the logic of Bouvard and
the logic of Pécuchet.

Actually, such a relativization of logic is equally absurd as the opposite
stance according to which only one logic could explain everything.
Obviously, there is also one intermediary situation according to which there
are neither only one nor thousand and one logics, but three or four: so is
the middle, not to say mediocre position of people who cut the cake into
three parts saying that there is the reasoning for formal sciences, on the one
hand, the reasoning for empirical sciences, on the other hand, and finally
the natural reasoning for daily life. Behind such a stance we see again the
old contradistinction between inductive logic and deductive logic.

The view of universal logic is that one plausibly can unify the large
kaleidoscopic variety of logics, while preserving their diversity. In the case of
universal logic, as opposed to those who support the view of one universal
logic, unity is entailed by diversity. Universal logic is not a logic but a
general theory of different logics. This general theory is no more a logic
itself than is meteorology a cloud.”}.

From a pragmatic point of view, the main advantage of the ecumenical approach is its apparent ability to instill specific qualities of certain logical systems into others. This allows us to create new logics that contain the qualities from the logical systems that were used as basis for their creation or, altenatively, to refine already existing systems (by adding new constants, for instance) so that they display qualities that belong to another.

In the specific context of mathematical logic, authors such as Prawitz \cite{7}, Pereira \cite{8}, Krauss \cite{5}, Girard \cite{9} and Dowek \cite{10} try to extend a few virtues of intuitionist and minimal logic to classical logic. Such virtues usually reside in the algorithmic character of constructive proofs, and in the subsequent utility of these proofs to Computer Science. These authors’ points of view, as well as the differences between their approaches, will be more carefully analyzed in the exposition of the state of the art, which will be done in the last chapter (subchapter 4.2)\footnote{Since the approaches that may be considered ecumenical are still scattered  in the literature, it seems more suitable we focus on exposing ecumenism itself, as well as a few specific contributions, before commenting and pointing out inter-relations between these works.}.

Before we start talking about specific ecumenical systems, however, we should also make a few considerations about criticism that is directed at pluralism in general, since the existence of a minimum of plurality in logic, as previously stated, may be seen as a condition of possibility for the very development of the ecumenical approach. In order to do that, we will focus the criticism formulated by Quine against the possibility of revising and redefining formal systems in logic, one of the few preeminent objections against the new tendencies of the literature.

\subsection{Quine's argument}

One of the main criticisms that may be drawn against proposals that imply some sort of revision or reinterpretation of logic is the one formulated by Quine. He claimed revisionist proposals are doomed to fail because, if we attribute new meanings to the logical constants of a certain system, we will only be creating \textit{new} logical constants with completely different meanings from the original ones (even if the notation used falsely induces us to believe they are the same constants), and not properly revising their original meanings. Thus, any attempt at \textit{revision} would inevitably become an act of \textit{creation}, which would make revisionism \textit{a priori} impossible.

Such criticism is developed in the following excerpt from the book “Philosophical Logic”:

\begin{quote}
“To turn to a popular extravaganza, what if someone were to reject the law of
non-contradication and so accept an occasional sentence and its negation
both as true? An answer one hears is that this would vitiate all science. Any
conjunction of the form 'p . -p'; logically implies every sentence whatever;
therefore acceptance of one sentence and its negation as true would commit us to accepting every
sentence as true, and thus forfeiting all distinction between true and false.

In answer to this answer, one hears that such a full-width trivialization could
perhaps be staved off by making compensatory adjustments to block this
indiscriminate deducibility of all sentences from an inconsistency. Perhaps, it
is suggested, we can so rig our new logic that it will isolate its contradictions
and contain them.

My view of this dialogue is that neither party knows what he is talking about.
They think they are talking about negation,'-', 'not'; but surely the notation
ceased to be recognizable as negation when they took to regarding some
conjunctions of the form 'p . -p' \ as true, and stopped regarding such
sentences as implying all others. Here evidently, is the deviant logician's
predicament: when he tries to deny the doctrine he only changes the subject.”\cite[pg.~81]{11}

\end{quote}

In our view, Quine is correct in his statement that the “revision” of the meaning of a logical constant, in these terms, would be equivalent to the creation of a new logical constant, which would necessarily be different from the former one. Nevertheless, the author also seems to be erroneously characterizing the debate proposed by revisionists, non-classical monists and pluralists, thus drifting away from the main point of the discussion.

Quine apparently contradicts himself when stating that the revisionist, due to his defense of a logical impossibility, is doomed to see his pretensions fail (“\textit{My view of this dialogue is that neither party knows what he is talking about} [...] \textit{Here evidently, is the deviant logician's
predicament: when he tries to deny the doctrine he only changes the subject}”), even while implying that the revisionist would be perfectly aware of the creative aspect of his proposal (\textit{“Perhaps, it
is suggested, we can so rig our \textbf{new logic} that it will isolate its contradictions
and contain them.” - emphasis added}). But, if the revisionist specifies that his proposal is giving rise to the creation of a new logical system (and not simply “re-signifying” a logic that already exists), would Quine’s exposition correctly display the stated controversy? What would be the practical significance of the observation that the revisionist would inadvertently be creating (not just revising), as long as he clarifies that a new logic would rise from this “revision”?

In a later passage of the same text, Quine seems to briefly recognize that such disagreements extrapolate the field of logic, and even admits that some objections made by revisionists might be reasonable:

\begin{quote}
“By the reasoning of a couple of pages back, whoever denies the law of excluded middle changes the subject. This is not to say that he is wrong in so doing. In repudiating 'p or -p' he is indeed giving up classical negation, or perhaps alternation, or both; and he may have his reasons.”\cite[pg.~83]{11}
\end{quote}

Despite that, while comparing classical logic to three-valued logics, Quine also seems to tantalize our considerations when he affirms that comparisons between similar constants or operators of two different logical systems have a somewhat “analogical” character:

\begin{quote}

“Sometimes, however, three-valued logic is envisaged as an improved logic. Its three values are called truth, falsity, and something intermediate. A construction called negation carries so-called truths into falsehoods, falsehoods into truths, and intermediates into intermediates. On these terms the law of excluded middle palpably fails. But we must remember, even while honoring this deviant logic as genuine logic, that the terminology 'true', 'false', and 'negation' carries over into it from our logic only by partial analogy. The failure of the law is, insofar, nominal.” \cite[pg.~84]{11}
 \end{quote}

The initial objection, therefore, would only go on if we were focusing exclusively on debates about specific formalisms, where the controversial point would be the “meaning” of logical constants that are already established. This, however, does not seem to be the case; the objections do not question the \textit{meaning} that was given to logical constants in the classical system, but rather its \textit{adequacy} to the development of the logical activity, and they may be general (“classical logic is inadequate to describe any phenomenon”) or specific (“classical logical is inadequate to describe a specific phenomenon”). 

Ironically enough, we may say Quine’s analysis of “deviant” proposals could only get to the conclusion that revisionism implies a change of subject precisely because Quine changed the subject when he began to describe the “deviant” positions, attributing to revisionists a role that, from the very beginning, they did not intend to fulfill.

Revisionists raise controversies that have a philosophical character, and not a logical-formal one. These controversies do not intend to discuss the established meaning of logical constants in the classical formalism, but rather how adequate these constants are to describe the non-logical objects that that formalism intends to represent. An intuitionist logician, for instance, does not need to disagree with a classical logician on the meaning of classic truth-functional disjunction and implication inside the classical system, and he would not be betraying his own principles if he used classical logic in order to describe a non-mathematical phenomenon which arguably has classical behavior\footnote{As long as we do not limit intuitionism to Brouwer’s conception, which would possibly defend an extension of intuitionism to every knowledge field.}. The intuitionist can specifically disagree about the adequacy of the application of classical thinking to mathematical phenomena, since he understands mathematics as an essentially constructive practice. This way, he would regard classical logic as inadequate particularly for the representation of objects with this character.

If we manage to delimitate the subject and understand that the debate belongs in the material-philosophical field, we will have a genuine discordance which cannot be solved exclusively by logical analysis. Nevertheless, this clarifies that such argument is not an obstacle to the ecumenical proposal, since it does not intend to promote a revision of the meaning adopted by logical constants in already existing systems. It rather intends to promote either the enhancement of existing systems, without changing these systems’ pre-determined logical constants, or the creation of \textit{new} systems containing \textit{new} logical constants capable of satisfying the material interests of all the currents of thought whose formal systems are being merged for the sake of creating a new ecumenical system.

\section{The debate between classical and intuitionist logicians}

Historians often point out that classical logic goes back to the syllogistic system formulated by Aristotle\footnote{Although Aristotle is still regarded as one of the main precursors of modern logic, classical syllogisms cannot be mistaken for Aristotelian syllogisms. On this subject, Lukasiewicz states: ”The difference between the Aristotelian and the traditional syllogism is fundamental. The Aristotelian syllogism as an implication is a proposition, and as a proposition must be either true or false. The traditional syllogism is not a proposition, but a set of propositions which are not unified so as to form one single proposition. [...] It is an inference, or, according to scholastic terminology, a consequence. Inferences and consequences, not being propositions, are neither true nor false, as truth and falsity belong only to propositions. They may be valid or not. The same has to be said of the traditional syllogism. Not being a proposition the traditional syllogism is neither true nor false; it can be valid or invalid. [...]              If you find a book or an article where no difference is made between the Aristotelian and the traditional syllogism, you may be sure that the author is either ignorant of logic or has never seen the Greek text of the \textit{Organon}. [...] When we realize that the difference between a thesis and a rule of inference is from the standpoint of logic a fundamental one, we must agree that an expositions of Aristotelian logic which disregards it cannot be sound. We have to this day no genuine exposition of Aristotelian logic.”\cite[pgs.~21-22]{12}}, in which many see the classical ways of reasoning exposed in one of its most philosophically refined versions. However, after a long period of Aristotelian hegemony, the relative unity of the philosophy of logic was interrupted by the emergence of different philosophical positions which, by trying to replace or improve the works of Aristotle in different ways, ended up becoming incompatible with each other. They remained, however, united by their common aspects, such as the monist recognition of the supremacy of classical reasoning and their specific convergence to classical logic after the (relatively recent) mathematization of logic. Much of this divergence can be attributed to the currents of thought that came from the analytical tradition of philosophy, which for a long time have diverged without ever promoting any kind of withdrawn from classical monism.

Considering the wide range of positions that currently revolve around classical formalism, the classical position seems to be best characterized not by its philosophic considerations anymore, but rather by one of its most distinctive formal aspects: the two-valued truth-functional semantic, according to which every proposition must have either the value “true” or the value “false”.

Two-valued truth-functional semantics, like many other aspects of the classical system, goes back to stoic logicians\footnote{The Stoics anticipated, for instance, truth tables and material implication  \cite[pg.~44]{13}. Unfortunately, these contributions are usually overlooked or erroneously attributed to Aristotle. While commenting on this fact, which was brought to light by Lukasiewicz, Benson Mates states the following: ”The period of Aristotelian dominance in logic might well have ended
sooner if certain ancient texts had been studied more carefully. About
fifty years ago, C. S. Peirce noticed that the ancients had been aware of
the relation now called ”material implication” and had even carried on
a great controversy over it. So far as we know, neither Peirce nor anyone
else pursued the subject further until 1927, when the eminent Polish
logician Lukasiewicz pointed out that not only material implication but
also many other important concepts and methods of modern logic had
been anticipated in the writings of the early Stoics. Lukasiewicz showed
that Stoic logic had differed essentially from Aristotelian logic, with
which it was later confused. The difference lay primarily in two circumstances:
(1) Stoic logic was a logic of propositions, while Aristotelian
logic was a logic of classes; (2) Stoic logic was a theory of inference schemas, while Aristotelian logic was a theory of logically true matrices. Lukasiewicz showed also that the Stoics had used truth-functional definitions
for all the common propositional connectives. He further drew
attention to the fact that the Stoics clearly distinguished arguments from
the corresponding conditional propositions, and, most important of all,
that the Stoics had a kind of calculus of inference-schemas: they took
five inference-schemas as valid without proof and rigorously derived other valid schemas from these. Comparing such facts with the extremely
adverse and inaccurate characterizations of Stoic logic by Prantl, Zeller,
and other ”standard” authors, and observing that a similar situation
obtained with respect to medieval logic, Lukasiewicz understandably came to the conclusion that the history of logic ought to be rewritten.”\cite[pgs.~2-3]{13}}; however, it was drastically enhanced and popularized in mathematical logic after the semantical studies of Alfred Tarski \cite{14}. According to this conception, all propositions are either true or false, and this distribution of values does not rely on our knowledge about the veracity or falsity of any specific proposition. Thus, the affirmations that every proposition is either true or false ($A \lor \neg A$) and that the affirmation of falsity of an affirmation of falsity implies in an affirmation of truth  ($\neg \neg A \to A$) are considered tautological.

On the other hand, the intuitionist formal system rejects this conception and claims that, at least in the specific field of mathematics\footnote{”INT. We have spoken about that subject before. The idea that
for the description of some kinds of objects another logic may be
more adequate than the customary one has sometimes been
discussed. But it was Brouwer who fist discovered an object which
actually requires a different form of logic, namely the mental
mathematical construction [L. E. J. Brouwer 1908]. The reason is
that in mathematics from the very beginning we deal with the
infinite, whereas ordinary logic is made for reasoning about finite
collections.” \cite[pg.~1]{15}}, our system must be built on more solid foundations: we cannot affirm that a proposition is “true” if we do not have a mathematical construct that demonstrates the truth of this proposition, and we cannot consider it “false” if we do not have a structure that proves the impossibility of its construction. Likewise, we cannot affirm that every proposition is either true or false  ($A \lor \neg A$) if we do not have a method capable of constructing any proposition or demonstrating its impossibility, just as we cannot extract a method for the construction of an object starting from the mere demonstration of its possibility – in other words, that its impossibility is impossible ($\neg \neg A \to A$)\footnote{Although the negation is interpreted differently in both systems, its use in formal systems seems to coincide in many aspects. On this subject, please see the brief considerations made by Pereira in \cite{8}}. Both propositions cease to be tautologies and become contingent.

Consequently, intuitionists regard the concepts of “truthness” and “falseness”, at least as they were conceived by classical mathematicians, as insufficient to characterize the mathematical phenomenon, which is essentially connected to mathematical practice and strictly dependent on the effective construction of mathematical proofs and objects.

This change of perspective has, due to its own consequences, some interesting but deeply controversial effects: in intuitionist mathematics (which is a subsystem of classical mathematics), every proof necessarily has an algorithmic nature. Proofs, hence, are always “constructive”, which immediately eliminates from the system, \textit{a contrario sensu}, many results that were established in a non-constructive way in classical mathematics, as well as every result derived from them. This cascade effect forces the intuitionist to reject a significant part of all branches of contemporary mathematics, which naturally makes many practicing mathematicians conclude that the intuitionist proposal for the conduction of mathematics is absolutely untenable. 

Both the difference in status between the proposition ($A \lor \neg A$) and proposition ($\neg \neg A \to A$) in classical and intuitionistic logic and the practical consequences of this change to their respective mathematical practices are good starting points to describe the differences between the two logics. Interestingly, however, the proponents of intuitionist philosophy explicitly reject categorizations of intuitionism that are solely based on  the formal systems which intuitionists themselves adopt, asserting that the difference between the two currents, since it is essentially material/philosophical, cannot be characterized solely from the formal point of view.

This topic  is highlighted in the following excerpt from Heyting’s book, where the author exposes his opinion on this conflict in a ludic way through dialogues:

\begin{quote}
    
“FORM. For most mathematicians this value is affected fatally
by the fact that you destroy the most precious mathematical
results; a valuable method for the foundation of mathematics
ought to save as much as possible of its results [D. Hilbert 1922].
This might even succeed by constructive methods  for definitions
of constructiveness other than that advocated by the intuitionists
are conceivable. For that matter, even the small number of actual
intuitionists do not completely agree about the delimination of the
constructive. The most striking example is the rejection by Griss
of the notion of negation, which other intuitionists accept as
perfectly clear [H. Freudenthal 1936A] [G. F. C. Griss 1946, p. 24;
1946A]. It seems probable, on the other hand, that a somewhat
more liberal conception of the constructive might lead to the
saving of the vital parts of classical mathematics.

INT. As intuitionists speak a non-formalized language, slight
divergences of opinion between them can be expected. Though
they have arisen sooner and in more acute forms than we could
foresee, they are in no way alarming, for they all concern minor
points and do not affect the fundamental ideas, about which there
is complete agreement. Thus it is most unlikely that a wider
conception of constructiveness could obtain the support of intuitionists. As to the mutilation of mathematics of which you
accuse me, it must be taken as an inevitable consequence of our
standpoint. It can also be seen as the excision of noxious ornaments,
beautiful in form, but hollow in substance, and it is at least partly
compensated for by the charm of subtle distinctions and witty
methods by which intuitionists have enriched mathematical
thought.” \cite[pgs.~10-11]{15}

\end{quote}

The consequences of adopting intuitionist formal methods, therefore, must be seen as the inevitable outcome of adopting the intuitionist concept of mathematics, and not the opposite. Intuitionists select systems based on the principles they are built upon, not their consequences or their practical uses. The intuitionist rupture has deep roots; a classical mathematician can sporadically use intuitionist mathematics when he is interested in algorithms and constructive results, but an intuitionist mathematician that uses classical mathematics will instantly contradict his own philosophical conceptions. Temporary intuitionism is available to classical mathematicians, but temporary classicism is not available to intuitionist mathematicians.

This does not mean, of course, that the intuitionist position lacks nuance; intuitionists may disagree about specific aspects of intuitionism, as long as they do not stray from the pivotal and distinctive points of the constructive conception of mathematics. Provided that the adherence to this principle is maintained, their points in common will remain stronger than the points that set them apart.

Consequently, a constructive formal system that differs from Heyting’s logic, which is conventionally called “intuitionist logic”, should not be disregarded as an intuitionist system solely for embracing some of these specific divergences. This goes to the extent of Heyting explicitly exposing the position of one of his critics, Johansson, as an alternative “system of intuitionist logic”, which makes us wonder if the name “intuitionist logic” is truly adequate to denominate Heyting’s specific intuitionist system. Considering that adepts of the intuitionistic philosophy refuse to be labelled by their formalisms and can adopt different systems, this naming choice seems rather unfortunate.

We may check the excerpt we have just discussed for corroboration:

\begin{quote}

“X. $\neg p \to (p \to q)$ [...]

Axiom X may not seem intuitively clear. As a matter of fact, it adds to the precision of the definition of implication. You
remember that $\vdash p \to q$ can be asserted if and only if we possess a
construction which, joined to the construction p, would prove q.
Now suppose that $\vdash \neg p$, that is, we have deduced a contradiction
from the supposition that p were carried out. Then, in a
sense, this can be considered as a construction, which, joined to a
proof of p (which cannot exist) leads to a proof of q. I shall interpret
the implication in this wider sense.

A system of intuitionistic logic in which $\to$ is interpreted in the
narrower sense and in which, accordingly, X is rejected as an
axiom, has been developed by Johansson in his “minimal calculus”
[I. Johansson 1936].”\cite[pgs.~101 and 102]{15}.

\end{quote}

Therefore, the minimal system created by Johansson \cite{16} must be seen as a variant of Heyting’s intuitionist system, and both logical systems must be regarded as integral parts of intuitionism as a whole. The rupture between the minimal system and the intuitionist system is less radical than their divergences from the classical one, as can be surmised not just from the mentioned text above, but also from extensive discussions in which the two authors engaged in their letter exchanges, which are partially preserved and have been analyzed in a recent technical report \cite{17}.

Since we established the differences among these three systems, we shall now proceed to the technical part of our work, in which we will study a classical-intuitionist ecumenical system that already exists in the literature and compare it to other possible ecumenical approaches, in addition to extending this existing system’s approach to minimal logic.

We will start Chapter 2 by examining ecumenical formal systems that are specifically focused on classical logic and Heyting’s intuitionist logic, as well as making a few contributions to the system that has already been established in the literature. In Chapter 3, we will begin to analyze relations between Heyting’s logic and Johansson’s logic, then make a few comments on the technical differences between the classical-intuitionist ecumenism and the minimal-intuitionist ecumenism. Afterwards, we will explore a few consequences of all the previous considerations for systems that aim to merge the three logics into a single system. Finally, in Chapter 4, we will clarify the relation between the two approaches presented in Chapter 2 and make a commented exposition of the ecumenical state of art. Our work will be concluded with the exposition of a logical system that incorporates all the ecumenical tools that were developed in Chapters 2 and 3, along with comments on upcoming works that may be developed in order to complement the conclusions of the present study.

\chapter{Ecumenical formal systems for classical and intuitionistic logic}

\section{Preliminary definitions}
\subsection{Language}
Our language definitions will be stated in the usual way and, at first, will follow common patterns of the relevant literature. Later on, we will create four new languages (derived from the initial one) that contain a few elements which are essential for the creation of ecumenical formulas and operators.

Our initial language  \textit{$L$} will be composed by the following elements:


\bigskip

\begin{itemize}  

\item[1.] An infinite and enumerable quantity of  \textit{individual parameters}. 

Notation: \textit{a}, \textit{b}, \textit{c}.\footnote{The excerpts marked as “Notation” are simply examples; they are not part of  the formal definition itself.}
\item[2.] An infinite and enumerable quantity of  \textit{individual variables}. 

Notation: \textit{x}, \textit{y}, \textit{z}.
\item[3.] For each $n \in \mathbb{N}$, an infinite and enumerable quantity of \textit{predicative parameters with arity “n”}. The arity of each predicative parameter used will be implicit in the number of variables or parameters that come after it, and a simplified notation will be used for situations where $n = 0$. 

Notation ($n = 0$): P, Q, R.

Notation ($n > 0$): $Pa$ ($ n = 1$), $Pab$ ($n = 2)$, $Pabx$ ($n = 3)$, etc.

\item[4.] An infinite and enumerable quantity of  \textit{metavariables}, which can take the place of any formula in the conceptual scheme.

Notation: A, B, C.

In some specific contexts, the metavariables will take the place of sequences of \textit{n} individual parameters or individual parameters and variables, preceded by an n-ary predicate. In both cases, we will explicitly indicate that the usage is being made in this sense, in addition to writing predicates before the metavariables (in both cases) and quantifiers before the predicates (in the second case).

\item[5.] Logical constants: $\land$, $\lor$, $\to$, $\neg$, $\bot$, $\forall$, $\exists$.

\item[6.] Auxiliary signs: parentheses, commas, brackets and braces, which will be used widely, liberally and informally in order to improve the readability of some formulas and/or avoid ambiguities.

\bigskip

\end{itemize}

As previously mentioned, this language is not enough for the creation of ecumenical systems. Because of that, we will create four new languages - \textit{$L_C1$}, \textit{$L_C2$}, \textit{$L_I1$} and \textit{$L_I2$} - that contain all the elements of \textit{L} and also other ones that we will begin to list.

\bigskip
\bigskip

\textbf{I - Additions that must be made to \textit{L} in order to obtain \textit{$L_C1$}}:

\bigskip

\begin{itemize}

\item[7.] Classical ecumenical constants:  $\to_c$, $\lor_c$, $\exists_c$.

\item[8.] For each $n \in \mathbb{N}$, an infinite and enumerable quantity of \textit{classical predicative parameters with arity “n”}. The arity of each classical predicative parameter used will be implicit in the number of variables or parameters that will come after it, and a simplified notation will be adopted in cases where $n = 0$. 

Notation ($n = 0$): $P_c$, $Q_c$, $R_c$.

Notation ($n > 0$): $P_ca$ ($ n = 1$), $P_cab$ ($n = 2)$, $P_cabx$ ($n = 3)$, etc.

\end{itemize}

\bigskip

\textbf{II - Adittions to \textit{L} in order to obtain \textit{$L_C2$}}:

\bigskip
\begin{itemize}
\item[7.] Classical ecumenical constant: “C”, used as subscript in formulas and metavariables\footnote{ It is important to notice that the concept of formula, which will be defined later, will enable the creation of formulas and metavariables that have more than one subscript, such as  $Q_{c_c}$ and $P \land_{c_c} Q$.}.

Notation: $P_ca$, $A \land_c B$, $(A_c \to_c B_c)$.
\end{itemize}

\bigskip

\textbf{III - Adittions to \textit{L} in order to obtain \textit{$L_I1$}}:

\bigskip

\begin{itemize}

\item[7.] Intuitionistic ecumenical constants: $\to_i$, $\forall_i$.

\end{itemize}

\bigskip

\textbf{IV - Adittions to \textit{L} in order to obtain \textit{$L_I2$}}:

\bigskip

\begin{itemize}
\item[7.] Intuitionistic ecumenical constant: “I”, used as a subscript in formulas and metavariables\footnote{The previous footnote’s information can also be applied to this definition.}.

Notation: $P_ia$, $A \land_i B$, $(A_i \to_i B_i)$.
\end{itemize}

\bigskip

\subsection{Structural elements}

After outlining the linguist elements of our systems, we will proceed to the definition of their most basic structural elements. Our definitions will use metavariables, which should be seen as placeholders for other linguistic elements. Later on, the parentheses of every definition can be omitted whenever there is no risk of ambiguity or confusion.


\begin{itemize}

\item[1.] $A$ is an \textit{atom} if and only if $A$ equals $\bot$ or $A$ is a predicative parameter followed by \textit{n} individual parameters ($n \in \mathbb{N}$).

\item[2.1.] If $A$ is an atom, then $A$ is a \textit{formula}, in addition to being an \textit{atomic formula}.

\item[2.2.]  If $A$ and $B$ are formulas, then $(A \land B)$, $(A \lor B)$, $(A \to B)$ and $(\neg A)$ are also formulas.

\item[2.3.] If $A$ is a formula and it contains at least one individual parameter in its formation, then $(\forall x A')$ and $(\exists x A')$, besides being \textit{quantified formulas}, are formulas, where $x$ is an individual variable and \textit{$A'$} is obtained from $A$ through the substitution of all the occurrences of some specific individual parameter in $A$ by the individual variable \textit{x}.

Convention: in a few cases, for the sake of simplicity, we will only use unary predicates in our derivations. However, all the proven results are valid to predicates with any arity.

\item[2.4.] If $A$ is a compound or quantified formula obtained using a formula $B$ or the formulas $B$ and $C$, then its \textit{main connective} is the logical constant introduced before formula $B$ (in case it is a negation; $\neg B$) or between formulas $B$ and $C$ for the obtainment of $A$ (in case it is some of the other connectives; $A \land B$, $A \to B$, etc). 

\item[4.] If $A$ and $B$ are formulas in a system that uses the $L_c1$ language, then $(A \to_c B$), $(A \lor_c B)$, $(\exists_c x A')$ (where $x$ is an individual variable and $A'$ is obtained from $A$ by replacing all the occurrences of a specific individual parameter in $A$ for an individual variable \textit{x}) and $A'$ (where $A'$ is obtained from $A$ by replacing all the occurrences of at least one predicative parameter with arity “\textit{n}” by a classical predicative parameter with the same arity) are also formulas in the same system, in addition to being \textit{ecumenical formulas} in this system.

\item[4.1.] In formulas that are created by this process, the introduced ecumenical constant will be considered the main connective.

\item[5.] If $A$ is a formula in a system that uses the language $L_c2$, then $A'$ is both a formula and an ecumenical formula in the same system, where $A'$ is obtained from $A$ by the apposition of $C$ as a subscript\footnote{Strictly speaking, the addition  to the language of ecumenical formulas which are based on the logical constants $\bot$ and $\neg$ would not really be necessary, but their omission would force us to abandon the approach’s uniformity and consider special cases in some of the proofs that will be presented. The same happens in the intuitionistic case, which will be presented next. Therefore, although trivial, these additions are made for the sake of conciseness.}.

In order make these new formulas more legible, we will write the subscript next to the predicate of $A$ (if $A$ is atomic), next to the central logical constant of $A$ (if $A$ is compound) or next to other subscript $C$ that is already present in the central logical constant of $A$ wherever the formulas need to be graphically represented, but we will use the formal definition in new upcoming definitions. Examples: $Pa_c$, $(Pa \land Pb)_c,$ $\neg (Pa_c)$, $(\neg Pa)_c$ and $Pa_{cc}$ will be respectively represented as $P_ca$, $(Pa \land_c Pb)$, $\neg P_ca$, $\neg_c Pa$ and $P_{cc}a$.

\item[5.1.] If the subscript $C$ is affixed to a formula for the obtainment of a new formula, the same subscript will be considered the main connective of the latter. 

\item[6.] If $A$ and $B$ are formulas in a system that uses the $L_i1$ language, then $(A \to_i B)$ and $(\forall_i x A')$ (where $x$ is an individual variable and $A'$ is obtained from $A$ by replacing all the occurrences of a specific individual parameter in $A$ for an individual variable $x$) are also formulas in the same system, in addition to being \textit{ecumenical formulas} in this system.

\item[6.1.] In formulas that were created through this procedure, the introduced ecumenical constant will be considered the main connective. 

\item[7.] If $A$ is a formula in a system that uses the $L_i2$ language, then $A'$ is both a formula and an ecumenical formula in the same system, where $A'$ is obtained from $A$ by the apposition of $I$ as subscript. We will adopt the same established convention in point 5 in relation to the positioning of the subscript.

\item[7.1.] If the subscript $I$ is affixed to a formula for the obtainment of a new formula, the same subscript will be considered the main connective of the latter.

\item[8] Substitutions: $A[x/a]$ is the formula obtained through the substitution of every occurrence of the variable $x$ in $A$ by the individual parameter $a$. The definition is also valid for the substitution of individual parameter by individual variables and individual variables by individual variables (e.g.: $A[a/x]$, $A[a/b]$, $A[x/y]$).
\end{itemize}

\subsection{Derivations and operations in derivations}

Our system for derivations can be considered an alternate version of the one used by Prawitz \cite{18} in his classical study of Natural Deduction systems. We will leave aside some definitions that are useful to Prawitz’s purposes but not to the present work, yet both systems should still be regarded as essentially equal.


\begin{itemize}
\item[1.] An \textit{inference} is represented by a horizontal dash that separates one or more formulas, which are written above the dash, from a single formula, which is written below the dash, with or without numbers between braces. (e.g.: \{1\}) to the right.

Examples\footnote{In concordance with the case of exposition of notations, the examples are merely illustrative and should not be regarded as part of the formal definition.}:

\medskip

\begin{center}
\begin{bprooftree}
\AxiomC{$Pa$}
\AxiomC{$Pb$}
\BinaryInfC{$Pc$}
\end{bprooftree}
\qquad
\begin{bprooftree}
\AxiomC{$Pd$}
\RightLabel{\scriptsize{$\{1\}$}}
\UnaryInfC{$Pe$}
\end{bprooftree}
\end{center}

\medskip

\item[2.] A \textit{composition} is a graphic representation that contains either a single inference or superposition of inferences. In the latter, we say that two or more inferences are overlapped when the sole formula below one or more inferences is one of the formulas that are right above another inference.

Example:

\medskip
\begin{center}
\begin{bprooftree}
\AxiomC{$Pa$}
\AxiomC{$Pb$}
\BinaryInfC{$Pd$}
\end{bprooftree}
\quad
$+$
\quad
\begin{bprooftree}
\AxiomC{$Pd$}
\UnaryInfC{$Pe$}
\end{bprooftree}
\quad
$\Rightarrow$
\quad
\begin{bprooftree}
\AxiomC{$Pa$}
\AxiomC{$Pb$}
\BinaryInfC{$Pd$}
\UnaryInfC{$Pe$}
\end{bprooftree}
\end{center}
\medskip

    \item[3.] The \textit{conclusion} of a composition is the only formula that is not above any horizontal trace.

    \item[4.] A \textit{hypothesis} is a formula that is not below any horizontal trace.
    
    \item[4.1.] A hypothesis (or a group of hypotheses) is (are) \textit{discarded} in a horizontal dash if and only if its superscript is between keys and to the right of some dash.
    
    Examples of points 4, 4.1 and 4.2:
    
    \medskip
    \begin{center}
\begin{bprooftree}
\AxiomC{$Pa^1$}
\AxiomC{$Pb^2$}
\BinaryInfC{$Pc$}
\end{bprooftree}
\qquad
\begin{bprooftree}
\AxiomC{$Pd^1$}
\UnaryInfC{$Pe$}
\AxiomC{$Pd^1$}
\RightLabel{\scriptsize{$\{1\}$}}
\BinaryInfC{$Pe$}
\AxiomC{$Pd^2$}
\AxiomC{$Pg^3$}
\TrinaryInfC{$Pf$}
\end{bprooftree}
\end{center}
    \medskip
    
    In order to allow quick recognition of discarded formulas, we will start putting them between brackets (e.g. $[Pa]$).
    
    \item[4.2.] In a composition, each hypothesis must be marked with a superscript, and all the formulas with the same format\footnote{In other words: formulas composed by the same predicative parameters (classical or common), and by the same individual variables, individual parameters and logical constants (ecumenical or common). The order of the composition must be observed as well.} that are used as hypotheses before the application of a rule that discards the hypotheses with this superscript will necessarily have the same superscript. Besides that, formulas with different formats and formulas with the same format that do not obey the former condition will not receive the same superscript.
    
    Thus, our hypothesis are enumerated ($A^1$, $B^2$, etc), and we will use the same enumeration each time we “reutilize” the same hypothesis before discarding it. The final part of the definition does not allow us to use the same number for different hypothesis, besides forbidding the “reutilization” of a previously discarded hypothesis (which will need to get a new number if reintroduced after the discarding).

    \item[5.] We say that a formula \textit{depends} or \textit{is dependent} on a hypothesis or group of hypotheses if and only if the formula and the hypotheses are above the same horizontal trace or, alternatively, at least one of the formulas that are right above this formula is dependent on these hypotheses and, in both cases, these hypotheses were not discarded on any horizontal traces above the formula.
    
    Example:
    
    \medskip
    \begin{center}
\begin{bprooftree}
\AxiomC{$Pa^1$}
\AxiomC{$Pa^1$}
\BinaryInfC{$Pb$}
\UnaryInfC{$Pc$}
\RightLabel{\scriptsize{$\{1\}$}}
\UnaryInfC{$Pd$}
\AxiomC{$Pe^2$}
\AxiomC{$Pf^3$}
\RightLabel{\scriptsize{$\{2\}, \{3\}$}}
\TrinaryInfC{$Pg$}
\end{bprooftree}
\end{center}
    \medskip
    
    $Pa$ depends on $Pa$; $Pb$ depends on $Pa$; $Pc$ depends on $Pa$; $Pd$ depends on $Pe$ and $Pf$, just like $Pe$ and $Pf$; $Pg$ does not depend on any hypothesis.
    
    \smallskip

\item[6.] An inference has the \textit{format of a rule that is accepted by a system of derivations} if and only if we can obtain one of the rules of this system by replacing the formulas above any dash, the hypotheses on which they are dependent, the number to the right of the inference and the formulas that compose the formula below, with the exception of the main connective, for metavariables, in addition to substituting variables (in the case of rules that discard hypotheses) or eliminating eventual subscripts of formulas above it (in the case of rules that do not discard hypothesis).

Examples:

\medskip
\begin{center}
\begin{bprooftree}
\AxiomC{$Pa$}
\AxiomC{$Pb$}
\BinaryInfC{$Pa \land Pb$}
\end{bprooftree}
$\Rightarrow$
\begin{bprooftree}
\AxiomC{$A$}
\AxiomC{$B$}
\RightLabel{\scriptsize{$I \land$}}
\BinaryInfC{$A \land B$}
\end{bprooftree}
    \begin{bprooftree}
\AxiomC{$[Pa^3]$}
\noLine
\UnaryInfC{.}
\noLine
\UnaryInfC{.}
\noLine
\UnaryInfC{.}
\noLine
\UnaryInfC{$Pb$}
\RightLabel{\scriptsize{$\{3\}, I \to$}}
\UnaryInfC{$Pa \to Pb$}
\end{bprooftree}
$\Rightarrow$
    \begin{bprooftree}
\AxiomC{$[A^n]$}
\noLine
\UnaryInfC{.}
\noLine
\UnaryInfC{.}
\noLine
\UnaryInfC{.}
\noLine
\UnaryInfC{$B$}
\RightLabel{\scriptsize{$\{n\}$}}
\UnaryInfC{$A \to B$}
\end{bprooftree}
\end{center}
\medskip

\item[7.] A \textit{derivation} in a system of derivations “S” is a finite composition in which all the inferences have the format of a rule accepted by “S”.

According to this definition, the superposition of two or more derivations of a system is also a derivation in this system, so that we can define procedures for the creation of new derivations from a group of base derivations.

\item[8.] A \textit{transformation} is a procedure that overlaps two or more derivations to obtain a new derivation, possibly modifying the number to the right of horizontal traces in order to conform them to rule 4.1, eliminating subscripts of formulas that are no longer hypotheses and adding subscripts to formulas that are turned into hypotheses. We will use $\Pi$ to denote derivations, and subscripts $\Pi^1$ to differentiate different derivations that appear in the same context\footnote{The difference between hypotheses’ subscripts and derivations’ subscripts must be noticed; hypotheses can be discarded, derivations cannot. We assume that using the same numbers in some hypothesis and derivations  will not confuse the reader.}.

Example:

\begin{center}

\medskip

\smallskip
\begin{center}
\begin{bprooftree}
\AxiomC{$\Pi^1$}
\UnaryInfC{$A$}
\end{bprooftree}
\quad
$+$
\quad
\begin{bprooftree}
\AxiomC{$B^1$}
\UnaryInfC{$\Pi^3$}
\end{bprooftree}
\quad
$+$
\quad
\begin{bprooftree}
\AxiomC{$A^2$}
\UnaryInfC{$\Pi^2$}
\UnaryInfC{$B$}
\end{bprooftree}
\quad
$\Rightarrow$
\quad
\begin{bprooftree}
\AxiomC{$\Pi^1$}
\UnaryInfC{$A$}
\UnaryInfC{$\Pi^2$}
\UnaryInfC{$B$}
\UnaryInfC{$\Pi^3$}
\end{bprooftree}
\end{center}
\medskip
\end{center}

It is important to stress that these conversions change the relations of dependence of the new derivation. In this example, the conclusion of $\Pi^3$ stops being dependent on $B$, but starts to depend on any non-discarded hypotheses in $\Pi^1$ and $\Pi^2$.

\item[8.1.] Convention: in every procedure of transformation, the individual variables used in rules that obey a few restrictions (e.g.: $I \forall, E \exists$) must be replaced so as to satisfy the restrictions in the final derivation\footnote{About the possibility of this substitution, originally thought in terms of “proper” and “pure” parameters, see \cite[pg.~29]{18}}.

\item[9.] Two rules – for instance, “R1” and “R2”, from the same system or not, are said to be \textit{equivalent} inside the same system – say, “S” – if and only if it is possible to convert an inference “R1” into a derivation in $S + R2$ (that is: the rules of the system “S” plus the rule R2) and it is also possible to convert an inference “R2” into a derivation in $S + R1$, without modifying the original relations of dependence in none of the cases.

Example:

\medskip
\begin{center}
    \begin{bprooftree}
    \AxiomC{$\Pi^1$}
    \UnaryInfC{$A$}
    \RightLabel{\scriptsize{$R1$}}
    \UnaryInfC{$B$}
    \end{bprooftree}
    $\Rightarrow$
      \begin{bprooftree}
    \AxiomC{$\Pi^1$}
    \UnaryInfC{$A$}
    \UnaryInfC{$\Pi^1_{S + R2}$}
    \UnaryInfC{$B$}
    \end{bprooftree}
\end{center}

\medskip

Although $\Pi^1$ can also possess applications from R1, the fact that all derivations are finite by default allows us to apply the same procedure to the remaining instances of $R1$ in $\Pi^1$, so that we can obtain, after a finite number of new transformations, a derivation with the following format:

\medskip

\begin{center}
      \begin{bprooftree}
    \AxiomC{$\Pi^1_{S + R2}$}
    \UnaryInfC{$A$}
    \UnaryInfC{$\Pi^2_{S + R2}$}
    \UnaryInfC{$B$}
    \end{bprooftree}
\end{center}

\smallskip

\item[11.] We will use $A , B, ..., C \vdash D$ to state there is a derivation of $D$ depending on hypotheses ($A , B, ..., C$). In the same way, $\vdash A$ is used to declare that there is a derivation of $A$ in which $A$ is not dependent on any formula.

\end{itemize}

\subsection{Classical, intuitionistic, and minimal logic}

Classical logic may be defined as the system that uses the initial language \textit{L} and accepts all the following rules::

\bigskip

\begin{center}
\begin{bprooftree}
\AxiomC{$A$}
\AxiomC{$B$}
\RightLabel{\scriptsize{I $\land$}}
\BinaryInfC{$A \land B$}
\end{bprooftree}
\qquad
\begin{bprooftree}
\AxiomC{$A \land B$}
\RightLabel{\scriptsize{E $\land_e$}}
\UnaryInfC{$A$}
\end{bprooftree}
\qquad
\begin{bprooftree}
\AxiomC{$A \land B$}
\RightLabel{\scriptsize{E $\land_d$}}
\UnaryInfC{$B$}
\end{bprooftree}
\end{center}

\smallskip

\begin{center}
\begin{bprooftree}
\AxiomC{}
\noLine
\UnaryInfC{}
\noLine
\UnaryInfC{}
\noLine
\UnaryInfC{}
\noLine
\UnaryInfC{}
\noLine
\UnaryInfC{}
\noLine
\UnaryInfC{$A$}
\RightLabel{\scriptsize{I $\lor_e$}}
\UnaryInfC{$A \lor B$}
\end{bprooftree}
\qquad
\begin{bprooftree}
\AxiomC{}
\noLine
\UnaryInfC{}
\noLine
\UnaryInfC{}
\noLine
\UnaryInfC{}
\noLine
\UnaryInfC{}
\noLine
\UnaryInfC{}
\noLine
\UnaryInfC{$B$}
\RightLabel{\scriptsize{I $\lor_d$}}
\UnaryInfC{$A \lor B$}
\end{bprooftree}
\qquad
\begin{bprooftree}
\AxiomC{$A \lor B$}
\AxiomC{$[A^n]$}
\noLine
\UnaryInfC{.}
\noLine
\UnaryInfC{.}
\noLine
\UnaryInfC{.}
\noLine
\UnaryInfC{$C$}
\AxiomC{$[B^m]$}
\noLine
\UnaryInfC{.}
\noLine
\UnaryInfC{.}
\noLine
\UnaryInfC{.}
\noLine
\UnaryInfC{$C$}
\RightLabel{\scriptsize{\{n\}, \{m\}, E $\lor$}}
\TrinaryInfC{$C$}
\end{bprooftree}
\end{center}

\smallskip

\begin{center}
\begin{bprooftree}
\AxiomC{$[A^n]$}
\noLine
\UnaryInfC{.}
\noLine
\UnaryInfC{.}
\noLine
\UnaryInfC{.}
\noLine
\UnaryInfC{$B$}
\RightLabel{\scriptsize{\{n\}, I $\to$}}
\UnaryInfC{$A \to B$}
\end{bprooftree}
\quad
\begin{bprooftree}
\AxiomC{}
\noLine
\UnaryInfC{}
\noLine
\UnaryInfC{}
\noLine
\UnaryInfC{}
\noLine
\UnaryInfC{}
\noLine
\UnaryInfC{}
\noLine
\UnaryInfC{$A \to B$}
\AxiomC{}
\noLine
\UnaryInfC{}
\noLine
\UnaryInfC{}
\noLine
\UnaryInfC{}
\noLine
\UnaryInfC{}
\noLine
\UnaryInfC{}
\noLine
\UnaryInfC{$A$}
\RightLabel{\scriptsize{E $\to$}}
\BinaryInfC{$B$}
\end{bprooftree}
\quad
\begin{bprooftree}
\AxiomC{}
\noLine
\UnaryInfC{}
\noLine
\UnaryInfC{}
\noLine
\UnaryInfC{}
\noLine
\UnaryInfC{}
\noLine
\UnaryInfC{}
\noLine
\UnaryInfC{$\bot$}
\RightLabel{\scriptsize{I $\bot$}}
\UnaryInfC{$A$}
\end{bprooftree}
\quad
\begin{bprooftree}
\AxiomC{$[\neg A^n]$}
\noLine
\UnaryInfC{.}
\noLine
\UnaryInfC{.}
\noLine
\UnaryInfC{.}
\noLine
\UnaryInfC{$\bot$}
\RightLabel{\scriptsize{\{n\}, C $\bot$}}
\UnaryInfC{$A$}
\end{bprooftree}
\end{center}

\smallskip

\begin{center}
\begin{bprooftree}
\AxiomC{}
\noLine
\UnaryInfC{}
\noLine
\UnaryInfC{}
\noLine
\UnaryInfC{}
\noLine
\UnaryInfC{}
\noLine
\UnaryInfC{}
\noLine
\UnaryInfC{$A$}
\RightLabel{\scriptsize{I $\forall$}}
\UnaryInfC{$\forall x A[a/x]$}
\end{bprooftree}
\begin{bprooftree}
\AxiomC{}
\noLine
\UnaryInfC{}
\noLine
\UnaryInfC{}
\noLine
\UnaryInfC{}
\noLine
\UnaryInfC{}
\noLine
\UnaryInfC{}
\noLine
\UnaryInfC{$\forall x A$}
\RightLabel{\scriptsize{E $\forall$}}
\UnaryInfC{$A[x/a]$}
\end{bprooftree}
\begin{bprooftree}
\AxiomC{}
\noLine
\UnaryInfC{}
\noLine
\UnaryInfC{}
\noLine
\UnaryInfC{}
\noLine
\UnaryInfC{}
\noLine
\UnaryInfC{}
\noLine
\UnaryInfC{$A$}
\RightLabel{\scriptsize{I $\exists$}}
\UnaryInfC{$\exists x A[a/x]$}
\end{bprooftree}
\begin{bprooftree}
\AxiomC{$\exists x A$}
\AxiomC{$[A[x/a]^n]$}
\noLine
\UnaryInfC{.}
\noLine
\UnaryInfC{.}
\noLine
\UnaryInfC{.}
\noLine
\UnaryInfC{$B$}
\RightLabel{\scriptsize{\{n\}, E $\exists$}}
\BinaryInfC{$B$}
\end{bprooftree}
\end{center}

\bigskip

Restrictions on the rule {\scriptsize{I $\forall$}}: the individual parameter “a” does not occur in any hypothesis of which “A” is dependent.

Restrictions on the rule {\scriptsize{E $\exists$}}: the individual parameter “a” does not occur in $\exists x A$, in $B$, or in any hypothesis of which $A[x/a]$ is dependent, with the exception of the very formula $A[x/a]$.

\bigskip

Intuitionistic logic accepts all these rules, except $C \bot$. Minimal logic accepts all these rules, except $C \bot$ and $I \bot$.

For the sake of conciseness, we will begin to hide the superscript of rules involving discarding, since the use of brackets is enough to point out the inferential format that was adopted in each case.

\section{Studies on translation functions}

From a syntactical point of view, ecumenism is closely related to the possibility of defining translation functions between two or more logical systems, since such functions allow us to analyze in which terms the derivations of a certain system might be acceptable to another and, with regard to somewhat conflicting logics, under which conditions it would be possible to create a shared environment of meaning where mutual coexistence is feasible. Thus, before we investigate ecumenical syntactic systems involving classical, minimal, and intuitionistic logic, it is important we make a brief review of the main results involving translations among these logics

Regarding classical and intuitionistic logic, the most important results are those involving incorporations of the first into the latter with aid of the so-called “double-negation translations”. These functions use known similarities among the behavior of negated formulas inside the two systems in order to establish broader relations between these two logics.

The first similarity had already been discovered by Brouwer\footnote{“Let us consider a 'subordinating' sequence of \textit{n} predicates of absurdity: \textit{absurdity of absurdity ... of absurdity}, or in a shortened form, abs abs ... abs. The classical point of view admits the principle of reciprocity of complementarity, and thus allows this sequence to be reduced, by repeated cancellation of pairs of successive predicates, either to truth or to absurdity. One might expect that from the intuitionistic point of view such cancellations are strictly excluded, so that unequal sequences of this kind would have to be treated as inequivalent. But, surprisingly, this is not the case; cancellations of the kind mentioned are admissable, provided that they leave the first predicate of the sequence untouched, as follows from the following intuitionistic 

\smallskip

THEOREM. \textit{Absurdity of absurdity of absurdity is equivalent to absurdity}.

\smallskip

PROOF. Firstly, since implication of the assertion \textit{y} by the assertion \textit{x} implies implication of absurdity of \textit{x} by absurdity of \textit{y}, the implication of \textit{absurdity of absurdity} by truth (which is an established fact) implies the implication of \textit{absurdity of truth}, that is to say of \textit{absurdity}, \textit{by absurdity of absurdity of absurdity}. \textit{Secondly}, since truth of an assertion implies absurdity of its absurdity, in particular truth of absurdity implies absurdity of absurdity of absurdity.

\smallskip

From the theorem thus proved it follows that in intuitionistic mathematics every subordinating sequence of n>2 predicates of absurdity can be reduced either to absurdity or to absurdity of absurdity.” \cite[pgs.~11 e 12]{19}} himself and is expressed by the equivalence $\neg A \iff \neg \neg \neg A$, which is both classically and intuitionistically valid. Even though the elimination procedure of double-negation (which consists in the inference $\neg \neg A \vdash A$) is not generally valid for intuitionistic formulas, the properties of the intuitionistic negation not only allow us to make this inference in formulas that have negation as their main connective, but also make it so that the behavior of negated intuitionistic formulas become identical to the behavior of negated classical formulas, which ultimately equates both systems in the negative\footnote{In other words, the language’s fragment in which all the formulas possess negation as their main connective.} fragment of the language.

The following results have already been established in the literature on this regard:

\begin{itemize}  
\item \textbf{Theorem 1}. If A does not contain  $\lor$ or $\exists$ and all the atoms in $A$ except $\bot$ are negated, then $\vdash_i \neg \neg A \leftrightarrow A$ \cite[pg.~161]{20}. 

\smallskip

\item \textbf{Theorem 2}.  Classical predicate/propositional logic is conservative over Intuitionistic predicate/propositional logic regarding \textit{shared} formulas, which are defined as those which contain only the connectives $\land$, $\to$, $\forall$ and $\bot$ and in which every atomic formula is preceded by a negation: $\vdash_i A \iff \vdash_c A$, for shared $A$ \cite[pg.~163]{20}.
\end{itemize}

In the propositional level, we have the so-called Glivenko’s Theorems \cite{21}. According to them, a proposition $A$ is a theorem in the classical propositional logic if and only if  $\neg \neg A$ \ is a theorem in the intuitionistic propositional logic, and a proposition $\neg A$ is an intuitionistic theorem if and only if it is a classical theorem. These results, however, are not valid for the respective predicate logics, to which we can only attribute some weaker results:

\begin{itemize}  
\item \textbf{Theorem 3.1 (Kuroda)}. If $A$ contains no universal quantifiers, then  
$\vdash_i \neg \neg A \iff \vdash_c A$ \cite[pg.~22]{22}.

\item \textbf{Theorem 3.2 (Glivenko)}. If $A$ contains no universal quantifiers, then 
$\vdash_i \neg A \iff \vdash_c \neg A$ \cite[pg.~22]{22}. 

\end{itemize}

There are many double-negation translations between classical and intuitionistic logic, and those defined by Gödel, Gentzen, Kolmogorov, Kuroda and Krivine are the most prominent in the literature. Recently, a comparative study \cite{22} has established that Kuroda’s and Krivine’s translations can be obtained by successive simplifications of Kolmogorov’s initial definitions, which involves a procedure that uses intuitionistic equivalences in order to progressively eliminate negated formulas of the initial definitions and make new translations that, although equivalent to the first, use less negation symbols in their definitions. The same study indicates that, regarding the quantity of unnecessary negations that are used on definitions, Godel’s and Gentzen’s translations are intermediary in relation to Kolmogorov’s , Kuroda’s and Krivine’s translations, and that Kuroda's and Krivine's cannot be further simplified with new iterations of the same procedure. Therefore, the translations of Kuroda and Kivine are “minimal” with respect to the gross amount of negated formulas used in the definitions.

On the other hand, translations of intuitionistic logic in minimal logic are mainly focused on enabling the introduction of arbitrary formulas into the system whenever the constant $\bot$ is derivable, which usually involves the manipulation of operators $\to$ and $\bot$. In a study on this topic, Prawitz and Malmnäs established that a interpretation of this kind can be made by substituting all the formulas and subformulas of type B used in a minimally valid inference $\Gamma \vdash_m A$ by $B \lor \bot$\cite[pg.~219]{4} or, alternatively, uniformly replacing all the formulas (and subformulas) of the type $A \to B$ with formulas of the type $A \to (B \lor \bot)$ and all formulas/subformulas of type $\forall x A$ with formulas of the type $\forall x (A \lor \bot)$ \cite{4}.

These results are particularly interesting because, when Johansson and Heyting discussed their philosophical divergences through letters, the two of them initially seemed to disagree precisely over what would be the correct constructive interpretation of the conditional operator in the presence of a proof of the impossibility of its antecedent. Heyting interpreted formulas such as $A \to B$ as “Either the solution of B can be reduced to the solution of A, or A is impossible”, whilst Johansson rejected the possibility of the conditional being valid in the hypothesis that A is impossible \cite[pg.~7]{17}. Johansson insisted that the conditional should be used in its strict version, meaning only “The solution of B can be reduced to the solution of A”, albeit he agreed that his logic would be equivalent to Heyting’s if no inconsistency were to be derived or used on any derivation\footnote{“In short, my position presently is as follows: derivations according to the rules of usual intiutionistic logic gives us the sentences that will be valid as soon as the consistency is proved.”\cite[pg.~10]{17}}. When he attempted to express his discordance to Heyting in formal terms, Johansson specifically used the equivalences $(A \to B \iff A \to_m(B \lor \bot))$ and  $(A \to B \iff ( A \to_m B ) \lor \neg A)$\cite[pg.~8]{17} (where $\to$ represents the intuitionistic conditional and $\to_m$ represents the minimal conditional) to try to characterize the intuitionistic implication and point out a few errors and extrapolations that, in his vision, Heyting might be making in his interpretation of conditional formulas, and the second codification was proven by himself to be more adequate for the representation of the intuitionistic idea of the conditional.

This divergence becomes evident in the axiomatic characterization of intuitionistic and minimal logic, where we can obtain the latter from the first simply by removing the axiom $\neg A \to ( A \to B)$. Additionally, concerning the possibility of intuitive justification of this axiom, Johansson’s notes on the counterintuitive character of the inferences it authorizes seemed to be partially accepted by Heyting, who mentions the divergence in his main publishing on this topic, as we have seen on section 1.3.

Thus, while the main approximation factor between classical and intuitionistic logic is the language fragment made by formulas that have negation as their main sign (that is, formulas of the kind $A \to \bot$), intuitionistic and minimal logic have the language fragment that does not contain $\bot$ as their unifying point, which seems to suggest a special importance of the constant $\bot$ (used both on the constructive definitions of inconsistency and of negation) or of equivalent formulas (such as $A \land \neg A$) to the establishment of common points between the three logics.

The results we have presented in this section must be used not only as subsidies for the definition of ecumenical operators, but also as guides to our intuition about the differences between the three systems, as well as the best ways of interpreting the distinctive elements of every one of these logics in every other one. Therefore, after establishing this formal and informal preliminary framework, we will now analyze and define a few properly ecumenical formal systems.


\section{\textit{Inferentialist} and \textit{Generalist} approaches}

At least two strategies can be adopted for the characterization of an ecumenical system, each possessing their own advantages and disadvantages. The first approach, which we will call \textit{inferentialist}, is used both by Prawitz in his definition of classical connectives for the intuitionistic logic \cite{7} and by Krauss in his constructive refinement of classical sequent calculus \cite{5}. The second, which we will call \textit{generalist}, is an original contribution of the present work and, as we will see, allows the creation of systems with some interesting characteristics, which seems to make it worth studying.

The inferentialist approach consists of adding rules of introduction and elimination for ecumenical operators, which are defined using formulas already present in the language of the logic being used as basis. Prawitz’s ecumenical rules, for instance, use the following definitions for classical disjunctions, implications and existential quantifiers, having as a base a system that uses language $L_c1$ and also accepts all the intuitionistic inferences:

\bigskip
\bigskip

 \begin{center}
    \begin{bprooftree}
    \AxiomC{[$(A) , (\neg B)$]}
    \noLine
    \UnaryInfC{.}
    \noLine
    \UnaryInfC{.}
    \noLine
    \UnaryInfC{.}
    \noLine
    \UnaryInfC{$\bot$}
    \RightLabel{\scriptsize{I $\to_c$}}
    \UnaryInfC{$A \to_c B$}
 \end{bprooftree}
 \qquad \qquad
    \begin{bprooftree}
    \AxiomC{$A \to_c B$}
    \AxiomC{$A$}
    \AxiomC{$\neg B$}
    \RightLabel{\scriptsize{$E\to_c$}}
    \TrinaryInfC{$\bot$}
 \end{bprooftree}
 \end{center}
 
 \bigskip
 
 \begin{center}
    \begin{bprooftree}
    \AxiomC{[$(\neg A) , (\neg B)$]}
    \noLine
    \UnaryInfC{.}
    \noLine
    \UnaryInfC{.}
    \noLine
    \UnaryInfC{.}
    \noLine
    \UnaryInfC{$\bot$}
    \RightLabel{\scriptsize{I $\lor_{c}$}}
    \UnaryInfC{$A \lor_c B$}
 \end{bprooftree}
 \qquad \qquad
    \begin{bprooftree}
    \AxiomC{$A \lor_c B$}
    \AxiomC{$\neg A$}
    \AxiomC{$\neg B$}
    \RightLabel{\scriptsize{$E\lor_{c}$}}
    \TrinaryInfC{$\bot$}
 \end{bprooftree}
 \end{center}
 
 \bigskip
 
  \begin{center}
    \begin{bprooftree}
    \AxiomC{[$(\forall x \neg A)$]}
    \noLine
    \UnaryInfC{.}
    \noLine
    \UnaryInfC{.}
    \noLine
    \UnaryInfC{.}
    \noLine
    \UnaryInfC{$\bot$}
    \RightLabel{\scriptsize{I $\exists_{c}$}}
    \UnaryInfC{$\exists_c x A$}
 \end{bprooftree}
 \qquad \qquad
    \begin{bprooftree}
    \AxiomC{$\exists_c x A$}
    \AxiomC{$\forall x \neg A$}
    \RightLabel{\scriptsize{$E \exists_{c}$}}
    \BinaryInfC{$\bot$}
 \end{bprooftree}
 \end{center}
 
 \bigskip
 
   \begin{center}
    \begin{bprooftree}
    \AxiomC{[$\neg P(A)$]*}
    \noLine
    \UnaryInfC{.}
    \noLine
    \UnaryInfC{.}
    \noLine
    \UnaryInfC{.}
    \noLine
    \UnaryInfC{$\bot$}
    \RightLabel{\scriptsize{I $P_{c}$}}
    \UnaryInfC{$P_c (A)$}
 \end{bprooftree}
 \end{center}
 
 \bigskip
 
 * Where “A” is a sequence of individual parameters; see definition 4 from section 2.1.1..
 
A proof of the normalization theorem for the propositional fragment of this new logic can be found in a work recently published by Pereira and Rodriguez \cite{3}, together with proofs of its soundness and completeness with relation to Kripke’s semantics for intuitionistic logic. However, the same results still have not been established for the rule of the classical existential quantifier.
 
On the other hand, the generalist approach consists of adding general rules which allow the introduction of ecumenical versions of any formula. Thus, instead of directly defining assertion conditions for specific ecumenical connectives, the generalist approach aims to define assertion conditions for ecumenical formulas in general, so as we can introduce the remaining ecumenical operators as special cases of the general rule. The characterization of classical and intuitionistic logic in systems of natural deduction made by Prawitz, for instance, suggests a quite simple generalist ecumenical system for intuitionistic and classical logic, consisting of a system that uses language $L_c2$, accepts all the intuitionistic inferences and also accepts the following rule of inference:

\bigskip

 \begin{center}
    \begin{bprooftree}
    \AxiomC{[$\neg A$]}
    \noLine
    \UnaryInfC{.}
    \noLine
    \UnaryInfC{.}
    \noLine
    \UnaryInfC{.}
    \noLine
    \UnaryInfC{$\bot$}
    \RightLabel{\scriptsize{$I_c$}}
    \UnaryInfC{$A_c$}
 \end{bprooftree}
 \qquad \qquad
    \begin{bprooftree}
    \AxiomC{$A_c$}
    \AxiomC{$\neg A$}
    \RightLabel{\scriptsize{$E_c$}}
    \BinaryInfC{$\bot$}
 \end{bprooftree}
 \end{center}

 \bigskip

Where “A” can be any formula from the system.

Differently from what occurs with Prawitz’s classical predicates, this subscript is better interpreted as an autonomous logical constant, not as a qualifier of logical constants or of non-logical elements. The subscript is used to indicate the application of classical inference to a formula: $A_c$ must be visualized as a formula $A$ to which the inference \textit{reductio ad absurdum} was applied, just as  $\neg A$ is visualized as the introduction of an implication with antecedent $A$ and consequent $\bot$. If the \textit{reductio} rule is applied to a formula that already received an application of the \textit{reductio}, for instance, we will use the notation $A_{c_c}$, which would not make sense in Prawitz’s definitions, where the subscript can only be used once in predicates, disjunctions, implications and existential quantifiers.

The distinction indicates that, in this logic, the use of subscripts in different contexts is possibly due to similarities in the structure of the definitions. In Prawitz’s logic, the use of a subscript in disjunction and implication are merely notational commodities; it would be equally valid to define $\lor_c$ as $\curlyvee$ and $\to_c$ as $\supset$, two distinct logical constants that do not share graphical elements or share a stronger relation. In this system, however, $\lor_c$ and $\to_c$ represent the application of the same operation to two different formulas, just as $\neg (A \land B)$ and $\neg (A \to B)$ represent the possibility of obtaining derivations of $\bot$ from derivations of these two distinct formulas.

In order to make the notation more practical and aesthetically pleasant, we will begin to write the subscript right after the atom or connective to which it is applied. That way, formulas such as $(A \lor B)_c$ and $(A \to B)_c$ will be respectively replaced by $A \to_c B$ and $A \to_c B$, while formulas such as $\neg (B)_c$ and $((A)_c \land (B)_c)_c$ will be written as  $\neg B_c$ e $A_c \land_c B_c$.

This system (which we will now call CIE as the abbreviation for “Classical-Intuitionistic Ecumenism”) has a few interesting properties that apparently can be extended in a simple way to Prawitz’s ecumenical logic (which we will now call PE as the abbreviation for “Prawitz's Ecumenism”), as will be demonstrated in the next topic.

\subsection{Relations between CIE and PE}

Before analyzing common points between the two logics, we must establish a few definitions that will help us in dealing with the differences in the language of both systems.

\begin{itemize}
\item \textbf{Definitions - CIE}
\item[1.] If $A_c$ is a subformula of $B$, then $A$ is a subformula of $B$.
\item[2.] If $A_c$ is a subformula of $B$, then $A_c$ is a \textit{classical subformula} of $B$.
\item[2.1] If ($A \lor_c B$), ($A \to_c B$) or $(\exists_c x A)$ are subformulas of $C$, then we will respectively call, in each of these cases, $(A \lor_c B$), ($A \to_c B$), ($\exists_c x A$) \textit{PE-subformulas} of $C$.
\item [2.1.1.] A derivation in CIE is \textit{PE-acceptable} if and only if every classical subformula of any formula that occurs in the derivation is also a PE-subformula.
\end{itemize}

The notion of PE-acceptable derivations allows us to consider derivations in CIE that deal only with the connectives defined in PE, making it possible for us to steer away from problems related to the limited language of the latter, which does not contain classical versions of all operators. With that, we can establish the following result:
 
\begin{itemize}  
\item \textbf{Theorem 4}. There is a derivation $\Gamma \vdash A$ in PE if and only if there is an PE-acceptable derivation $\Gamma \vdash A$ in CIE.
\end{itemize}

Proof: 

Since introduction and elimination rules for classical operators are the only rules not shared by both systems, we can restrict our considerations to derivations that apply them.

($\Rightarrow$) Every application of a classical rule in PE can be transformed into an application of introduction and elimination rules for classical formulas in CIE, according to the following schemes:

\bigskip
\bigskip

 \begin{bprooftree}
     \AxiomC{$[\neg A^1]$}
     \AxiomC{$[\neg B^2]$}
     \BinaryInfC{$\Pi^1$}
    \UnaryInfC{$\bot$}
    \RightLabel{\scriptsize\{1\},\{2\}, I $\lor_c$}
    \UnaryInfC{$A \lor_c B$}
 \end{bprooftree}
  $\Rightarrow$
    \begin{bprooftree}
    \AxiomC{$[\neg (A\lor B)^1]$}
    \AxiomC{$[A^2]$}
    \UnaryInfC{$A\lor B$}
    \BinaryInfC{$\bot$}
    \RightLabel{{\scriptsize\{2\}}}
    \UnaryInfC{$\neg A$}
     \AxiomC{$[\neg (A\lor B)^1]$}
    \AxiomC{$[B^3]$}
    \UnaryInfC{$A\lor B$}
    \BinaryInfC{$\bot$}
    \RightLabel{{\scriptsize\{3\}}}
    \UnaryInfC{$\neg B$}
    \BinaryInfC{$\Pi^1$}
    \UnaryInfC{$\bot$}
    \RightLabel{{\scriptsize\{1\}, $I_c$}}
    \UnaryInfC{$A \lor_c B$}
 \end{bprooftree}

\bigskip
\bigskip

 \begin{bprooftree}
     \AxiomC{$\Pi^1$}
     \UnaryInfC{$A \lor_c B$}
     \AxiomC{$\Pi^2$}
     \UnaryInfC{$\neg A$}
     \AxiomC{$\Pi^3$}
     \UnaryInfC{$\neg B$}
    \RightLabel{\scriptsize{E $\lor_c$}}
    \TrinaryInfC{$\bot$}
 \end{bprooftree}
  $\Rightarrow$
    \begin{bprooftree}
       \AxiomC{$\Pi^1$}
       \UnaryInfC{$A \lor_c B$}
    \AxiomC{$[A \lor B^3]$}
    \AxiomC{$[A^1]$}
    \AxiomC{$\Pi^2$}
   \UnaryInfC{$\neg A$}
   \BinaryInfC{$\bot$}
       \AxiomC{$[B^2]$}
   \AxiomC{$\Pi^3$}
   \UnaryInfC{$\neg B$}
   \BinaryInfC{$\bot$}
   \RightLabel{{\scriptsize\{1\},\{2\}}}
   \TrinaryInfC{$\bot$}
   \RightLabel{{\scriptsize\{3\}}}
   \UnaryInfC{$\neg (A \lor B)$}
   \RightLabel{\scriptsize{$E_c$}}
   \BinaryInfC{$\bot$}
   \end{bprooftree}

\bigskip
\bigskip

 \begin{bprooftree}
     \AxiomC{$[A^1]$}
     \AxiomC{$[\neg B^2]$}
     \BinaryInfC{$\Pi^1$}
    \UnaryInfC{$\bot$}
    \RightLabel{\scriptsize\{1\},\{2\}, I $\to_{c}$}
    \UnaryInfC{$A \to_c B$}
 \end{bprooftree}
  $\Rightarrow$
  \begin{bprooftree}
    \AxiomC{$[\neg (A \to B)^2]$}
 \AxiomC{$[B^1]$}
 \UnaryInfC{$A \to B$}
 \BinaryInfC{$\bot$}
 \RightLabel{\scriptsize{\{1\}}}
 \UnaryInfC{$\neg B$}
 \AxiomC{$[A^3]$}
 \BinaryInfC{$\Pi^1$}
 \UnaryInfC{$\bot$}
 \UnaryInfC{$B$}
 \RightLabel{\scriptsize{\{3\}}}
 \UnaryInfC{$A \to B$}
 \AxiomC{$[\neg (A \to B)^2]$}
 \BinaryInfC{$\bot$}
 \RightLabel{\scriptsize{\{2\}, $I_c$}}
 \UnaryInfC{$A \to_c B$}
 \end{bprooftree}

\bigskip
\bigskip

 \begin{bprooftree}
     \AxiomC{$\Pi^1$}
     \UnaryInfC{$A \to_c B$}
     \AxiomC{$\Pi^2$}
     \UnaryInfC{$A$}
     \AxiomC{$\Pi^3$}
     \UnaryInfC{$\neg B$}
    \RightLabel{\scriptsize{E $\to_{c}$}}
    \TrinaryInfC{$\bot$}
 \end{bprooftree}
  $\Rightarrow$
    \begin{bprooftree}
\AxiomC{$\Pi^1$}
\UnaryInfC{$A \to_c B$}
\AxiomC{$[A^1]$}
\AxiomC{$[A \to B^2]$}
\BinaryInfC{$B$}
\AxiomC{$\Pi^3$}
\UnaryInfC{$\neg B$}
\BinaryInfC{$\bot$}
\RightLabel{\scriptsize{\{1\}}}
\UnaryInfC{$\neg A$}
\AxiomC{$\Pi^2$}
\UnaryInfC{$A$}
\BinaryInfC{$\bot$}
\RightLabel{\scriptsize{\{2\}}}
\UnaryInfC{$\neg (A \to B)$}
\RightLabel{\scriptsize{$E_c$}}
\BinaryInfC{$\bot$}
   \end{bprooftree}

\bigskip
\bigskip

\begin{center}

 \begin{bprooftree}
     \AxiomC{$[\forall x \neg Px^1]$}
     \UnaryInfC{$\Pi^1$}
     \UnaryInfC{$\bot$}
     \RightLabel{\scriptsize{I $ \exists_c$, \{1\}}}
     \UnaryInfC{$\exists_c x Px$}
 \end{bprooftree}
  $\Rightarrow$
    \begin{bprooftree}
    \AxiomC{$[Pa^1]$}
    \UnaryInfC{$\exists x Px$}
    \AxiomC{$[\neg \exists x Px^2]$}
    \BinaryInfC{$\bot$}
    \RightLabel{\scriptsize{\{1\}}}
    \UnaryInfC{$\neg Pa$}
    \UnaryInfC{$\forall x \neg Px$}
    \UnaryInfC{$\Pi^1$}
    \UnaryInfC{$\bot$}
    \RightLabel{\scriptsize{\{2\}, I $ \exists_c$}}
    \UnaryInfC{$\exists_c x Px$}
   \end{bprooftree}
   
 \end{center}
 
 \bigskip
 \bigskip
 
 \begin{center}

 \begin{bprooftree}
     \AxiomC{$\Pi^1$}
     \UnaryInfC{$\exists_c x Px$}
     \AxiomC{$\Pi^2$}
     \UnaryInfC{$\forall x \neg Px$}
     \RightLabel{\scriptsize{E $\exists_c$}}
     \BinaryInfC{$\bot$}
 \end{bprooftree}
  $\Rightarrow$
    \begin{bprooftree}
    \AxiomC{$\Pi^1$}
    \UnaryInfC{$\exists_c x Px$}
    \AxiomC{$\Pi^2$}
    \UnaryInfC{$\forall x \neg Px$}
    \UnaryInfC{$\neg Pa$}
    \AxiomC{$[Pa^1]$}
    \BinaryInfC{$\bot$}
    \AxiomC{$[\exists x Px^2]$}
    \RightLabel{\scriptsize{\{1\}}}
    \BinaryInfC{$\bot$}
    \RightLabel{\scriptsize{\{2\}}}
    \UnaryInfC{$\neg \exists x Px$}
    \RightLabel{\scriptsize{$E_c$}}
    \BinaryInfC{$\bot$}
   \end{bprooftree}
   
 \end{center}

\bigskip
\bigskip
\bigskip

We can successively apply these transformations if one of the derivations $\Pi$ in the original derivations also uses PE rules that are not CIE rules. If $\Pi$ has $\textit{n}$ usages of non-shared rules, the application of the procedures to any of them will have as the final result a derivation with $(n - 1)$ ) non-shared rules. Reiterating the process enough times, we will obtain a derivation that only uses rules accepted by CIE. Since all classical formulas that occur in these new derivations will also be of the kind ($A \lor_c B$), ($A \to_c B$) or $(\exists_c x P(x))$ because of PE’s restrict language and the format of the derivations obtained by these transformations, all these derivations are also PE-acceptable.

\bigskip

($\Leftarrow$). By definitions 2.1. and 2.1.1., all the applications of CIE’s classical formulas in an PE-acceptable derivation have the following format:

\bigskip
\bigskip
\bigskip

\begin{center}
\begin{bprooftree}
    \AxiomC{[$\neg (A \lor B)$]}
    \noLine
    \UnaryInfC{.}
    \noLine
    \UnaryInfC{.}
    \noLine
    \UnaryInfC{.}
    \noLine
    \UnaryInfC{$\bot$}
    \RightLabel{\scriptsize{$I_c$}}
    \UnaryInfC{$A \lor_c B$}
 \end{bprooftree}
 \qquad \qquad
 \begin{bprooftree}
    \AxiomC{[$\neg (A \to B)$]}
    \noLine
    \UnaryInfC{.}
    \noLine
    \UnaryInfC{.}
    \noLine
    \UnaryInfC{.}
    \noLine
    \UnaryInfC{$\bot$}
    \RightLabel{\scriptsize{$I_c$}}
    \UnaryInfC{$A \to_c B$}
 \end{bprooftree}
 \qquad \qquad
 \begin{bprooftree}
    \AxiomC{[$\neg (\exists x P(x))$]}
    \noLine
    \UnaryInfC{.}
    \noLine
    \UnaryInfC{.}
    \noLine
    \UnaryInfC{.}
    \noLine
    \UnaryInfC{$\bot$}
    \RightLabel{\scriptsize{$I_c$}}
    \UnaryInfC{$\exists_c x P(x)$}
 \end{bprooftree}
 \end{center}

\bigskip
\bigskip

\begin{center}
    \begin{bprooftree}
    \AxiomC{$A \lor_c B$}
    \AxiomC{$\neg (A \lor B)$}
    \RightLabel{\scriptsize{$E_c$}}
    \BinaryInfC{$\bot$}
 \end{bprooftree}
 \quad
     \begin{bprooftree}
    \AxiomC{$A \to_c B$}
    \AxiomC{$\neg (A \to B)$}
    \RightLabel{\scriptsize{$E_c$}}
    \BinaryInfC{$\bot$}
 \end{bprooftree}
 \quad
 \end{center}

\bigskip

\begin{center}
      \begin{bprooftree}
    \AxiomC{$\exists_c x P(x)$}
    \AxiomC{$\neg \exists x P(x)$}
    \RightLabel{\scriptsize{$E_c$}}
    \BinaryInfC{$\bot$}
 \end{bprooftree}
 \end{center}

\bigskip
\bigskip
\bigskip

Notably, all the derivations in CIE that were obtained in the previous step only contain applications of the classical rule that have this same structure, so that the obtainment of a new derivation in PE will also be a proof of equivalence between PE’s classical rules and independent rules for the connectives $\lor_c$, $\to_c$ and $\exists_c$ formulated by using the assertion conditions shown above.

\smallskip

In each one of these cases, we can make the following transformations:


\bigskip
\bigskip
\bigskip

 \begin{bprooftree}
     \AxiomC{$[\neg (A \lor B)^1]$}
    \UnaryInfC{$\Pi^1$}
    \UnaryInfC{$\bot$}
    \RightLabel{\scriptsize{\{1\}, I $ \lor_c$}}
    \UnaryInfC{$A \lor_c B$}
 \end{bprooftree}
  $\Rightarrow$
    \begin{bprooftree}
    \AxiomC{$[A \lor B^1]$}
    \AxiomC{$[A^2]$}
    \AxiomC{$[\neg A^3]$}
    \BinaryInfC{$\bot$}
    \AxiomC{$[B^4]$}
    \AxiomC{$[\neg B^5]$}
    \BinaryInfC{$\bot$}
    \RightLabel{\scriptsize{\{2\},\{4\}}}
    \TrinaryInfC{$\bot$}
    \RightLabel{\scriptsize{\{1\}}}
    \UnaryInfC{$\neg (A \lor B)$}
    \UnaryInfC{$\Pi^1$}
    \UnaryInfC{$\bot$}
    \RightLabel{\scriptsize{\{3\},\{5\}, I $\lor_c$, }}
    \UnaryInfC{$A \lor_c B$}
    
 \end{bprooftree}

\bigskip
\bigskip
\bigskip

 \begin{bprooftree}
     \AxiomC{$[\neg (A \to B)^1]$}
    \UnaryInfC{$\Pi^1$}
    \UnaryInfC{$\bot$}
    \RightLabel{\scriptsize{$I_c$, \{1\}}}
    \UnaryInfC{$A \to_c B$}
 \end{bprooftree}
  $\Rightarrow$
    \begin{bprooftree}
    \AxiomC{$[A \to B^1]$}
    \AxiomC{$[A^2]$}
    \BinaryInfC{$B$}
    \AxiomC{$[\neg B^3]$}
    \BinaryInfC{$\bot$}
    \RightLabel{\scriptsize{\{1\}}}
    \UnaryInfC{$\neg (A \to B)$}
    \UnaryInfC{$\Pi^1$}
    \UnaryInfC{$\bot$}
    \RightLabel{\scriptsize{\{2\},\{3\}, I $\to_c$}}
    \UnaryInfC{$A \to_c B$}
 \end{bprooftree}

\bigskip
\bigskip
\bigskip

 \begin{bprooftree}
  \AxiomC{$[\neg \exists x P(x)^1]$}
    \UnaryInfC{$\Pi^1$}
    \UnaryInfC{$\bot$}
    \RightLabel{\scriptsize{\{1\}, $I_c$}}
    \UnaryInfC{$\exists_c x P(x)$}
 \end{bprooftree}
  $\Rightarrow$
  \begin{bprooftree}
  \AxiomC{$[\forall x \neg Px^1]$}
  \UnaryInfC{$\neg Pa$}
  \AxiomC{$[Pa^2]$}
  \BinaryInfC{$\bot$}
  \AxiomC{$[\exists x Px^3]$}
  \RightLabel{\scriptsize{\{2\}}}
  \BinaryInfC{$\bot$}
  \RightLabel{\scriptsize{\{3\}}}
  \UnaryInfC{$\neg \exists x Px$}
  \UnaryInfC{$\Pi^1$}
  \UnaryInfC{$\bot$}
  \RightLabel{\scriptsize{\{1\}, I $\exists_c$}}
  \UnaryInfC{$\exists_c x Px$}
 \end{bprooftree}

\bigskip
\bigskip
\bigskip

 \begin{bprooftree}
     \AxiomC{$\Pi^1$}
     \UnaryInfC{$A \lor_c B$}
     \AxiomC{$\Pi^2$}
     \UnaryInfC{$\neg (A \lor B)$}
     \RightLabel{\scriptsize{$E_c$}}
     \BinaryInfC{$\bot$}
 \end{bprooftree}
  $\Rightarrow$
    \begin{bprooftree}
        \AxiomC{$\Pi^1$}
    \UnaryInfC{$A \lor_c B$}
    \AxiomC{$[A^1]$}
    \UnaryInfC{$A \lor B$}
    \AxiomC{$\Pi^2$}
    \UnaryInfC{$\neg (A \lor B)$}
    \BinaryInfC{$\bot$}
    \RightLabel{\scriptsize{\{1\}}}
    \UnaryInfC{$\neg A$}
        \AxiomC{$[B^2]$}
    \UnaryInfC{$A \lor B$}
    \AxiomC{$\Pi^2$}
    \UnaryInfC{$\neg (A \lor B)$}
    \BinaryInfC{$\bot$}
    \RightLabel{\scriptsize{\{2\}}}
    \UnaryInfC{$\neg B$}
    \RightLabel{\scriptsize{E $\lor_c$}}
    \TrinaryInfC{$\bot$}
   \end{bprooftree}

\bigskip
\bigskip
\bigskip

\begin{raggedleft}
 \begin{bprooftree}
 \hskip -20pt
     \AxiomC{$\Pi^1$}
     \UnaryInfC{$A \to_c B$}
     \AxiomC{$\Pi^2$}
     \UnaryInfC{$\neg (A \to B)$}
     \RightLabel{\scriptsize{$E_c$}}
     \BinaryInfC{$\bot$}
 \end{bprooftree}
  $\Rightarrow$
\begin{bprooftree}
    \AxiomC{$\Pi^1$}
    \UnaryInfC{$A \to_c B$}
    \AxiomC{$[A^2]$}
    \AxiomC{$[B^1]$}
    \UnaryInfC{$A \to B$}
    \AxiomC{$\Pi^2$}
    \UnaryInfC{$\neg (A \to B)$}
    \BinaryInfC{$\bot$}
    \RightLabel{\scriptsize{\{1\}}}
    \UnaryInfC{$\neg B$}
    \RightLabel{\scriptsize{E $\to_c$}}
    \TrinaryInfC{$\bot$}
    \RightLabel{\scriptsize{\{2\}}}
    \UnaryInfC{$\neg A$}
    \AxiomC{$[A^3]$}
    \BinaryInfC{$\bot$}
    \UnaryInfC{$B$}
    \RightLabel{\scriptsize{\{3\}}}
    \UnaryInfC{$A \to B$}
    \AxiomC{$\Pi^2$}
    \UnaryInfC{$\neg (A \to B)$}
    \BinaryInfC{$\bot$}
   \end{bprooftree}
   \end{raggedleft}

 \bigskip
 \bigskip

 \begin{bprooftree}
     \AxiomC{$\Pi^1$}
     \UnaryInfC{$\exists_c x A$}
     \AxiomC{$\Pi^2$}
     \UnaryInfC{$\neg \exists x A$}
     \RightLabel{\scriptsize{$E_c$}}
     \BinaryInfC{$\bot$}
 \end{bprooftree}
  $\Rightarrow$
    \begin{bprooftree}
    \AxiomC{$\Pi^2$}
    \UnaryInfC{$\neg \exists x A$}
    \AxiomC{$[A[x/a]^1]$}
    \UnaryInfC{$\exists x A$}
    \BinaryInfC{$\bot$}
    \RightLabel{\scriptsize{\{1\}}}
    \UnaryInfC{$\neg A [x/a]$}
    \UnaryInfC{$\forall x \neg A$}
    \AxiomC{$\Pi^1$}
    \UnaryInfC{$\exists_c x A$}
    \RightLabel{\scriptsize{E $\exists_c$}}
    \BinaryInfC{$\bot$}
   \end{bprooftree}
   
\bigskip
\bigskip
\bigskip

Therefore, this fragment of CIE is equivalent to PE, and all the rules in PE can be redefined so as to explicitly adopt the format of a proof by \textit{reduction ad absurdum}. $\square$

Since both systems introduce atomic formulas in the same way, we do not need to consider this in our results; the proof of equivalence of the derivations becomes trivial.

\subsubsection{A brief digression about PE: alternative rules for proof-theoretical semantics}


The creation of Prawitz’s PE system took place in a context of discussions about proof-theoretical semantics, in which derivations are analyzed through an inferentialist perspective\footnote{Prawitz briefly analyzes the inferentialist approach in \cite{7}, providing a context for the debate and exposing some criticisms already raised against that tendency, which has been growing lately.} and have their semantical properties defined by the inference rules allowed in the system. Since the semantic properties of a connective studied this way are directly dictated by the inferences allowed by their introduction and elimination rules, an analysis of the behavior of inferentialist rules, as well as the formats they may adopt, would be extremely valuable to those who begin studying the ecumenical approach aiming to perform this kind of analysis. In inferentialism, an equivalence proof between two rules is a proof that a certain connective can have its assertion conditions defined in more than one way - or, in other words, that the two or more assertion conditions possess the same semantic value because they define the same connective. Thus, we shall briefly deviate from our main objectives and outline a few considerations about the PE system’s rules.

First of all, we need to call attention to an interesting property of these rules: the exact number of negations in front of each formula is relatively irrelevant, as we only need to know if the quantity is an odd or an even number. This is trivial in the case of PE’s rule for disjunction (since negated formulas are intuitionistically equivalent to triple-negated formulas), but it can also be easily proven for the implication rules:

\bigskip
\bigskip
\bigskip

 \begin{center}
    \begin{bprooftree}
    \AxiomC{[$\neg \neg A , \neg B$]}
    \noLine
    \UnaryInfC{.}
    \noLine
    \UnaryInfC{.}
    \noLine
    \UnaryInfC{.}
    \noLine
    \UnaryInfC{$\bot$}
    \RightLabel{\scriptsize{I $\to_{dn}$}}
    \UnaryInfC{$A \to_c B$}
 \end{bprooftree}
 \qquad \qquad
    \begin{bprooftree}
    \AxiomC{$A \to_c B$}
    \AxiomC{$\neg \neg A$}
    \AxiomC{$\neg B$}
    \RightLabel{\scriptsize{$E\to_{dn}$}}
    \TrinaryInfC{$\bot$}
 \end{bprooftree}
 \end{center}
 
 \bigskip
\bigskip
\bigskip

Equivalence proof with PE’s rules for $\to_c$:

\bigskip
\bigskip
\bigskip

\begin{center}
    \begin{bprooftree}
    \AxiomC{$[A^1]$}
    \AxiomC{$[\neg B^2]$}
    \BinaryInfC{$\Pi^1$}
    \UnaryInfC{$\bot$}
    \RightLabel{{\scriptsize\{1\},\{2\}, I$\to_{c}$}}
    \UnaryInfC{$A \to_c B$}
 \end{bprooftree}
   $\Rightarrow$
    \begin{bprooftree}
    \AxiomC{$[A^1]$}
    \AxiomC{$[\neg B^2]$}
    \BinaryInfC{$\Pi^1$}
    \UnaryInfC{$\bot$}
    \RightLabel{{\scriptsize\{1\}}}
    \UnaryInfC{$\neg A$}
    \AxiomC{$[\neg \neg A^3]$}
    \BinaryInfC{$\bot$}
    \RightLabel{{\scriptsize\{2\},\{3\}, I$\to_{dn}$}}
    \UnaryInfC{$A \to_c B$}
\end{bprooftree}
 \end{center}

\bigskip
\bigskip

\begin{center}
    \begin{bprooftree}
    \AxiomC{$[\neg \neg A^1]$}
    \AxiomC{$[\neg B^2]$}
    \BinaryInfC{$\Pi^1$}
    \UnaryInfC{$\bot$}
    \RightLabel{{\scriptsize\{1\},\{2\}, I$\to_{dn}$}}
    \UnaryInfC{$A \to_c B$}
 \end{bprooftree}
   $\Rightarrow$
    \begin{bprooftree}
    \AxiomC{$[A^1]$}
    \AxiomC{$[\neg A^2]$}
    \BinaryInfC{$\bot$}
    \RightLabel{{\scriptsize\{2\}}}
    \UnaryInfC{$\neg \neg A$}
    \AxiomC{$[\neg B^3]$}
    \BinaryInfC{$\Pi^1$}
    \UnaryInfC{$\bot$}
    \RightLabel{{\scriptsize\{1\},\{3\}, I$\to_c$}}
    \UnaryInfC{$A \to_c B$}
\end{bprooftree}
 \end{center}

 \bigskip
\bigskip

  \begin{center}
    \begin{bprooftree}
    \AxiomC{$\Pi^1$}
    \UnaryInfC{$A \to_c B$}
    \AxiomC{$\Pi^2$}
    \UnaryInfC{$A$}
    \AxiomC{$\Pi^3$}
    \UnaryInfC{$\neg B$}
    \RightLabel{{\scriptsize $E \to_c$}}
    \TrinaryInfC{$\bot$}
 \end{bprooftree}
  $\Rightarrow$
    \begin{bprooftree}
        \AxiomC{$\Pi^1$}
    \UnaryInfC{$A \to_c B$}
    \AxiomC{$\Pi^2$}
    \UnaryInfC{$A$}
    \AxiomC{$[\neg A^1]$}
    \BinaryInfC{$\bot$}
    \RightLabel{{\scriptsize\{1\}}}
    \UnaryInfC{$\neg \neg A$}
    \AxiomC{$\Pi^3$}
    \UnaryInfC{$\neg B$}
    \RightLabel{{\scriptsize E$\to_{dn}$}}
    \TrinaryInfC{$\bot$}
\end{bprooftree}
 \end{center}

\bigskip
\bigskip
 
    \begin{bprooftree}
    \AxiomC{$\Pi^1$}
    \UnaryInfC{$A \to_c B$}
    \AxiomC{$\Pi^2$}
    \UnaryInfC{$\neg \neg A$}
    \AxiomC{$\Pi^3$}
    \UnaryInfC{$\neg B$}
    \RightLabel{{\scriptsize $E \to_{dn}$}}
    \TrinaryInfC{$\bot$}
 \end{bprooftree}
  $\Rightarrow$
    \begin{bprooftree}
            \AxiomC{$\Pi^1$}
    \UnaryInfC{$A \to_c B$}
    \AxiomC{$[A^1]$}
    \AxiomC{$\Pi^3$}
    \UnaryInfC{$\neg B$}
    \RightLabel{{\scriptsize E$\to_{c}$}}
    \TrinaryInfC{$\bot$}
    \RightLabel{{\scriptsize\{1\}}}
    \UnaryInfC{$\neg A$}
    \AxiomC{$\Pi^2$}
    \UnaryInfC{$\neg \neg A$}
    \BinaryInfC{$\bot$}
\end{bprooftree}

 \bigskip
 \bigskip
 \bigskip

Besides, there are many other rules demonstratively equivalent to the rules for classical implication in PE:

\bigskip
\bigskip
\bigskip

\medskip

\begin{center}
\begin{bprooftree}
\AxiomC{$[A]$}
\noLine
\UnaryInfC{.}
\noLine
\UnaryInfC{.}
\noLine
\UnaryInfC{.}
\noLine
\UnaryInfC{$\neg \neg B$}
\RightLabel{{\scriptsize{$I \to_1$}}}
\UnaryInfC{$A \to_c B$}
\end{bprooftree}
\qquad \qquad
\begin{bprooftree}
\AxiomC{}
\noLine
\UnaryInfC{}
\noLine
\UnaryInfC{}
\noLine
\UnaryInfC{}
\noLine
\UnaryInfC{}
\noLine
\UnaryInfC{}
\noLine
\UnaryInfC{$A \to_c B$}
\AxiomC{$A$}
\RightLabel{{\scriptsize{$E \to_1$}}}
\BinaryInfC{$\neg \neg B$}
\end{bprooftree}
\end{center}

\medskip

\begin{center}
\begin{bprooftree}
\AxiomC{$[\neg \neg A]$}
\noLine
\UnaryInfC{.}
\noLine
\UnaryInfC{.}
\noLine
\UnaryInfC{.}
\noLine
\UnaryInfC{$\neg \neg B$}
\RightLabel{{\scriptsize{$I \to_2$}}}
\UnaryInfC{$A \to_c B$}
\end{bprooftree}
\qquad \qquad
\begin{bprooftree}
\AxiomC{}
\noLine
\UnaryInfC{}
\noLine
\UnaryInfC{}
\noLine
\UnaryInfC{}
\noLine
\UnaryInfC{}
\noLine
\UnaryInfC{}
\noLine
\UnaryInfC{$A \to_c B$}
\AxiomC{$\neg \neg A$}
\RightLabel{{\scriptsize{$E \to_2$}}}
\BinaryInfC{$\neg \neg B$}
\end{bprooftree}
\end{center}

\medskip

\begin{center}
\begin{bprooftree}
\AxiomC{$[\neg B]$}
\noLine
\UnaryInfC{.}
\noLine
\UnaryInfC{.}
\noLine
\UnaryInfC{.}
\noLine
\UnaryInfC{$\neg A$}
\RightLabel{{\scriptsize{$I \to_3$}}}
\UnaryInfC{$A \to_c B$}
\end{bprooftree}
\qquad \qquad
\begin{bprooftree}
\AxiomC{}
\noLine
\UnaryInfC{}
\noLine
\UnaryInfC{}
\noLine
\UnaryInfC{}
\noLine
\UnaryInfC{}
\noLine
\UnaryInfC{}
\noLine
\UnaryInfC{$A \to_c B$}
\AxiomC{$\neg B$}
\RightLabel{{\scriptsize{$E \to_3$}}}
\BinaryInfC{$\neg A$}
\end{bprooftree}
\end{center}

\bigskip
\bigskip
\bigskip

In order to briefly prove the equivalence of all these rules, we will demonstrate that the introduction and elimination rules for classical implication in PE can be transformed into an application of the first rule from this list, showing right afterwards that each rule can be transformed into an application of the next rule and, finally, that the last rule can be transformed into an application of PE’s rule:

\bigskip
\bigskip
\bigskip

\begin{center}
\textbf{Introduction rules}
\end{center}

\bigskip

\begin{center}
 \begin{bprooftree}
     \AxiomC{$[A^1]$}
     \AxiomC{$[\neg B^2]$}
    \BinaryInfC{$\Pi^1$}
    \UnaryInfC{$\bot$}
    \RightLabel{\scriptsize{\{1\}, \{2\} I $ \to_c$}}
    \UnaryInfC{$A \to_c B$}
 \end{bprooftree}
  $\Rightarrow$
    \begin{bprooftree}
  \AxiomC{$[A^1]$}
     \AxiomC{$[\neg B^2]$}
    \BinaryInfC{$\Pi^1$}
    \UnaryInfC{$\bot$}
    \RightLabel{\scriptsize{\{2\}}}
    \UnaryInfC{$\neg \neg B$}
    \RightLabel{\scriptsize{\{1\}, I $ \to_1$}}
    \UnaryInfC{$A \to_c B$}
 \end{bprooftree}
 \end{center}

\bigskip
\bigskip
\bigskip

\begin{center}
 \begin{bprooftree}
     \AxiomC{$[A^1]$}
    \UnaryInfC{$\Pi^1$}
    \UnaryInfC{$\neg \neg B$}
    \RightLabel{\scriptsize{\{1\}, I $ \to_1$}}
    \UnaryInfC{$A \to_c B$}
 \end{bprooftree}
  $\Rightarrow$
    \begin{bprooftree}
      \AxiomC{$[A^1]$}
    \UnaryInfC{$\Pi^1$}
    \UnaryInfC{$\neg \neg B$}
    \AxiomC{$[\neg B^2]$}
    \BinaryInfC{$\bot$}
    \RightLabel{\scriptsize{\{1\}}}
    \UnaryInfC{$\neg A$}
    \AxiomC{$[\neg \neg A^3]$}
    \BinaryInfC{$\bot$}
    \RightLabel{\scriptsize{\{2\}}}
    \UnaryInfC{$\neg \neg B$}
    \RightLabel{\scriptsize{\{3\}, I $ \to_2$}}
    \UnaryInfC{$A \to_c B$}
 \end{bprooftree}
 \end{center}

\bigskip
\bigskip
\bigskip

\begin{center}
 \begin{bprooftree}
     \AxiomC{$[\neg \neg A^1]$}
    \UnaryInfC{$\Pi^1$}
    \UnaryInfC{$\neg \neg B$}
    \RightLabel{\scriptsize{\{1\}, I $ \to_2$}}
    \UnaryInfC{$A \to_c B$}
 \end{bprooftree}
  $\Rightarrow$
    \begin{bprooftree}
      \AxiomC{$[A^1]$}
      \AxiomC{$[\neg A^2]$}
      \BinaryInfC{$\bot$}
      \RightLabel{\scriptsize{\{2\}}}
      \UnaryInfC{$\neg \neg A$}
    \UnaryInfC{$\Pi^1$}
    \UnaryInfC{$\neg \neg B$}
    \AxiomC{$\neg B^3$}
    \BinaryInfC{$\bot$}
    \RightLabel{\scriptsize{\{1\}}}
    \UnaryInfC{$\neg A$}
    \RightLabel{\scriptsize{\{3\}, I $ \to_3$}}
    \UnaryInfC{$A \to_c B$}
 \end{bprooftree}
 \end{center}

\bigskip
\bigskip
\bigskip

\begin{center}
 \begin{bprooftree}
     \AxiomC{$[\neg B^1]$}
    \UnaryInfC{$\Pi^2$}
    \UnaryInfC{$\neg A$}
    \RightLabel{\scriptsize{\{1\}, I $ \to_3$}}
    \UnaryInfC{$A \to_c B$}
 \end{bprooftree}
  $\Rightarrow$
    \begin{bprooftree}
      \AxiomC{$[\neg B^1]$}
    \UnaryInfC{$\Pi^1$}
    \UnaryInfC{$\neg A$}
    \AxiomC{$[A^2]$}
    \BinaryInfC{$\bot$}
    \RightLabel{\scriptsize{\{1\}, \{2\}, I $ \to_c$}}
    \UnaryInfC{$A \to_c B$}
 \end{bprooftree}
 \end{center}

\bigskip
\bigskip
\bigskip

\begin{center}
\textbf{Elimination rules}
\end{center}

\bigskip

\begin{center}
    \begin{bprooftree}
    \AxiomC{$\Pi^1$}
    \UnaryInfC{$A \to_c B$}
    \AxiomC{$\Pi^2$}
    \UnaryInfC{$A$}
    \AxiomC{$\Pi^3$}
    \UnaryInfC{$\neg B$}
    \RightLabel{\scriptsize{E $ \to_c$}}
    \TrinaryInfC{$\bot$}
    \end{bprooftree}
    $\Rightarrow$
    \begin{bprooftree}
    \AxiomC{$\Pi^1$}
    \UnaryInfC{$A \to_c B$}
    \AxiomC{$\Pi^2$}
    \UnaryInfC{$A$}
    \RightLabel{\scriptsize{E $ \to_1$}}
    \BinaryInfC{$\neg \neg B$}
    \AxiomC{$\Pi^3$}
    \UnaryInfC{$\neg B$}
    \BinaryInfC{$\bot$}
    \end{bprooftree}
\end{center}

\bigskip
\bigskip
\bigskip

\begin{center}
    \begin{bprooftree}
    \AxiomC{$\Pi^1$}
    \UnaryInfC{$A \to_c B$}
    \AxiomC{$\Pi^2$}
    \UnaryInfC{$A$}
    \RightLabel{\scriptsize{E $ \to_1$}}
    \BinaryInfC{$\neg \neg B$}
    \end{bprooftree}
    $\Rightarrow$
    \begin{bprooftree}
    \AxiomC{$\Pi^1$}
    \UnaryInfC{$A \to_c B$}
    \AxiomC{$\Pi^2$}
    \UnaryInfC{$A$}
    \AxiomC{$[\neg A^1]$}
    \BinaryInfC{$\bot$}
    \RightLabel{{\scriptsize{\{1\}}}}
    \UnaryInfC{$\neg \neg A$}
    \RightLabel{\scriptsize{E $ \to_2$}}
    \BinaryInfC{$\neg \neg B$}
    \end{bprooftree}
\end{center}

\bigskip
\bigskip
\bigskip

\begin{center}
    \begin{bprooftree}
    \AxiomC{$\Pi^1$}
    \UnaryInfC{$A \to_c B$}
    \AxiomC{$\Pi^2$}
    \UnaryInfC{$\neg \neg A$}
    \RightLabel{\scriptsize{E $ \to_2$}}
    \BinaryInfC{$\neg \neg B$}
    \end{bprooftree}
    $\Rightarrow$
    \begin{bprooftree}
    \AxiomC{$\Pi^1$}
    \UnaryInfC{$A \to_c B$}
    \AxiomC{$[\neg B^1]$}
        \RightLabel{\scriptsize{E $ \to_3$}}
    \BinaryInfC{$\neg A$}
    \AxiomC{$\Pi^2$}
    \UnaryInfC{$\neg \neg A$}
    \BinaryInfC{$\bot$}
    \RightLabel{{\scriptsize{\{1\}}}}
    \UnaryInfC{$\neg \neg B$}
    \end{bprooftree}
\end{center}

\bigskip
\bigskip
\bigskip

\begin{center}
    \begin{bprooftree}
    \AxiomC{$\Pi^1$}
    \UnaryInfC{$A \to_c B$}
    \AxiomC{$\Pi^2$}
    \UnaryInfC{$\neg B$}
    \RightLabel{\scriptsize{E $ \to_3$}}
    \BinaryInfC{$\neg A$}
    \end{bprooftree}
    $\Rightarrow$
    \begin{bprooftree}
    \AxiomC{$\Pi^1$}
    \UnaryInfC{$A \to_c B$}
    \AxiomC{$[A^1]$}
        \AxiomC{$\Pi^2$}
    \UnaryInfC{$\neg B$}
    \RightLabel{\scriptsize{E $ \to_c$}}
    \TrinaryInfC{$\bot$}
    \RightLabel{{\scriptsize{\{1\}}}}
    \UnaryInfC{$\neg A$}
    \end{bprooftree}
\end{center}

\bigskip
\bigskip
\bigskip

These alternative rules are interesting not only for replacing the \textit{reductio} format of PE’s rule with a format that is closer to the introduction rule for the intuitionistic implication, but also for demonstrating that, from a proof-theoretical perspective, the functioning of the classical implication is strictly dependent on the functioning of negation in the system of natural deduction formulated by Prawitz\footnote{The same thing has been observed in \cite{3} regarding disjunction. However, these considerations must be limited to the specific characterization we attribute to classical, intuitionistic, and minimal connectives in the natural deduction systems we have presented, since it is also possible to differentiate the implications of the three logics without the use of negation in other contexts (using the Peirce's Law in order to differentiate the classical implication from constructive implications in an axiomatic system, for instance).}. Curiously enough, the intuitionistic equivalence between negation and triple-negation also makes the classical implication equivalent to an affirmation of the conditional based on the \textit{modus tollens} inference, such as demonstrated by the third rule.

On the other hand, PE’s rule for the classical disjunction is demonstrably equivalent to the following rules:

\bigskip
\bigskip
\bigskip

\begin{center}
\begin{bprooftree}
\AxiomC{$[\neg A]$}
\noLine
\UnaryInfC{.}
\noLine
\UnaryInfC{.}
\noLine
\UnaryInfC{.}
\noLine
\UnaryInfC{$\neg \neg B$}
\RightLabel{{\scriptsize{$I \to_1$}}}
\UnaryInfC{$A \lor_c B$}
\end{bprooftree}
\qquad \qquad
\begin{bprooftree}
\AxiomC{}
\noLine
\UnaryInfC{}
\noLine
\UnaryInfC{}
\noLine
\UnaryInfC{}
\noLine
\UnaryInfC{}
\noLine
\UnaryInfC{}
\noLine
\UnaryInfC{$A \lor_c B$}
\AxiomC{$\neg A$}
\RightLabel{{\scriptsize{$E \to_1$}}}
\BinaryInfC{$\neg \neg B$}
\end{bprooftree}
\end{center}

\medskip

\begin{center}
\begin{bprooftree}
\AxiomC{$[\neg B]$}
\noLine
\UnaryInfC{.}
\noLine
\UnaryInfC{.}
\noLine
\UnaryInfC{.}
\noLine
\UnaryInfC{$\neg \neg A$}
\RightLabel{{\scriptsize{$I \to_1$}}}
\UnaryInfC{$A \lor_c B$}
\end{bprooftree}
\qquad \qquad
\begin{bprooftree}
\AxiomC{}
\noLine
\UnaryInfC{}
\noLine
\UnaryInfC{}
\noLine
\UnaryInfC{}
\noLine
\UnaryInfC{}
\noLine
\UnaryInfC{}
\noLine
\UnaryInfC{$A \lor_c B$}
\AxiomC{$\neg B$}
\RightLabel{{\scriptsize{$E \to_1$}}}
\BinaryInfC{$\neg \neg A$}
\end{bprooftree}
\end{center}

\bigskip
\bigskip
\bigskip

The equivalence can be demonstrated with the same strategy used in the case of implication:

\bigskip
\bigskip
\bigskip

\begin{center}
    \textbf{Introduction rules}
\end{center}

\bigskip

\begin{center}
 \begin{bprooftree}
     \AxiomC{$[\neg A^1]$}
     \AxiomC{$[\neg B^2]$}
    \BinaryInfC{$\Pi^1$}
    \UnaryInfC{$\bot$}
    \RightLabel{\scriptsize{\{1\}, \{2\} I $ \lor_c$}}
    \UnaryInfC{$A \lor_c B$}
 \end{bprooftree}
  $\Rightarrow$
    \begin{bprooftree}
  \AxiomC{$[\neg A^1]$}
     \AxiomC{$[\neg B^2]$}
    \BinaryInfC{$\Pi^1$}
    \UnaryInfC{$\bot$}
    \RightLabel{\scriptsize{\{2\}}}
    \UnaryInfC{$\neg \neg B$}
    \RightLabel{\scriptsize{\{1\}, I $ \lor_1$}}
    \UnaryInfC{$A \lor_c B$}
 \end{bprooftree}
 \end{center}
 
 \bigskip
\bigskip
\bigskip

\begin{center}
 \begin{bprooftree}
     \AxiomC{$[\neg A^1]$}
    \UnaryInfC{$\Pi^1$}
    \UnaryInfC{$\neg \neg B$}
    \RightLabel{\scriptsize{\{1\} I $ \lor_1$}}
    \UnaryInfC{$A \lor_c B$}
 \end{bprooftree}
  $\Rightarrow$
    \begin{bprooftree}
  \AxiomC{$[\neg A^1]$}
    \UnaryInfC{$\Pi^1$}
    \UnaryInfC{$\neg \neg B$}
    \AxiomC{$[\neg B^2]$}
    \BinaryInfC{$\bot$}
    \RightLabel{\scriptsize{\{1\}}}
    \UnaryInfC{$\neg \neg A$}
    \RightLabel{\scriptsize{\{2\}, I $ \lor_2$}}
    \UnaryInfC{$A \lor_c B$}
 \end{bprooftree}
 \end{center}

 \bigskip
\bigskip
\bigskip

\begin{center}
 \begin{bprooftree}
     \AxiomC{$[\neg B^1]$}
    \UnaryInfC{$\Pi^1$}
    \UnaryInfC{$\neg \neg A$}
    \RightLabel{\scriptsize{\{1\} I $ \lor_2$}}
    \UnaryInfC{$A \lor_c B$}
 \end{bprooftree}
  $\Rightarrow$
    \begin{bprooftree}
  \AxiomC{$[\neg B^1]$}
    \UnaryInfC{$\Pi^1$}
    \UnaryInfC{$\neg \neg A$}
    \AxiomC{$[\neg A^2]$}
    \BinaryInfC{$\bot$}
    \RightLabel{\scriptsize{\{1\},\{2\}, I $ \lor_c$}}
    \UnaryInfC{$A \lor_c B$}
 \end{bprooftree}
 \end{center}
 
  \bigskip
\bigskip
\bigskip
 
 \begin{center}
    \textbf{Elimination rules}
\end{center}
 
  \bigskip
 
 \begin{center}
    \begin{bprooftree}
    \AxiomC{$\Pi^1$}
    \UnaryInfC{$A \lor_c B$}
    \AxiomC{$\Pi^2$}
    \UnaryInfC{$\neg A$}
    \AxiomC{$\Pi^3$}
    \UnaryInfC{$\neg B$}
    \RightLabel{\scriptsize{E $ \lor_c$}}
    \TrinaryInfC{$\bot$}
    \end{bprooftree}
    $\Rightarrow$
    \begin{bprooftree}
    \AxiomC{$\Pi^1$}
    \UnaryInfC{$A \lor_c B$}
    \AxiomC{$\Pi^2$}
    \UnaryInfC{$\neg A$}
    \RightLabel{\scriptsize{E $ \lor_1$}}
    \BinaryInfC{$\neg \neg B$}
    \AxiomC{$\Pi^3$}
    \UnaryInfC{$\neg B$}
    \BinaryInfC{$\bot$}
    \end{bprooftree}
\end{center}

 \bigskip
\bigskip
\bigskip

 \begin{center}
    \begin{bprooftree}
    \AxiomC{$\Pi^1$}
    \UnaryInfC{$A \lor_c B$}
    \AxiomC{$\Pi^2$}
    \UnaryInfC{$\neg A$}
    \RightLabel{\scriptsize{E $ \lor_1$}}
    \BinaryInfC{$\neg \neg B$}
    \end{bprooftree}
    $\Rightarrow$
    \begin{bprooftree}
    \AxiomC{$\Pi^1$}
    \UnaryInfC{$A \lor_c B$}
    \AxiomC{$[\neg B^1]$}
    \RightLabel{\scriptsize{E $ \lor_2$}}
    \BinaryInfC{$\neg \neg A$}
    \AxiomC{$\Pi^3$}
    \UnaryInfC{$\neg A$}
    \BinaryInfC{$\bot$}
        \RightLabel{\scriptsize{\{1\}}}
    \UnaryInfC{$\neg \neg B$}
    \end{bprooftree}
\end{center}

 \bigskip
\bigskip
\bigskip

 \begin{center}
    \begin{bprooftree}
    \AxiomC{$\Pi^1$}
    \UnaryInfC{$A \lor_c B$}
    \AxiomC{$\Pi^2$}
    \UnaryInfC{$\neg B$}
    \RightLabel{\scriptsize{E $ \lor_2$}}
    \BinaryInfC{$\neg \neg A$}
    \end{bprooftree}
    $\Rightarrow$
    \begin{bprooftree}
    \AxiomC{$\Pi^1$}
    \UnaryInfC{$A \lor_c B$}
    \AxiomC{$\Pi^2$}
    \UnaryInfC{$\neg B$}
    \RightLabel{\scriptsize{E $ \lor_2$}}
    \AxiomC{$[\neg A^1]$}
    \RightLabel{\scriptsize{E $ \lor_c$}}
    \TrinaryInfC{$\bot$}
    \RightLabel{\scriptsize{\{1\}}}
    \UnaryInfC{$\neg \neg A$}
    \end{bprooftree}
\end{center}

\bigskip
\bigskip
\bigskip

Just like in the case of classical implication, disjunction is also equivalent to rules that allow the discarding of formulas. Although this observation puts the already known strength of the classical disjunction in evidence, it can strike some as rather strange, since disjunction is not usually seen as a connective which allows the discharge of hypothesis. Moreover, these equivalencies once more make it evident that the classical connectives depend on the behaviour of negations in order to assume the meaning which is usually attributed to them, demonstrating that negative formulas have an essential organizing and uniformizing role among classical inferential practices.

\subsection{Normalization, the subformula principle and other theorems}


The strategy employed by Prawitz in his proof of the normalization theorem for classical natural deduction \cite{18} strongly depends both on the existence of a difference in complexity between the premises and the conclusion of each rule (with the exceptions of disjunction and existential quantification) and on the existence of a certain symmetry between rules of introduction and of elimination, the latter being usually guaranteed by the principle of inversion\footnote{“Let $\alpha$ be an application of an elimination rule that has B as a consequence. Then, deductions that satisfy the sufficient condition (in the list above) for deriving the major premiss of $\alpha$, when combined with deductions of the minor premiss of $\alpha$ (if any), already “contain” \ a deduction of B; the deduction of B is thus obtainable directly from the given deductions without the addition of $\alpha$.” \cite[pg.~33]{18}}.

In the classical system, the problematic cases of disjunction and existential quantification (both of which are able to introduce formulas more complex than the connective which is being eliminated) can be disregarded without any problems, since the entire system can be defined, without any loss, with the use only of the rules for conjunction, implication, universal quantification and $\bot$\footnote{The classical system $C$ can be reduced to a system $C'$ which only use these connectives, as show by Prawitz in \cite{18}}. Admittedly, the rule $\bot_c$ is especially problematic because it cannot be removed or replaced, does not satisfy the principle of inversion, and also allows us to introduce as conclusions formulas that are less complex than the ones used as premises. Prawitz avoids these structural complications using reductions to demonstrate that we can consider just derivations in which the consequences of the rule $\bot_c$ are atomic, thus attenuating the “troubling” effects caused by the rule on the remaining cases.

This technique, however, cannot be used in CIE logic, as the syntactic distinction between classical and intuitionistic atoms creates a kind of register of each application of the rule $I_c$ in the very formulas to which the rule is applied. The mark left by this classical rule in an atom “$A$” after its transformation into $“A_c”$ can only be eliminated from the derivation by subsequent applications of the rule $E_c$, and we can no longer use the atoms and atomic conclusions from the process of \textit{reductio} indistinctly. Ultimately, this makes the final product of a derivation (specially of a normal derivation) strictly dependent on the step in which the classical rule was applied, so that the applications with more complex consequences cannot be reduced to derivations with applications that have ecumenical atoms as consequence.

In order to illustrate this point, we'll show Prawitz’s reduction for conjunctive formulas would work in CIE:

 \bigskip
 
 \begin{center}

 \begin{bprooftree}
 \AxiomC{$[A \land B^1]$}
 \UnaryInfC{$B$}
 \AxiomC{$[\neg B^2]$}
 \BinaryInfC{$\bot$}
 \RightLabel{\scriptsize{\{1\}}}
 \UnaryInfC{$\neg (A \land B)$}
 \UnaryInfC{$\Pi^1$}
 \UnaryInfC{$\bot$}
 \RightLabel{\scriptsize{\{2\}}}
 \UnaryInfC{$B_c$}
  \AxiomC{$[A \land B^3]$}
 \UnaryInfC{$A$}
 \AxiomC{$[\neg A^4]$}
 \BinaryInfC{$\bot$}
 \RightLabel{\scriptsize{\{3\}}}
 \UnaryInfC{$\neg (A \land B)$}
 \UnaryInfC{$\Pi^1$}
 \UnaryInfC{$\bot$}
 \RightLabel{\scriptsize{\{4\}}}
 \UnaryInfC{$A_c$}
 \BinaryInfC{$A_c \land B_c$}
   \end{bprooftree}
   
 \end{center}

\bigskip

The application of the classical rule to atoms generates a formula that is different from the one obtained with the application of the same rule to other kinds of formula. The introduction of the formula $A \land_c B$ by the rule $I_c$ can only be made by directly discarding the formula $\neg (A \land B)$, in such a way that the application of this rule to atoms gives us permanent reminders of the classical character of some fragments of the subderivations.


Fortunately, the introduction of a syntactic distinction between simple and ecumenical atoms also allows us to introduce a distinctive metric of complexity for both of them, which can also be used to minimize rule $\bot_c$'s erratic behavior and make it more palatable to those that work with proof theory. Using the same strategy as PEREIRA, L. and RODRIGUEZ, R. \cite{3}, we can substitute the traditional notion of a formula’s degree, which takes into account the number of logical connectives it contains, by a metric that effectively reflects the complexity introjected in the formulas by applications of the classical rule during a derivation:

\bigskip

\begin{itemize}  

\item[5.] \textbf{Definition}. The ecumenical degree \textit{ed} of a formula is calculated using the following criteria:
\subitem[5.1] \textit{ed}(A) = 0, for atomic A;
\subitem[5.2] \textit{ed}($\bot$) = 0;
\subitem[5.3] \textit{ed}($A \circ B$) = \textit{ed}(A) + \textit{ed}(B) + 1, for $\circ \in \{ \land, \lor, \to \}$;
\subitem[5.4] \textit{ed}($\neg A $) = \textit{ed}($A \to \bot $) = \textit{ed}(A) + 1;
\subitem[5.5] \textit{ed}($\circ Px$) = \textit{ed}(Px) + 1, for $ \circ \in \{ \exists , \forall$\};
\subitem[5.6] \textit{ed}($A_c$) = \textit{ed}(A) + 2.

\bigskip

\end{itemize}

In this new metric, CIE’s classical rules preserve the expected relation between the premises’ level of complexity and the conclusion’s level of complexity. With this, we can define the following reduction in order to eliminate classical maximal formulas\footnote{Although no definition of “\textit{maximal formulas}” was given in the preliminary text, this term is being used here in the usual sense, as a formula that is the conclusion of an introduction rule and the greater premise of an elimination rule or, more simply, as a formula that is introduced and immediately eliminated at a certain point of the derivation.}:

\bigskip
\bigskip
\bigskip

\begin{center}
\begin{bprooftree}
    \AxiomC{$\neg A$}
    \UnaryInfC{$\Pi^1$}
    \UnaryInfC{$\bot$}
    \UnaryInfC{$A_c$}
    \AxiomC{$\Pi^2$}
    \UnaryInfC{$\neg A$}
    \BinaryInfC{$\bot$}
\end{bprooftree}
$\Rightarrow$
\begin{bprooftree}
    \AxiomC{$\Pi^2$}
    \UnaryInfC{$\neg A$}
    \UnaryInfC{$\Pi^1$}
    \UnaryInfC{$\bot$}
\end{bprooftree}
\end{center}

\bigskip
\bigskip
\bigskip

Using the lemmas shown in \cite{3}, we can demonstrate that the maximal formulas originated from this reduction will have a smaller ecumenical degree than $A_c$', thus enabling the application of this strategy in the elaboration of normalization proofs for CIE.

In addition to making this new proof strategy possible, the specific format of this reduction suggests a simpler and broader approach for the proof of this kind of result. Since the reductions for $I_c$ and $E_c$ have the same format as the reductions for  $I \to$ and $E \to$ \cite[pg~37]{18}, we can get our results directly from the results already established for intuitionistic logic if we remove the classical rules introduced in CIE and use the following translation to represent these ecumenical formulas directly in intuitionistic logic:

\bigskip

\begin{itemize}
    \item [6.] \textbf{Definition}. $CIE[A_c] := \neg \neg A$
\end{itemize}

\bigskip

This transformation allow us to deal directly with intuitionistic logic, and the rules of introduction and elimination for $A_c$ can begin to be perceived as particular instances of the rules of introduction and elimination for the intuitionistic implication\footnote{A similar practice was adopted by Prawitz in his definition of negation, in which Gentzen’s definitions of negation started to be seen as special cases of implication \cite[pg.~21]{18}}:

\bigskip

 \begin{center}
    \begin{bprooftree}
    \AxiomC{[$\neg A$]}
    \noLine
    \UnaryInfC{.}
    \noLine
    \UnaryInfC{.}
    \noLine
    \UnaryInfC{.}
    \noLine
    \UnaryInfC{$\bot$}
    \RightLabel{\scriptsize{$I_c$}}
    \UnaryInfC{$A_c$}
 \end{bprooftree}
 \smallskip
 $\Leftrightarrow$
 \smallskip
 \begin{bprooftree}
    \AxiomC{[$\neg A$]}
    \noLine
    \UnaryInfC{.}
    \noLine
    \UnaryInfC{.}
    \noLine
    \UnaryInfC{.}
    \noLine
    \UnaryInfC{$\bot$}
    \RightLabel{\scriptsize{$I \to$}}
    \UnaryInfC{$ECI[A_c]$}
 \end{bprooftree}
  $\Leftrightarrow$
  \begin{bprooftree}
      \AxiomC{[$\neg A$]}
    \noLine
    \UnaryInfC{.}
    \noLine
    \UnaryInfC{.}
    \noLine
    \UnaryInfC{.}
    \noLine
    \UnaryInfC{$\bot$}
    \RightLabel{\scriptsize{$I \to$}}
    \UnaryInfC{$\neg \neg A$}
  \end{bprooftree}
 
\bigskip
\bigskip
\bigskip
 
     \begin{bprooftree}
   \AxiomC{$A_c$}
    \AxiomC{$\neg A$}
    \RightLabel{\scriptsize{$E_c$}}
    \BinaryInfC{$\bot$}
 \end{bprooftree}
 \smallskip
$\Leftrightarrow$
\smallskip
    \begin{bprooftree}
    \AxiomC{$ECI[A_c]$}
    \AxiomC{$\neg A$}
    \RightLabel{\scriptsize{$E \to$}}
    \BinaryInfC{$\bot$}
 \end{bprooftree}
 $\Leftrightarrow$
 \begin{bprooftree}
     \AxiomC{$\neg \neg A$}
    \AxiomC{$\neg A$}
    \RightLabel{\scriptsize{$E \to$}}
    \BinaryInfC{$\bot$}
 \end{bprooftree}
 \end{center}

 \bigskip

It is important to highlight that this definition does not make ecumenical formulas strictly equivalent to classical formulas, unless by “strict equivalence” we mean only $\vdash_c A \iff \vdash_{cie} ECI[A_c]$. A proof of equivalence (in the stronger sense) using the definitions presented would allow us to immediately obtain a proof of Glivenko’s two theorems for intuitionistic predicate logic, which is impossible due to the existence of counterexamples for the second one. This definition only intends to demonstrate the possibility of representing ecumenical formulas in the intuitionist system of natural deduction, which allows us to conclude that it is possible to directly interpret CIE in intuitionistic logic.


Considering this definition, since formulas of the type $A_c$ become a special case of negation and, in addition, the intuitionistic negation can be seen as a special case of intuitionistic implication, rules $I_c$ and $E_c$ become, transitively, special cases of implication, without any loss of generality. Furthermore, since the introduction rule for $A_c$ is transformed into an introduction rule and the elimination rule is transformed into an elimination rule, we immediately conclude that, if we determine that a derivation is \textit{normal} if and only if no connective is introduced and immediately eliminated\footnote{The concept of a “maximal formula” is informally presented in those terms in  \cite[pg.~187]{20}, but it does not receive a similar informal treatment in \cite{18}. ). In both cases, the formal definition indicates that a derivation is normal if and only if it does not contain maximal formulas, defined as those that are introduced by a rule and used as the major premise of another.} in the derivation, then we have that the normalization theory for CIE follows directly from the normalization theorem for intuitionistic logic, since we can transform CIE’s derivations into intuitionistic derivations, normalize these derivations and make the inverse transformations to obtain normal derivations in CIE\footnote{It is important that we use a kind of marker or graphic signal in all the double-negations obtained from formulas of the kind $A_c$ through this procedure; otherwise, we will not be capable of distinguishing, in the intuitionistic derivation, double-negations that were obtained through the transformation of classical formuls from double-negations that already were in the original derivation in CIE. If we effectively control which double-negations must be reconverted after the normalization, however, the procedure does not seem to bring any more difficulties.}.

Since all normalized derivations start to use only the original intuitionistic rules, this enables us to extend all the results already established for intuitionistic logic to CIE, including those of strong normalization \cite{23} and confluence \cite{24}\footnote{It seems that it may be possible to generalize this approach in a way that allows us to visualize the classical absurd rule as a special case of the introduction rule for implication, which would indicate that the proof of structural results for classical logic is also a special case of the same structural results for intuitionistic logic.}.

We can also establish the same results for PE with this technique by simply eliminating the rules for classical connectives from the system and reintroducing the same connectives through translations. According to the equivalences proven in Theorem 4, the following translation would be adequate for this purpose:

\bigskip

\begin{itemize}
    \item [7.] \textbf{Definitions}.
    \subitem[7.1] $PE[A \lor_c B] := \neg \neg (A \lor B)$,
    \subitem[7.2] $PE[A \to_c B] := \neg \neg (A \to B)$ 
    \subitem[7.3] $PE[\exists_c x Pc] := \neg \neg \exists x Px$ 
\end{itemize}

\bigskip

Example:

\bigskip
\bigskip
\bigskip

\begin{center}
    \begin{bprooftree}
    \AxiomC{$[\neg A]$}
    \AxiomC{$[\neg B]$}
    \noLine
    \BinaryInfC{.}
    \noLine
    \UnaryInfC{.}
    \noLine
    \UnaryInfC{.}
    \noLine
    \UnaryInfC{$\bot$}
    \RightLabel{\scriptsize{$I \lor_c$}}
    \UnaryInfC{$A \lor_c B$}
    \end{bprooftree}
    $\Leftrightarrow*$
    \begin{bprooftree}
     \AxiomC{$[\neg (A \lor B)]$}
    \noLine
    \UnaryInfC{.}
    \noLine
    \UnaryInfC{.}
    \noLine
    \UnaryInfC{.}
    \noLine
    \UnaryInfC{$\bot$}
    \RightLabel{$\scriptsize{I_c}$}
    \UnaryInfC{$A \lor_c B$}
    \end{bprooftree}
     $\Leftrightarrow$
        \begin{bprooftree}
     \AxiomC{$[\neg (A \lor B)]$}
    \noLine
    \UnaryInfC{.}
    \noLine
    \UnaryInfC{.}
    \noLine
    \UnaryInfC{.}
    \noLine
    \UnaryInfC{$\bot$}
    \RightLabel{$\scriptsize{I \to}$}
    \UnaryInfC{$\neg \neg (A \lor B)$}
    \end{bprooftree}

\end{center}

\bigskip
* See the proof of Theorem 4.
\bigskip
\bigskip
\bigskip

The previous definitions also allow us to retrieve the subformula principle for systems that contain ecumenical formulas, answering another questions formulated at the end of \cite{3}\footnote{It is also interesting to note that these definitions are equivalent to the translation between classical and intuitionistic logic used by Kolmogorov.}. This means that, even disregarding these definitions and reintroducing ecumenical rules for connectives and classical formulas in the system, we can create modified versions of the concept of subformula that are satisfied by PE and CIE, as long as this reformulated concept preserves the usual definitions of subformula and, additionally, determine that $\neg \neg A$ and all its subformulas are also subformulas of $A_c$.

\subsection{Representation of classical derivations}

The following derivations are valid in CIE, where $ A \iff B$ is considered to be an abbreviation of $((A \to B) \land (B \to A))$ (proofs in the appendix):


\bigskip

A1. $A \vdash A_c$

A2. $\vdash A_c \iff A_{c_c}$

A3. $\vdash \bot_c \iff \bot$

A4. $\vdash \neg A \iff \neg_c A$

A5. $A \land_c B \vdash A_c$

A6. $A \land_c B \vdash B_c$

A7. $A_c, B_c \vdash A \land_c B$

A8. $A_c \vdash B_c \ \Rightarrow \ \vdash A \to_c B$

A9. $A_c, A \to_c B \vdash B_c$

A10. $\forall_c x P_c A \vdash P_c A[x/a]$, for any “a”, where “A” represents the \textit{n}

parameters and individual variables written after the n-ary predicate “P”.

A11. $\Gamma \vdash P_c A[x/a] \Rightarrow \Gamma \vdash \forall_c x P_c A[a/x]$, where “a” meets the

 requirements of $I \forall$ and “A” is representing the \textit{n} parameters and 
 
 individual variables written after the  n-ary predicate “P”.

A12. $\bot \vdash A_c$

A13. $\neg_c A \vdash \bot \ \Rightarrow \ \vdash A_c$

\bigskip

We can use these derivations to prove an interesting result between classical logic and CIE:

\begin{itemize}
\item \textbf{Theorem 5}. If there is a derivation $\Gamma \vdash_c A$, then there is a derivation $\Gamma_c \vdash_{cie} A^c$, where $\Gamma_c$ and $A^c$ are obtained from $\Gamma$ and $A$ through the substitution of at least one subformula of a formula from  $\Gamma$ and $A$ by subformulas with the classical subscript in CIE.
\end{itemize}

\textbf{Proof:} 

As indicated by Prawitz  \cite[pg.~39]{18}, for each classical derivation $\Gamma \vdash A$, there is an equivalent derivation of $A'$ from $\Gamma'$ in $C'$ logic, which consists of all the rules in the classical system with the exception of the rules for disjunction and existential quantification. We shall consider only the derivations made in C’ in our transformations.

If we replace all subformulas of all formulas from a derivation for its classical versions, the resulting structure will allow us to use the designated equivalences in order to immediately obtain a derivation in CIE. This can be visualized in the derivation below, in which each inference, in addition to having the same inferential structure as one of the rules of C’, is justified either by a CIE rule or by the derivations already established in A1-A12,:

\bigskip

\begin{center}
    \begin{bprooftree}
    \AxiomC{$[Pa^1]$}
    \AxiomC{$Pb^2$}
    \BinaryInfC{$Pa \land Pb$}
    \UnaryInfC{$Pb$}
    \AxiomC{$\neg Pb^3$}
    \BinaryInfC{$\bot$}
    \UnaryInfC{$Pc$}
    \UnaryInfC{$\forall x Px$}
    \UnaryInfC{$Pd$}
    \RightLabel{\scriptsize{\{1\}}}
    \UnaryInfC{$Pa \to Pd$}
    \end{bprooftree}
    $\Rightarrow$
        \begin{bprooftree}
    \AxiomC{$[P_ca^1]$}
    \AxiomC{$P_cb^2$}
    \BinaryInfC{$\Pi^{A7}$}
    \UnaryInfC{$Pa \land_c Pb$}
    \UnaryInfC{$\Pi^{A6}$}
    \UnaryInfC{$P_cb$}
    \AxiomC{$\neg P_cb^3$}
    \BinaryInfC{$\bot$}
    \UnaryInfC{$\Pi^{A12}$}
    \UnaryInfC{$P_cc$}
    \UnaryInfC{$\Pi^{A11}$}
    \UnaryInfC{$\forall_c x P_cx$}
    \UnaryInfC{$\Pi^{A10}$}
    \UnaryInfC{$P_cd$}
    \RightLabel{\scriptsize{\{1\}}}
    \UnaryInfC{$\Pi^{A8}$}
    \UnaryInfC{$Pa \to_c Pd$}
    \end{bprooftree}
\end{center}

\bigskip
\bigskip
\bigskip

\begin{center}
    \begin{bprooftree}
    \AxiomC{$A \to B^1$}
    \AxiomC{$A^2$}
    \BinaryInfC{$B$}
    \AxiomC{$\neg B^3$}
    \BinaryInfC{$\bot$}
    \RightLabel{\scriptsize{\{3\}}}
    \UnaryInfC{$B$}
    \end{bprooftree}
    $\Rightarrow$
        \begin{bprooftree}
            \AxiomC{$A_c \to_c B_c^1$}
    \AxiomC{$A_c^2$}
    \BinaryInfC{$\Pi^{A9}$}
    \UnaryInfC{$B_{cc}$}
    \UnaryInfC{$\Pi^{A2}_\Leftarrow$}
    \UnaryInfC{$B_c$}
    \AxiomC{$\neg_c B^3$}
    \UnaryInfC{$\Pi^{A4}_\Leftarrow$}
    \UnaryInfC{$\neg B$}
    \BinaryInfC{$\bot$}
    \UnaryInfC{$\Pi^{13}$}
    \RightLabel{\scriptsize{\{3\}}}
    \UnaryInfC{$B_c$}
    \end{bprooftree}
\end{center}

\bigskip
\bigskip

This procedure can be used to replace, for instance, all applications of $I \land$ with premises $A$ and $B$ and conclusion $A \land B$ for derivations of $A \land_c B$ with premises $A_c$ and $B_c$. If we apply this process to all the remaining rules of C’, we will obtain a derivation in CIE that has desired format. Finally, if the subformulas of classical formulas are also classical, we can eliminate all the double subscripts (I.g.: we can use a formula $A_c \land_c B_c$ in order to obtain $A_{cc}$ and use $A2 \Leftarrow$ in order to obtain $A_c$), so as to make it possible to obtain a classical derivation with the desired format, regardless if the subformulas have subscripts or not. $\square$

Intuitively, the proof demonstrates that a derivation in CIE in which only classical formulas are used itsequivalent to a derivation in classical logic, since the relations A1-A12 allows us to create derived rules that possess the same format as the original rules from the system, even though they only deal with classical premises and conclusions.

Due to structural reasons, the introduction rule for the universal quantifier stands out from the remaining rules; it does not have a classical equivalent similar to those proven in relations A1-A9. We cannot use a derivation from $P_c a$ in order to introduce a formula $\forall_c Px$, although we can introduce $\forall x P_c x$ and $\forall_c x P_c x$. In a certain way, the predicates are “marked” by applications of the rule $I_c$, and this mark, which disappears in the remaining rules, is preserved by applications of the rule $I \forall$. 

This seems to explain both the specific format of the translation defined by Kuroda and the impossibility of generalizing Glivenko’s results for intuitionistic predicates logic, since some classically valid and intuitionistically invalid derivations necessarily contain internal applications of the rule $I_c$ that precede the introduction of universal quantifiers. A good example of that is the traditional derivation of  $\vdash_c \forall x (Px \lor \neg Px)$, which has the following format:

\bigskip
\bigskip
\bigskip

    \begin{center}
    \begin{bprooftree}
    \AxiomC{$[Pa^1]$}
    \UnaryInfC{$Pa \lor \neg Pa$}
    \AxiomC{$[\neg (Pa \lor \neg Pa)^2]$}
    \BinaryInfC{$\bot$}
    \RightLabel{\scriptsize{\{1\}}}
    \UnaryInfC{$\neg Pa$}
    \UnaryInfC{$Pa \lor \neg Pa$}
    \AxiomC{$[\neg (Pa \lor \neg Pa)^2]$}
    \BinaryInfC{$\bot$}
    \RightLabel{\scriptsize{$\bot_c$, \{2\}}}
    \UnaryInfC{$Pa \lor \neg Pa$}
    \UnaryInfC{$\forall x (Px \lor \neg Px)$}
    \end{bprooftree}
    \end{center}

\bigskip
\bigskip
\bigskip

It is not possible to reformulate this derivation in such a way that the introduction of the universal quantifier happens after the application of the rule $\bot_c$, which allows us to establish  $\vdash_e \forall x (Px \lor_c \neg Px)$ and $\vdash_e \forall_c x (Px \lor_c \neg Px)$, but not $\vdash_e \forall_c x (Px \lor \neg Px)$. With this, if we interpret $A_c$ as $\neg \neg A$, since these internal applications keep the double-negation inside the scope of the universal quantifier after its introduction, we must introduce a new double-negation – this time external – in order to make this formula display the same classical behavior already established by Glivenko’s theorem, just like all the remaining doubly-negated intuitionistic formulas.

  \chapter{Ecumenical formal systems: intuitionistic and minimal logic}

\section{The PME and IME systems}

Similarly to intuitionistic logic, minimal logic admits both a generalist and an inferentialist approach, which can be inspired both by the translation functions defined between the two logics and by Johansson’s characterizations of Heyting’s position \cite[pg.~8]{17}.). A possible codification of the inferentialist system, which we will call PME, can be obtained through the use of language $L_I1$ and by adopting the definitions made on the previous chapter plus the following rules - besides, of course, the ones already accepted by minimal logic:

\begin{center}

Inferentialist rules for the intuitionist conditional:

\bigskip
\bigskip
\bigskip

\begin{bprooftree}
\AxiomC{$[A]$}
\noLine
\UnaryInfC{.}
\noLine
\UnaryInfC{.}
\noLine
\UnaryInfC{.}
\noLine
\UnaryInfC{$B \lor \bot$}
\RightLabel{\scriptsize{I $\to_i$}}
\UnaryInfC{$A \to_i B$}
\end{bprooftree}
\begin{bprooftree}
\AxiomC{$A \to_i B$}
\AxiomC{$A$}
\RightLabel{\scriptsize{$E \to_i$}}
\BinaryInfC{$B \lor \bot$}
\end{bprooftree}
\end{center}

\bigskip
\bigskip
\bigskip

\begin{center}
Inferentialist rules for the intuitionistic universal quantifier:

\bigskip
\bigskip
\bigskip

\begin{bprooftree}
\AxiomC{$A \lor \bot$}
\RightLabel{\scriptsize{$I \forall_i$}}
\UnaryInfC{$\forall_i x A [a/x]$}
\end{bprooftree}
\begin{bprooftree}
\AxiomC{$\forall_i x A$}
\RightLabel{\scriptsize{$E \forall_i$}}
\UnaryInfC{$(A \lor \bot)[x/a]$}
\end{bprooftree}
\end{center}

\bigskip
\bigskip
\bigskip

Restrictions on rule {\scriptsize{I $\forall_i$}}: the individual parameter “a” \ does not occur in any hypothesis of which “$(A \lor \bot)”$ depends on. 

Unfortunately, the use of disjunction in order to determine assertion conditions for the intuitionist conditional seems to be a rather unavoidable complication. At first, we can imagine the implication is definable in terms of two rules with a format similar to those of the rules for implication, such as the following:

\bigskip
\bigskip
\bigskip

\begin{bprooftree}
\AxiomC{$[A]$}
\noLine
\UnaryInfC{.}
\noLine
\UnaryInfC{.}
\noLine
\UnaryInfC{.}
\noLine
\UnaryInfC{$B$}
\RightLabel{\scriptsize{I $\to_i$1}}
\UnaryInfC{$A \to_i B$}
\end{bprooftree}
\begin{bprooftree}
\AxiomC{$[A]$}
\noLine
\UnaryInfC{.}
\noLine
\UnaryInfC{.}
\noLine
\UnaryInfC{.}
\noLine
\UnaryInfC{$\bot$}
\RightLabel{\scriptsize{I $\to_i$2}}
\UnaryInfC{$A \to_i B$}
\end{bprooftree}
\begin{bprooftree}
\AxiomC{$A \to_i B$}
\AxiomC{$A$}
\AxiomC{$[B]$}
\noLine
\UnaryInfC{.}
\noLine
\UnaryInfC{.}
\noLine
\UnaryInfC{.}
\noLine
\UnaryInfC{$C$}
\AxiomC{$[\bot]$}
\noLine
\UnaryInfC{.}
\noLine
\UnaryInfC{.}
\noLine
\UnaryInfC{.}
\noLine
\UnaryInfC{$C$}
\RightLabel{\scriptsize{$E \to_i$}}
\QuaternaryInfC{$C$}
\end{bprooftree}

\bigskip
\bigskip
\bigskip


These rules define the first equivalence used by Johansson to characterize Heyting’s position \cite[pg.~8]{17}. Consequently, since it makes the intuitionist implication $(A \to_i B)$ equivalent to  $(A \to B) \lor (A \to \bot)$\footnote{The proof of equivalence is simple, but not relevant to our discussion.}, the definition of the conditional in these terms is not equivalent to the previous definition, since  $(A \to B) \lor (A \to \bot)$ is not equivalent to $(A \to (B \lor \bot))$ in minimal logic. Therefore, these definitions deal with the same complications found by Johansson in his letters: $(A \land (A \to_i B ) \to_i B)$, just like $((A \to_i C) \land (B \to_i C)) \to_i ((A \lor B) \to_i C)$, are no longer formulas that can be derived in the system without depending on any hypothesis.

The definition of the intuitionistic conditional in these terms also prevents the operator from satisfying \textit{modus ponens}; a proof of $A$ together with a proof of  $A \to_i B$ would not necessarily give us a proof of $B$, as it may lead us only to a proof of $\bot$. In order to always obtain a proof of $B$ from a proof of  $B \lor \bot$ (and, thus, a proof of $B$, obtained from a proof of $A$ and a proof of $A \to_i B$), we would need a rule that codifies the \textit{ex falso sequitur quodlibet} (EFQ) principle and allows us to obtain $B$ from $\bot$, but is expressly rejected by minimal logic.


This exemplifies and clarifies Johansson’s assertions that, under a minimal perspective, the functioning of the implication in the format developed by intuitionists is conditioned to the absence of derivations of $\bot$ in the system. In the absence of the EFQ rule, we can only demonstrate the possibility of using the formulas $A$ and $A \to_i B$ in order to obtain $B$ if we had the guarantee that there are no derivations of $\bot$. Since a derivation of $B \lor \bot$ is constructively equivalent to a derivation of $B$ or a derivation of $\bot$, if there isn’t any derivation of $\bot$ in the system, we can use the implication and the antecedent in order to directly obtain $B$, since it would then become the only disjoint obtainable after the initial restriction. In the lack of restrictions like this, nothing could assure us that, instead of having a procedure that makes significant transformations of a proof of $A$ into a proof of $B$ in all cases, we have, in some cases, only a transformation of a proof of $A$ into a proof of $bot$, so that proofs of type $B$ could only be acquired through applications of the \textit{EFQ} rule.

Even though the ecumenical intuitionistic implication does not satisfy \textit{modus ponens}, it satisfies the \textit{modus tollens} inference (just like in the case of classical operators for intuitionistic logic), which only reiterates the idea of proximity between the three logics in the fragment of language where all the formulas are preceded by a negation:

\bigskip
\bigskip
\bigskip

\begin{center}
    \begin{bprooftree}
    \AxiomC{$A \to_i B^1$}
    \AxiomC{$A^2$}
    \BinaryInfC{$B \lor \bot$}
    \AxiomC{$B^3$}
    \AxiomC{$\neg B^4$}
    \BinaryInfC{$\bot$}
    \AxiomC{$\bot^5$}
    \RightLabel{\scriptsize{\{3\},\{5\}}}
    \TrinaryInfC{$\bot$}
    \RightLabel{\scriptsize{\{2\}}}
    \UnaryInfC{$\neg A$}
    \end{bprooftree}
\end{center}

\bigskip
\bigskip
\bigskip

Nevertheless, the rule allows us to obtain a simple and immediate proof of $(A \to_i (\neg A \to_i B))$, the only intuitionistic axiom that needs to be rejected so we can reach a hillbertian formulation of minimal logic:

\bigskip
\bigskip
\bigskip

\begin{center}
    \begin{bprooftree}
    \AxiomC{$A^1$}
    \AxiomC{$\neg A^2$}
    \BinaryInfC{$\bot$}
    \UnaryInfC{$B \lor \bot$}
    \RightLabel{\scriptsize{\{2\}}}
    \UnaryInfC{$\neg A \to_i B$}
    \UnaryInfC{($\neg A \to_i B) \lor \bot$}
    \RightLabel{\scriptsize{\{1\}}}
    \UnaryInfC{$A \to_i (\neg A \to_i B)$}
    \end{bprooftree}
\end{center}

\bigskip
\bigskip
\bigskip

It would also be possible to introduce  $(A \to (\neg A \to_i B))$ discharging the hypothesis $A$ right after the derivation of $(\neg A \to_i B)$, so that only the second implication necessarily needs to receive the subscript “i”.

\textit{Generalist} rules, on the other hand, are inspired both by the inferential format of the rule $I \bot$ and by the observation that minimal logic is a subsystem of intuitionistic logic. We can obtain the IME ecumenical generalist system for these logics by adopting language $L_i 2$ and adding the following rules to minimal logic:

\begin{center}
Generalist rules:

\bigskip
\bigskip
\bigskip

\begin{bprooftree}
\AxiomC{A}
\RightLabel{\scriptsize{$I_i$ 1}}
\UnaryInfC{$A_i$}
\end{bprooftree}
\begin{bprooftree}
\AxiomC{$\bot$}
\RightLabel{\scriptsize{$I_i$ 2}}
\UnaryInfC{$A_i$}
\end{bprooftree}
\begin{bprooftree}
\AxiomC{$A_i$}
\AxiomC{$[A]$}
\noLine
\UnaryInfC{.}
\noLine
\UnaryInfC{.}
\noLine
\UnaryInfC{.}
\noLine
\UnaryInfC{$C$}
\AxiomC{$[\bot]$}
\noLine
\UnaryInfC{.}
\noLine
\UnaryInfC{.}
\noLine
\UnaryInfC{.}
\noLine
\UnaryInfC{$C$}
\RightLabel{\scriptsize{$E_i$}}
\TrinaryInfC{$C$}
\end{bprooftree}

\bigskip
\bigskip
\bigskip
\end{center}

We will also use the same convention adopted for the classical subscript, writing, for instance, formulas such as $((A)_i \land B)_i$ as $(A_i \land_i B_i)$.

Strictly speaking, we would only need the rule that has $\bot$ as the premise in order to create a minimal-intuitionistic ecumenical system. However, this would make $A_i$ represent only formulas that are intuitionistically valid and that are not minimally valid, not the whole group of intuitionistically valid formulas. Therefore, this extended definition seems to be the most adequate for the objectives of this work.



\subsection{Asymmetrical representations in IME and PME}


Contrarily to what occurs between PE and CIE, ecumenical formulas defined in IME and PME are not directly equivalent. We can, however, still transform all inferences with the format of ecumenical rules in PME into derivations with a similar format which contain intuitionistic formulas in IME and, conversely, all ecumenical inferences in IME that introduce intuitionistic implications into derivations with a similar format in PME.

\begin{itemize}
\item \textbf{Theorem 6}. Every inference with the format of the rule $I \to_i$ in PME that introduces a formula $A \to_i B$ can be transformed into an inference of IME with conclusion $A \to B_i$, and the conclusion of the rule $E \to_i$ can be introduced in IME using formulas $A$ and $A \to B_i$ as premises.
\end{itemize}

Proof:

\bigskip
\bigskip
\bigskip

\begin{center}
\begin{bprooftree}
\AxiomC{$[A^1]$}
\UnaryInfC{$\Pi^1$}
\UnaryInfC{$B \lor \bot$}
\RightLabel{\scriptsize{\{1\}, I $\to_i$1}}
\UnaryInfC{$A \to_i B$}
\end{bprooftree}
$\Rightarrow$
\begin{bprooftree}
\AxiomC{$[A^1]$}
\UnaryInfC{$\Pi^1$}
\UnaryInfC{$B \lor \bot$}
\AxiomC{$[B^2]$}
\RightLabel{\scriptsize{$I_i 1$}}
\UnaryInfC{$B_i$}
\AxiomC{$[\bot^3]$}
\RightLabel{\scriptsize{$I_i 2$}}
\UnaryInfC{$B_i$}
\RightLabel{\scriptsize{\{2\},\{3\}}}
\TrinaryInfC{$B_i$}
\RightLabel{\scriptsize{\{1\}}}
\UnaryInfC{$A \to B_i$}
\end{bprooftree}
\end{center}

\bigskip
\bigskip
\bigskip

\begin{center}
\begin{bprooftree}
\AxiomC{$\Pi^1$}
\UnaryInfC{$A \to_i B$}
\AxiomC{$\Pi^2$}
\UnaryInfC{$A$}
\RightLabel{\scriptsize{$E \to_i$}}
\BinaryInfC{$B \lor \bot$}
\end{bprooftree}
$\Rightarrow$
\begin{bprooftree}
\AxiomC{$\Pi^3$}
\UnaryInfC{$A \to B_i$}
\AxiomC{$\Pi^2$}
\UnaryInfC{$A$}
\BinaryInfC{$B_i$}
\AxiomC{$[B^2]$}
\UnaryInfC{$B \lor \bot$}
\AxiomC{$[\bot^3]$}
\UnaryInfC{$B \lor \bot$}
\RightLabel{\scriptsize{\{2\},\{3\}, $E_i$}}
\TrinaryInfC{$B \lor \bot$}
\end{bprooftree}
\end{center}

\bigskip
$\square$
\bigskip
\bigskip

In order to prove theorems in the other direction, just like in the classical case, we need to focus on the language fragment shared by both systems:

\begin{itemize}
\item \textbf{Definitions - IME}
\item[1.] If $A_i$ is a subformula of $B$, then $A$ is a subformula of $B$.
\item[2.] If $A_i$ is a subformula of $B$, then $A_i$ is an \textit{intuitionistic subformula} of  $B$.
\item[2.1] If ($A \lor_i B$) or ($A \to_i B$) are subformulas of $C$, then, respectively in each case, we shall call $(A \lor_i B$) and ($A \to_i B$) \textit{PME-subformulas} of $C$.
\item [2.1.1.] A derivation in IME is \textit{PME-acceptable} if and only if every intuitionistic subformula of any formula that occurs in the derivation is also a PME-subformula.
\end{itemize}

\begin{itemize}
\item \textbf{Theorem 7}. Every PME-acceptable inference with the format of rule $I_i$ in IME which introduces a formula $A \to_i B$ can be transformed into a PME inference with conclusion $A \to_i B$.
\end{itemize}

Proof:

\begin{center}
    \begin{bprooftree}
    \AxiomC{$\Pi^1$}
    \UnaryInfC{$A \to B$}
    \RightLabel{$I_i$}
    \UnaryInfC{$A \to_i B$}
    \end{bprooftree}
    $\Rightarrow$
    \begin{bprooftree}
      \AxiomC{$\Pi^1$}
    \UnaryInfC{$A \to B$}
    \AxiomC{$[A^1]$}
    \BinaryInfC{$B$}
    \UnaryInfC{$B \lor \bot$}
    \RightLabel{\scriptsize{\{1\}, $I \to_i$}}
    \UnaryInfC{$A \to_i B$}
    \end{bprooftree}
\end{center}

\medskip

\begin{center}
    \begin{bprooftree}
    \AxiomC{$\Pi^1$}
    \UnaryInfC{$\bot$}
    \RightLabel{$I_i$}
    \UnaryInfC{$A \to_i B$}
    \end{bprooftree}
    $\Rightarrow$
    \begin{bprooftree}
      \AxiomC{$\Pi^1$}
    \UnaryInfC{$\bot$}
    \UnaryInfC{$B \lor \bot$}
    \AxiomC{$[A^1]$}
    \RightLabel{\scriptsize{\{1\}, $I \to_i$}}
    \BinaryInfC{$A \to_i B$}
    \end{bprooftree}
\end{center}

$\square$
\bigskip
\bigskip
\bigskip

The representation of IME’s rule of elimination in PME is specially problematic. In addition to the limitations that arise from the differences between the two logical systems, we also need to deal with the asymmetry which is present in the representation of one rule by the other, just like in the case of the rule of introduction in Theorem 7 (which does not need to deal with linguistic differences because language $L_I 2$ contains $L_I 1$). We cannot replace the inferentialist formula $A \to_i B$ for its generalist equivalent $A \to B_i$, since $B$ can be a formula that does not allow subscripts in PME’s language (atomic or conjunctive, for example).

These issues can be solved if $B \lor \bot$ adopts the same role as $B_i$ in the previous substitution – and such a change can be justified through the equivalence of ecumenical generalist formulas $B_i$ with minimal formulas of the type $B \lor \bot$.

\begin{itemize}
\item \textbf{Lemma 1}. In IME, a derivation of $A_i$ can always be transformed into a derivation of $A \lor \bot$, and vice-versa.
\end{itemize}

Proof:

\bigskip
\bigskip
\bigskip

\begin{center}
    \begin{bprooftree}
    \AxiomC{$\Pi^1$}
    \UnaryInfC{$A_i$}
    \end{bprooftree}
    $\Rightarrow$
    \begin{bprooftree}
        \AxiomC{$\Pi^1$}
    \UnaryInfC{$A_i$}
    \AxiomC{$[A^1]$}
    \UnaryInfC{$A \lor \bot$}
        \AxiomC{$[\bot^2]$}
    \UnaryInfC{$A \lor \bot$}
    \RightLabel{\scriptsize{\{1\},\{2\}, $E_i$}}
    \TrinaryInfC{$A \lor \bot$}
    \end{bprooftree}
\end{center}

\bigskip
\bigskip
\bigskip

\begin{center}
    \begin{bprooftree}
    \AxiomC{$\Pi^1$}
    \UnaryInfC{$A \lor \bot$}
    \end{bprooftree}
    $\Rightarrow$
    \begin{bprooftree}
        \AxiomC{$\Pi^1$}
    \UnaryInfC{$A \lor \bot$}
    \AxiomC{$[A^1]$}
    \UnaryInfC{$A_i$}
        \AxiomC{$[\bot^2]$}
    \UnaryInfC{$A_i$}
    \TrinaryInfC{$A_i$}
    \end{bprooftree}
\end{center}

\bigskip
$\square$
\bigskip
\bigskip

\begin{itemize}
\item \textbf{Theorem 8}. Every inference in IME with $E_i$'s format that eliminates $A \to_i B$\footnote{Considering the lack of a concept of “major premise”, we can say that “premises” are formulas that go immediately above the horizontal trace corresponding to the inference, and that a formula is eliminated by this rule if and only if the three premises are equal and the formula has the same format as them; else, the formula is the only premise different from the others. However, the context seems to make the term “elimination” clear enough to be used informally.} in a PME-acceptable derivation can be represented as a derivation of $C$ that uses as premise a derivation of $B \lor \bot$ from $A$.

\end{itemize}

\bigskip
\bigskip
\bigskip

    \begin{bprooftree}
    \AxiomC{$\Pi^1$}
    \UnaryInfC{$A \to_i B$}
    \AxiomC{$[A \to B^1]$}
    \UnaryInfC{$\Pi^2$}
    \UnaryInfC{$C$}
    \AxiomC{$[\bot^2]$}
    \UnaryInfC{$\Pi^3$}
    \UnaryInfC{$C$}
    \RightLabel{\scriptsize{\{1\}, \{2\}, $E_i$}}
    \TrinaryInfC{$C$}
    \end{bprooftree}
    $\Rightarrow$
    \begin{bprooftree}
    \AxiomC{$\Pi^4$}
    \UnaryInfC{$A$}
    \UnaryInfC{$\Pi^5$}
    \UnaryInfC{$B \lor \bot$}
    \AxiomC{$[B^1]$}
    \AxiomC{$[A^2]$}
    \RightLabel{\scriptsize{\{2\}}}
    \BinaryInfC{$A \to B$}
    \UnaryInfC{$\Pi^2$}
    \UnaryInfC{$C$}
    \AxiomC{$[\bot^3]$}
    \UnaryInfC{$\Pi^3$}
    \UnaryInfC{$C$}
    \RightLabel{\scriptsize{\{1\},\{3\}}}
    \TrinaryInfC{$C$}
    \end{bprooftree}

\bigskip
$\square$
\bigskip
\bigskip

All this seems to suggest a close connection between the definition of $A \to_i B$ in PME and the assertion conditions for  $A \to B_i$ in IME. As a matter of fact, using the equivalence proven by Lemma 1, we can define a connective which is equivalent to the intuitionist implication of PME using the assertion conditions of $A \to B_i$:

\bigskip
\bigskip
\bigskip

\begin{center}
\begin{bprooftree}
\AxiomC{$[A]$}
\noLine
\UnaryInfC{.}
\noLine
\UnaryInfC{.}
\noLine
\UnaryInfC{.}
\noLine
\UnaryInfC{$B_i$}
\RightLabel{\scriptsize{$I \to_{{\scriptsize{p}}}$}}
\UnaryInfC{$A \to_{{\scriptsize{p}}} B$}
\end{bprooftree}
\begin{bprooftree}
\AxiomC{$A \to_{{\scriptsize{p}}} B$}
\AxiomC{$A$}
\RightLabel{\scriptsize{$E \to_{{\scriptsize{p}}}$}}
\BinaryInfC{$B_i$}
\end{bprooftree}
\end{center}

\bigskip
\bigskip
\bigskip

The equivalence proof between both formulations is immediate; all we need is to replace $B_i$ for $B \lor \bot$ (which will result in an equivalent rule, according to Lemma 1 and our definition of equivalence) and point out that the assertion conditions become the same as the conditions for $A \to_i B$ in PME.

Although we have only dealt with implication until now, all these considerations also apply to the intuitionistic universal quantifier of both logics, since PME formulas with format $\forall_i x A$ are not equivalent to IME formulas with the same format - even though they have the same assertion conditions as $\forall x A_i$ and $\forall x (A \lor \bot)$, as can be seen in the following comparison:

\bigskip
\bigskip
\bigskip

\begin{center}
\begin{bprooftree}
    \AxiomC{$A_i$}
    \RightLabel{\scriptsize{$I \forall_{}$}}
    \UnaryInfC{$\forall x A_i[a/x]$}
\end{bprooftree}
$\Leftrightarrow$
    \begin{bprooftree}
    \AxiomC{$(A \lor \bot)^*$}
    \RightLabel{\scriptsize{$I \forall_{}$}}
    \UnaryInfC{$\forall x (A \lor \bot)[a/x]$}
    \end{bprooftree}
    $\Leftrightarrow$
    \begin{bprooftree}
\AxiomC{$A \lor \bot$}
\RightLabel{\scriptsize{$I \forall_i$}}
\UnaryInfC{$\forall_i x A [a/x]$}
\end{bprooftree}
\end{center}

\bigskip
\bigskip
\bigskip

Restrictions on inferences: the individual parameter “a” does not occur in any hypothesis of which $"A_i"$ or $(A \lor \bot)$ are dependent of.

Hence, although the definitions attributed to $A \to_i B$ and $\forall_i x Px$ in PME and IME do not coincide, if we choose to interpret that a connective’s meaning is exclusively determined by its proof/assertion conditions – something common both in proof theory and in the works of several prominent proponents of constructivism, such as Dummett \cite[pg.~8]{25} -, we can say that $A \to B_i$ has the same meaning in IME as $A \to_i B$ in PME, just like $\forall x P_ix$ has the same meaning in IME as $\forall_i x Px$ in IME. This way, just like in the classical case, the generalist approach, which is broader, is perfectly capable of representing the inferences adopted by the inferentialist approach, which is narrower.





\subsection{Normalization and other theorems}

Some important results can be established for those systems through the use of translations, just like in the case of classical systems.  In order to do so, we only need to interpret IME’s and PME's typical formulas in minimal derivations through the following translations:

\begin{itemize}
    \item [8.] \textbf{Definition}. 
    \subitem[8.1] $IME[A_i] := A \lor \bot$
    \subitem[8.2] $PME[A \to_i B] := A \to (B \lor \bot)$
    \subitem[8.3] $PME[\forall_i x A] := \forall x (A \lor \bot)$
\end{itemize}

Repeating the transformations of the classical case, we can transform derivations on this system into the following minimal derivations, where $\Pi_m$ is obtained from $\Pi$ through the application of the same transformations to ecumenical rules eventually present in $\Pi$:

\bigskip
\bigskip
\bigskip

\begin{center}
    \begin{bprooftree}
    \AxiomC{$A^1$}
    \RightLabel{\scriptsize{$I_i$}}
    \UnaryInfC{$A_i$}
    \AxiomC{$A^2$}
    \UnaryInfC{$\Pi^1$}
    \UnaryInfC{$C$}
    \AxiomC{$\bot^3$}
    \UnaryInfC{$\Pi^2$}
    \UnaryInfC{$C$}
    \RightLabel{\scriptsize{\{2\},\{3\}, $E_i$}}
    \TrinaryInfC{$C$}
    \end{bprooftree}
    $\Rightarrow$
    \begin{bprooftree}
        \AxiomC{$A^1$}
            \RightLabel{\scriptsize{$I \lor$}}
    \UnaryInfC{$A \lor \bot$}
    \AxiomC{$A^2$}
    \UnaryInfC{$\Pi^1$}
    \UnaryInfC{$C$}
    \AxiomC{$\bot^3$}
    \UnaryInfC{$\Pi^2$}
    \UnaryInfC{$C$}
        \RightLabel{\scriptsize{\{2\},\{3\}, $E \lor$}}
    \TrinaryInfC{$C$}
    \end{bprooftree}
\end{center}

\bigskip
\bigskip
\bigskip

\begin{center}
\begin{bprooftree}
    \AxiomC{$[A^1]$}
    \noLine
    \UnaryInfC{.}
    \noLine
    \UnaryInfC{.}
        \noLine
    \UnaryInfC{.}
    \noLine
    \UnaryInfC{$B \lor \bot$}
    \RightLabel{\scriptsize{\{1\}, $I_i$}}
    \UnaryInfC{$A \to_i B$}
    \AxiomC{$A^2$}
        \RightLabel{\scriptsize{$E_i$}}
    \BinaryInfC{$B \lor \bot$}
    \end{bprooftree}
    $\Rightarrow$
    \begin{bprooftree}
    \AxiomC{$[A^1]$}
    \noLine
    \UnaryInfC{.}
    \noLine
    \UnaryInfC{.}
        \noLine
    \UnaryInfC{.}
    \noLine
    \UnaryInfC{$B \lor \bot$}
    \RightLabel{\scriptsize{\{1\}, $I \to$}}
    \UnaryInfC{$A \to (B \lor \bot)$}
    \AxiomC{$A^2$}
        \RightLabel{\scriptsize{$E \to$}}
    \BinaryInfC{$B \lor \bot$}
    \end{bprooftree}
\end{center}

\bigskip
\bigskip
\bigskip

\begin{center}
    \begin{bprooftree}
    \AxiomC{$A^* \lor \bot$}
    \RightLabel{\scriptsize{$I \forall_i$}}
    \UnaryInfC{$\forall_i x A [a/x]$}
        \RightLabel{\scriptsize{$E \forall_i$}}
    \UnaryInfC{$A [x/b]$}
    \end{bprooftree}
    $\Rightarrow$
    \begin{bprooftree}
        \AxiomC{$A^* \lor \bot$}
            \RightLabel{\scriptsize{$I \forall$}}
    \UnaryInfC{$\forall x (A \lor \bot) [a/x]$}
        \RightLabel{\scriptsize{$E \forall$}}
    \UnaryInfC{$A \lor \bot [x/b]$}
        \end{bprooftree}
\end{center}

\bigskip

Where $A*$ must satisfy the constraints for rule $I \forall$.

\bigskip
\bigskip
\bigskip

Since every introduction rule is interpreted as an introduction rule and every elimination rule is interpreted as an elimination rule, we can use the normalization theorem for minimal logic after the transformation and obtain a normal derivation with the second format, keeping in mind that we must still keep a register of which formulas must be reconverted after the normalization of the transformed derivation\footnote{See the footnote of the proof regarding the classical case.}. This normal derivation can be transformed into an ecumenical derivation by inverting the transformations (with the same procedure used for inverting classical transformations), and the result will be a normal derivation in IME or in PME, since the order of introduction and elimination rules stays the same – that is, no formula is introduced and eliminated right afterwards. And, just like in the intuitionistic casse, since we are normalizing only minimal derivations, we can establish that, if minimal logic is strongly normalizable and confluent, so are the logics IME and PME.

\subsection{Representation of intuitionistic derivations }

Just like in the classical case, every intuitionistic rule can be simulated in the generalist system if we replace common formulas for intuitionistic formulas of IME. However, the non-interdefinability of intuitionistic connectives  prevents the possibility of considering just a restricted fragment of the language and, thus, the representation of all connectives must be made individually. Besides, the minimal system’s complexity suggests we prove a simpler, but also weaker, version of Theorem 5:

\begin{itemize}
\item \textbf{Theorem 9}. If there is a derivation  $\Gamma \vdash_i A$, then there is a derivation $\Gamma_i \vdash_{ime} A^i$, where $\Gamma_i$ and $A^i$ are obtained from $\Gamma$ and $A$ through the substitution of \textit{all} intuitionistic subformulas of all formulas for subformulas of the same format with intuitionistic subscripts. 
\end{itemize}

\bigskip

Proof:

\bigskip

Once again, we must prove that each intuitionistic rule can be represented by an inference containing formulas with a subscript, which can be easily done after the establishment of the following results\footnote{As highlighted at the beginning of the present study, all these results are valid to predicates of any arity. However, for the sake of simplicity, only unary predicates will be used in the derivations of the appendix.}:

\bigskip

A14. $A \vdash A_i$

A15. $\vdash A_i \iff A_i{}_i$

A16. $\vdash \bot_i \iff \bot$

A17. $\vdash \neg A \iff \neg_i A$

A18. $A_i \land_i B_i \vdash A_i$

A19. $A_i \land_i B_i \vdash B_i$

A20. $A_i, B_i \vdash A_i \land_i B_i$

A21. $A_i \vdash B_i \ \Rightarrow \ A_i \to_i B_i$

A22. $A_i, A_i \to_i B_i \vdash B_i$

A23. $A_i \vdash A_i \lor_i B_i$

A24. $B_i \vdash A_i \lor_i B_i$

A25. $\{\Gamma \vdash A_i \lor_i B_i\} + \{A_i \vdash C_i\} + \{B_i \vdash C_i\} \ \Rightarrow \ \Gamma \vdash C_i$



A26. $P_i a \vdash \exists_i x P_ix$.

A27. $\{\Gamma \vdash \exists_i x P_ix\} + \{ P_ia \vdash C_i\} \ \Rightarrow \ \Gamma \vdash C_i$, where “Pa” \ satisfies the

requirements of $E \exists$.

A28.  $\Gamma \vdash P_i a \ \Rightarrow \ \Gamma \vdash \forall_i x P_i x$, if “a” \ satisfies the requirements of $I \forall$.

A29.  $\forall_i x P_i x \vdash P_i a$, for any “a”.

A30. $\bot \vdash A_i$

\bigskip

After these results are established, all we need to do is replace the intuitionistic rules for the correspondent ecumenical inferences. The substitutions must be made in accordance to the examples below, where $\Pi_i$ is a derivation obtained from  $\Pi$ by the same procedures:

\bigskip
\bigskip
\bigskip

\begin{center}
    \begin{bprooftree}
    \AxiomC{$A$}
    \AxiomC{$B$}
    \BinaryInfC{$A \land B$}
    \UnaryInfC{$B$}
    \end{bprooftree}
    $\Rightarrow$
    \begin{bprooftree}
        \AxiomC{$A_i$}
    \AxiomC{$B_i$}
    \BinaryInfC{$\Pi^{A20}$}
    \UnaryInfC{$A_i \land_i B_i$}
    \UnaryInfC{$\Pi^{A19}$}
    \UnaryInfC{$B_i$}
    \end{bprooftree}
\end{center}

\bigskip
\bigskip
\bigskip

\begin{center}
    \begin{bprooftree}
    \AxiomC{$A^1$}
    \UnaryInfC{$A \lor B$}
    \AxiomC{$[A^2]$}
    \UnaryInfC{$\Pi^1$}
    \UnaryInfC{$C$}
        \AxiomC{$[B^3]$}
    \UnaryInfC{$\Pi^2$}
    \UnaryInfC{$C$}
    \RightLabel{\scriptsize{\{2\}, \{3\}}}
    \TrinaryInfC{$C$}
    \end{bprooftree}
    $\Rightarrow$
     \begin{bprooftree}
    \AxiomC{$A_i^1$}
    \UnaryInfC{$\Pi^{A23}$}
    \UnaryInfC{$A_i \lor_i B_i$}
    \AxiomC{$[A_i^2]$}
    \UnaryInfC{$\Pi^1_i$}
    \UnaryInfC{$C_i$}
        \AxiomC{$[B_i^3]$}
    \UnaryInfC{$\Pi_i^2$}
    \UnaryInfC{$C_i$}
    \TrinaryInfC{$\Pi^{A25}$}
    \RightLabel{\scriptsize{\{2\}, \{3\}}}
    \UnaryInfC{$C_i$}
    \end{bprooftree}
\end{center}

\bigskip
\bigskip
\bigskip

After replacing all inferences of the intuitionistic derivation by minimal-ecumenic inferences with formulas containing the intuitionistic subscript, we will obtain a derivation of the desired format. $\square$

\section{Loss and recovery of results in classical-intuitionistic-minimal ecumenism}

The previous definitions can be extended and adapted in a simple manner in order to obtain either ecumenical systems that directly combine classical logic with minimal logic or that combines the three logical systems at once. All we need to do is add the definitions of $L_c1$ and PE’s rules to the minimal system or to PME so that we obtain, respectively, a classical-minimal system (PCME)\footnote{This does not come off as surprising; as Prawitz and Malmnas pointed out, the translation that underlies our definitions works both for minimal and intuitionistic logic\cite[pg.~218]{4}. Incidentally, this is a general property of several specific types of translation, as demonstrated in \cite{26}.} and an inferentialist classical-intuitionistic-minimal system (PCIME). In a similar fashion, all we need is to add the definitions of $L_i1$ and CIE’s rules to the minimal system or to IME in order to obtain, respectively, a classical-minimal system (CME)\footnote{Interestingly enough, since the EFQ rule can be perceived as a special case classical absurdity rule, the inference $\bot \vdash A_c$ is still valid in this system.} and a generalist classical-intuitionistic-minimal system (CIME).

Considering these new systems also use minimal logic as their foundation, all the proven results concerning the relations between IME and PME are also valid between PCME and CIME, just like all the proven results between PE and CIE without the aid of the \textit{EFQ} rule are still valid both between PCIME and PCME and between PCME and CME. Since the \textit{EFQ} rule is used in the proof of theorems 4 and 5, however, these theorems are not valid for ecumenical systems that are based on minimal logic.

Nevertheless, even though Theorem 5 uses the EFQ rule in A8’s proof and Theorem 4 uses it in a single derivation during the equivalence proof of classical conditionals, since the proof of both is developed based on intuitionistic logic (whose inferences can be represented in generalist ecumenical systems by intuitionistic formulas through derivations in which propositions only contain intuitionistic connectives and intuitionistic atoms [see Theorem 9]), we can replace all subformulas in the proofs of A1 and A13 and in the derivations used i the proof of Theorem 4 by subformulas with the intuitionistic subscript (Eg.: $A \land_c B \vdash B$ becomes $A_i \land_{ic} B_i \vdash B_i$), which allows us to derive as an immediate corollary a modified version of the two theorems for all these systems: in Theorem 4, $\Gamma$ and $A$ become $\Gamma_i$ and $A^i$, obtained from $\Gamma$ and $A$ through the substitution of all formulas of the same format with an intuitionistic subscript; in Theorem 5, $\Gamma_c$ and $A^c$ are obtained from $\Gamma_i$ and $A^i$ through the addition of the classical subscript to some formulas and, additionally, the classical consequence relation must be replaced by the consequence relation of the logical system to which the result is extended. 

After the transformation, the only problematic fragment of Theorem 4, for instance, assumes the following format, where inferences are justified by the derivations and equivalences exposed in A14-A30:

\bigskip
\bigskip
\bigskip

\begin{center}
  \begin{bprooftree}
    \AxiomC{$[\neg (A \to B)^2]$}
 \AxiomC{$[B^1]$}
 \UnaryInfC{$A \to B$}
 \BinaryInfC{$\bot$}
 \RightLabel{\scriptsize{\{1\}}}
 \UnaryInfC{$\neg B$}
 \AxiomC{$[A^3]$}
 \BinaryInfC{$\Pi^1$}
 \UnaryInfC{$\bot$}
 \UnaryInfC{$B$}
 \RightLabel{\scriptsize{\{3\}}}
 \UnaryInfC{$A \to B$}
 \AxiomC{$[\neg (A \to B)^2]$}
 \BinaryInfC{$\bot$}
 \RightLabel{\scriptsize{\{2\}, $I_c$}}
 \UnaryInfC{$A \to_c B$}
 \end{bprooftree}
$\Rightarrow$
\end{center}
\bigskip
\begin{center}
  \begin{bprooftree}
    \AxiomC{$[\neg (A_i \to_i B_i)^2]$}
 \AxiomC{$[B_i^1]$}
 \AxiomC{$[A_i^4]$}
 \BinaryInfC{$\Pi^{A21}$}
 \RightLabel{\scriptsize{\{4\}}}
 \UnaryInfC{$A_i \to_i B_i$}
 \BinaryInfC{$\bot$}
 \RightLabel{\scriptsize{\{1\}}}
 \UnaryInfC{$\neg B_i$}
 \AxiomC{$[A_i^3]$}
 \BinaryInfC{$\Pi^1_i$}
 \UnaryInfC{$\bot_i$}
 \UnaryInfC{$\Pi^{A16}_\Rightarrow$}
 \UnaryInfC{$\bot$}
 \UnaryInfC{$\Pi^{A30}$}
 \UnaryInfC{$B_i$}
 \UnaryInfC{$\Pi^{A21}$}
 \RightLabel{\scriptsize{\{3\}}}
 \UnaryInfC{$A_i \to_i B_i$}
 \AxiomC{$[\neg (A_i \to_i B_i)^2]$}
 \BinaryInfC{$\bot$}
 \RightLabel{\scriptsize{\{2\}, $I_c$}}
 \UnaryInfC{$A_i \to_{ic} B_i$}
 \end{bprooftree}
 \end{center}

\bigskip
\bigskip
\bigskip

However, most of these transformations are completely unnecessary and should only be included in order to ensure the uniformity of the transformations, since the use of rule \textit{EFQ} in invalid derivations only occurs so we can obtain formulas which will be used as the consequent of some conditional.

In pragmatic terms, the only difference between ecumenical systems with minimal and intuitionistic foundations seems to be that the asymmetry of minimal representations starts to extend itself to several representations of the classical conditional, so that an inferentialist assertion of $A \to_c B$ must be considered equal to a generalist assertion of $A \to_c B_i$ or $A \to_c (B \lor \bot)$, whilst the classical inference  ($A \vdash B \ \Rightarrow \ \vdash A \to B$), for instance, must no longer be represented by ($A_c \vdash B_c \ \Rightarrow \ \vdash A \to_c B$), but by ($A_c \vdash B_c \ \Rightarrow \ \vdash A \to_c B_i$) or ($A_c \vdash B_c \ \Rightarrow \ \vdash A \to_c B \lor \bot$).


\chapter{An ecumenical reinterpretation of Mathematical Logic}

\section{The significance of the difference between inferentialism and generalism}

The differences between the \textit{inferentialist} and the \textit{generalist} approaches were preliminarily outlined at the beginning of chapter 2; notwithstanding, the results achieved in later sections of Chapter 2 and on Chapter 3 allow us to identify the most significant differences between both approaches, as well as further discuss their \textit{raison d’être} and possible interrelations.

Inferentialism brought forth a very specific proposal when it emerged in the ecumenical context: to provide acceptable assertion conditions for the operators of a certain logical system in another logical system which does not accept them, thus allowing the acceptance and reinterpretation of the previously rejected operators under the new inferential guise. In the context of conflicting discussions between classical and intuitionistic logicians, this would be comparable to defining assertion conditions for classical operators inside intuitionistic logic, which Prawitz actually does in \cite{7}. Therefore, the inferentialist’s main task is to create ecumenical connectives that, with the assertion conditions exposed in its inferential rules, can represent \textit{connectives} accepted by one of the logical systems and rejected by the others inside the ecumenical environment.

On the other hand, \textit{generalism}, which is the original approach of this work, intends to create new inferential rules that can directly represent all the \textit{inferences} which are accepted by a certain logic and rejected by the others inside the ecumenical environment. Generalism focuses on keeping the original \textit{inferential structure} of the derivation, not on preserving connectives or other specific, significant formulas. This goal is achieved with the direct reinterpretation of controversial inferences (e.g.: the general rules of \textit{reductio ad absurdum} and of \textit{ex falso sequitur quodlibet}). Moreover, if we assent to theories that claim the characterization of certain logical systems must be made through the observation of which inferences are accepted or rejected by each system (which is the foundation of semantic proposals based on proof theory), the recovery of rejected connectives will occur naturally (albeit indirectly) after the recovery of inferential forms.

The latter point is specially clarified when we contrast existing relations between CIE and PE  and between CIME and PME. As we have previously seen, while the connectives ($A \to_c B$), ($A \lor_c B$) and ($\exists_c x A$) have the same assertion conditions in PE and CIE, the propositions ($A \to_i B$) and ($\forall_i x A$) have the same assertion conditions in PME as, respectively, propositions ($A \to B_i$) and ($\forall x A_i$), thus not being equivalent to propositions ($A \to_i B$) and ($\forall_i x A$). Applications of the \textit{EFQ } inference are usually more disperse than applications of \textit{reductio}, which usually require that the subscripts be distributed between the subformulas of a derivation’s conclusion. For the same reason, we no longer use the expression “relations of equivalence” in our results, but rather “relations of representation”; the fortuitous similarities in the inferential distribution disappear when we abandon the classical case.

The explanation for this divergence is quite simple and further clarifies how these approaches are interrelated. When we focus on the recovery of \textit{operators} that were lost in translation between logics, we are condensing all the restrictions to which its assertion conditions are submitted in the very definition of the connective, making potential operations that are conducted exclusively on “A” or exclusively on “B” during the assertion of a connective such as ($A \to_c B$) disappear after the connective is introduced. On the other hand, when we focus on recovering \textit{inferences} and let this recovery of connectives happen only indirectly, potential operations or restrictions that must be conducted over certain formulas will leave their mark. We would only be able to remove their remnants if the very operation is proven to be superfluous (in other words: if we eliminate the subscript and prove that the derivation does not need this specific inference). All applications of controversial inferences, therefore, will specifically and directly be reflected on the derivation’s final result, highlighting the influence of controversial inferences over each subformula of each specific connective by the end of the derivation.

Regarding the case of intuitionistic/minimal ecumenical systems, for instance, the \textit{EFQ} inference needs to be applied specifically to the consequent during the assertion of ($A \to B_i$) in CIME, not to ($A \to_i B$); a nuance that is lost in the inferentialist system. The same would be valid for the classical/intuitionistic system if we properly defined a quantifier ($\forall_c x A$) in inferentialist terms. If this quantifier is defined so as to be directly correspondent to the classical quantifier
(as in $\vdash_c \forall x A \iff \vdash_{pe} \forall_c x A$), since some classical universal assertions are dependent on an “internal” application of \textit{reductio ad absurdum} that transforms connectives or predicates into classical ones before the introduction of the quantifier, the inferentialist equivalents of this formula would be equivalent to formulas ($\forall_c x A_c$) and ($\forall x A_c$), not formula $\forall_c x A$.

In order recognize the positive aspects of the inferentialist system, we can mention that the definitions of PE and PME are clearer and more succinct in their representation of connectives from other logical systems, aside from being visually more pleasant (since they contain fewer subscripts) and inferentially more economical. And, truly, these qualities deserve recognition; inferentialism lacks nuance but excels in simplicity and practicality. Thus, it seems ideal that both approaches be improved in a collaborative development and, whenever possible,  combined in the same ecumenical environment - something that will allow us to benefit from the best of both without abdicating the advantages of neither.

\section{State of the art}

As previously seen in section 1.2, there are (as far as we know) five authors whose works can be somehow related to the ecumenical proposal: Prawitz, Pereira, Krauss, Girard, and Dowek. Before concluding our study, we will expose the current state of the art in greater detail.

Prawitz’s article \cite{7}, in which for the first time the connectives from the logical system we call PE were defined, has a predominant philosophical character, aiming to discuss the relationship between classical and intuitionistic logic. At the conclusion of his article, Prawitz included more technical considerations, but he devotes only a few pages to exploring the connectives he defines. 

While commenting on the differences in meaning between classical and intuitionistic connectives, the author states the following:

\begin{quote}

“Having seen that the classical as well as the intuitionistic codification of deductive
practice is fully justified on the basis of different meanings attached
to the involved expressions, a choice between the codifications should reasonably
depend on what one wants to say with one’s sentences. For instance,
if one is interested in the computational content of an inferred
existential sentence $\exists x A(x)$ and wants it to say that an assertible instance
$A(t)$ can be found, then one should choose the intuitionistic codification.
If one does not care about this and is satisfied with the weaker existential
assertion provided by the classical codification, one can still choose
the intuitionistic codification since this assertion is also available there by
using the sentence $\neg \forall x \neg A(x)$, but one may as well choose the classical
codification as more convenient.” (pg. 28)

\end{quote}


The transcript above suggests that Prawitz’s goals are similar to those of the inferentialist approach. In his example, the author aims to contrast the assertive meaning of the intuitionistic existential quantifier with the assertive meaning of the classical existential quantifier, indicating the latter would be equivalent to an intuitionistic assertion of ($\neg \forall x \neg A$). This demonstrates a greater concern with the meaning given to logical constants by both systems, not with the \textit{per se} meaning of the inference \textit{reduction ad absurdum}.

When discussing the ecumenical character of the PE system, the author proceeds:

\begin{quote}
“In their own speech, a classical logician and an intuitionist can both adopt
the present mixed system, and the intuitionist must then agree that $A \lor_c \neg A$
is trivially provable for any sentence $A$, even when it contains intuitionistic
constants, and the classical logician must admit that he has no ground
for universally asserting $A \lor_i \neg A$, even when A contains only classical
constants. That would require a general method for finding for any $A$ a
canonical proof of$A \lor_i \neg A$ whose immediate sub-proof must be either a
proof of $A$ or a proof of $\neg A$, and we do not know any such method.

In the case of the classical form of reductio, the situation is somewhat
different. The only constants explicitly involved here are negation and
falsehood, understood in the same way classically and intuitionistically,
so the classical and intuitionistic logicians are now speaking about the
same thing. The intuitionist must agree to such an inference when the
inferred sentence contains only classical constants. The classical logician,
who initially endorses the inference schema as universally correct, must
retract when he realizes that the inferred sentence A may contain one of
the particular intuitionistic constants that is not common with the classical
ones. Although he is still speaking about the common negation, he now
agrees that when $A$ contains an intuitionistic constant, he cannot always
infer A after having derived $\bot$ from $\neg A$.”(pg. 30)
\end{quote}

The first observation once more reiterates the inferentialist nature of Prawitz’s objectives, and the second one brings us back to a practical difference between generalist and inferentialist systems: by using an inferentialist classical-intuitionistic system, the classical logician would need to observe to which formulas the \textit{reductio} rule is applied, since only formulas with classical constants would admit such inference. On the other hand, the generalist system allows applications of the \textit{reductio} to any formula, be it intuitionistic or classical, since all the formulas in the system start having a classical version. The classical logician would no longer need to retract his universal endorsement of this inference, although he is bound to conclude that his conclusion, $A_c$, has a distinct nature from similar “A” formulas, which would only admit constructive proofs. In other words: classical logicians may continue to apply the \textit{reductio} to any formula, as long as they recognize the semantic distinction between $A_c$ and $A$.


Prawitz’s technical considerations are quite limited; however, Pereira and Rodriguez have recently published normalization, soundness and completeness results for PE \cite{3}. Additionally, in a short article that examines the concept of negation \cite{8}, while commenting on the behavior of PE’s classical implication and complementing Prawitz’s observations concerning the identity between negation and the absurd in classical and intuitionistic logic (which is also recurrent in the inferentialist approach, since $\bot_c$ is equivalent to $\bot$ and $\neg_c A$ is equivalent to $\neg A$), Pereira states the following:

\begin{quote}
    
“It has been objected that the ecumenical classical implication is not
an implication at all, since it does not satisfy \textit{modus ponens}. The idea
is that any \textit{reasonable} concept of conditional/hypothetical
proposition/judgement should satisfy modus ponens: given that the
antecedent implies the consequent and given that the antecedent is
given, then we must have the consequent. This is not so for the
ecumenical classical implication. Thus, we can assert an ecumenical
classical implication and we can assert the antecedent of this
implication, but we are not committed to assert its consequent. We
observe that we cannot denied it either, for we can assert the
negation of the negation of the consequent (or deny its negation). But
we can easily explain why classical implication does not in general
satisfy \textit{modus ponens}: the assertability conditions for classical
implication are weaker that those of intuitionistic implication; the assertability conditions for classical implication clearly depend on
the meaning of negation, and unless we assume from the very
beginning that negation satisfies the \textit{classical reductio}, there is no
reason to accept the general validity of \textit{modus ponen}s in the case of
classical implication. As we saw, in the ecumenical system there is
just one negation, and this negation is constructive.” (pgs.8-9)

\end{quote}

The equivalences examined in 2.3.1.1. corroborate this statement, especially in terms of the equivalence between the assertive conditions of EP’s classical implication and the following rule:

\bigskip

\begin{center}
\begin{bprooftree}
\AxiomC{$[A]$}
\noLine
\UnaryInfC{.}
\noLine
\UnaryInfC{.}
\noLine
\UnaryInfC{.}
\noLine
\UnaryInfC{$\neg \neg B$}
\RightLabel{{\scriptsize{$I \to_1$}}}
\UnaryInfC{$A \to_c B$}
\end{bprooftree}
\qquad \qquad
\begin{bprooftree}
\AxiomC{}
\noLine
\UnaryInfC{}
\noLine
\UnaryInfC{}
\noLine
\UnaryInfC{}
\noLine
\UnaryInfC{}
\noLine
\UnaryInfC{}
\noLine
\UnaryInfC{$A \to_c B$}
\AxiomC{$A$}
\RightLabel{{\scriptsize{$E \to_1$}}}
\BinaryInfC{$\neg \neg B$}
\end{bprooftree}
\end{center}

\bigskip

We will use these specific assertion conditions instead of those defined for PE when we characterize our final ecumenical system in the next section, since its format seems to illustrate the intuitive meaning of classical ecumenical implication more clearly.

Considering the previous exposition, we can conclude that Pereira and Prawitz address logical ecumenism from an exclusively inferentialist perspective. Dowek \cite{10} and Krauss \cite{5}, however, seem to indirectly incorporate some generalist aspects in their considerations; respectively, from a negative and positive perspective. Dowek rejects generalism in favor of inferentialism, while Krauss adopts several generalist aspects in his inferentialism.


Dowek introduces his article, which was published in the same book as Prawitz’s, with the following characterization of his goals:

\begin{quote}
    
“The idea that the meaning of connectives and quantifiers is expressed
by the deduction rules leads to propose a logic containing all the constructive
and classical connectives and quantifiers and deduction rules such that
a proposition containing only constructive connectives and quantifiers has
a proof in this logic if and only if it has a proof in constructive logic and
a proposition containing only classical connectives and quantifiers has a
proof in this logic if and only if it has a proof in classical logic. Such
a logic containing classical, constructive, and also linear, connectives and
quantifiers has been proposed by J.-Y. Girard (Girard, 1993). This logic is
a sequent calculus with unified sequents that contain a linear zone and a
classical zone and rules treating differently propositions depending on the
zone they belong.

Our goal in this paper is slightly different, as we want to define the
meaning of a small set of primitive connectives and quantifiers with deduction
rules and define the others explicitly, in the same way the exclusive
or is explicitly defined in terms of conjunction, disjunction and negation:
 $A \oplus B = (A \land \neg B) \lor (\neg A \land B)$. A first step in this direction has been made
by Gödel (Gödel, 1932) who defined a translation of constructive logic into
classical logic, and Kolmogorov (Kolmogorov, 1925), Gödel (Gödel, 1933),
and Gentzen (Gentzen, 1969) who defined a translation of classical logic
into constructive logic. As the first translation requires a modal operator,
we shall focus on the second. This leads to consider constructive connectives
and quantifiers as primitive and search for definitions of the classical
ones.” (pg. 229)

\end{quote}

This characterization displays an evident inferentialist aspect, and Dowek’s goals seems to be in accordance with Pereira’s and Prawitz’s. Differently from Prawitz and Pereira, however, the author speculates about a change/transition from the inferentialist to the generalist approach, but immediately rejects it:

\begin{quote}
“Thus, to view Kolmogorov-Gödel-Gentzen translation as a definition,
we would need also to introduce a proposition symbol $P^c$ defined by
$P^c = \neg \neg P$. But this would lead us too far: we want to introduce constructive
and classical versions of the logical symbols—the connectives
and the quantifiers—but not of the non logical ones, such as the predicate
symbols.” (pg. 231)
\end{quote}

Dowek seems to reject not only the generalist approach but also Prawitz’s statement that the classical absurd rule can also be applied to predicates, which is a fundamental measure in order to make universal quantifications follow classical rules. However, Dowek’s justifications for ignoring non-logical classical elements can be easily circumvented if we see the classical subscript not as the indicator of a distinctive non-logical element, but as an assertive qualification of the proposition – in other words, as a unary connective applied to the original proposition. Just like ($\neg Pa$) is a distinctive assertion about the extralogical objects “$P$” and “$a$” (since it states “Pa” is false or impossible),($P_c a$) and ($P_i a$) can also be considered assertions about extralogical objects “$P$” and “$a$”, not as assertions about distinctive extralogical objects of type “$P_c$” and “$P_i$”.


In order to highlight the adoption of this perspective, we will characterize subscripts “c” and “i” in the next section’s system by means of the unary connectives $\boxdot$ and $\oslash$, replacing assertions of type $A_c$ and $A_i$ with assertions of type $\boxdot A$ and $\oslash$A. There will be no trace of doubt, therefore, that Dowek’s objections do not apply to this system.

Concerning the technical aspect, Dowek differs from Prawitz and Pereira by determining, in his definitions, that classical connectives must be developed from intuitionistic operators that have double-negated subformulas, not from the double negation of intuitionistic connectives. The classical disjunction, for instance, is defined as equivalent to the intuitionistic disjunction $(\neg \neg A \lor \neg \neg B)$, not as equivalent to $\neg \neg (A \lor B)$. The practical result turns out to be the same for many connectives; however, since  $(\neg \neg A \lor \neg \neg B)$ and $\neg \neg (A \lor B)$ are not intuitionistically equivalent, Dowek’s analysis has some small discrepancies with Pereira’s and Prawitz’s.

Krauss \cite{5}, on the other hand, seems to have a particular concern with the preservation of the inferential structure of classical derivations, thus being the only author that truly gets close to having a generalist perspective. The author even proves a result that, due to its format, might be considered an inferentialist version of our Theorem 5 \cite[pg.~13]{5}. This occurs in spite of his admittedly inferentialist purposes, since Krauss’ main objective is to promote a “refinement” of the classical sequent calculus through the use of constants that would represent constructive proofs.

The purpose of his text, which unfortunately was never published, is summarized as follows:

\begin{quote}
    “The purpose of this part is to provide for a formal framework in which the intuitive reasoning in Part II can be justified. This formal framework has two essential features:
    
    (1) All proofs are constructively valid.
    
    (2) Classical proofs may be incorporated preserving their familiar structure.
    
    The basic idea rests on the observation that classical mathematics uses the logical operator 
    
    and, or, if-then, for all, there exists 
    
    with two different meaning. One meaning is \textit{constructive} and is determined by the rules of \textit{intuitionistic logic}. The other meaning involves proofs by contradiction and becomes \textit{non-constructive} through the \textit{elimination of double negation}. Such proofs are usually called \textit{indirect}. These two meanings can only be separated as long as one abstains from eliminating double negations. With elimination of double negation the two meanings fuse and the proof loses its constructive validity.” (pg.1)
\end{quote}


As previously stated, the issue brought up at the end of this excerpt is solved by the generalist provision of separating classical assertions from intuitionistic assertions, so as to allow the collapse between simple assertions and double-negated assertions only for classical formulas. As long as the classical logician differentiates non-constructive assertions ($A_c$) from constructive assertions ($A$), the use of reductio is no longer problematic in the differentiation between constructive and non-constructive proofs with ease.

Still concerning the undesirable effects of the elimination of double-negation for systems that make a distinction between constructive and non-constructive proof, Krauss states the following:

\begin{quote}

“The indiscriminate use of elimination of double negation extinguishes all finer distinctions in classical proofs. This makes it impossible to trace constructively valid parts of classical reasoning. For most pursuits in classical mathematics this appears to be irrelevant. However, as soon as the classical mathematician is interested in an algorithmic interpretation of his results, he ought to locate the places where he uses elimination of double negation because at those places the possibility of an algorithmic interpretation definitely gets lost.” (pg. 10).
\end{quote}

Once more, Krauss’ pretensions are fully met by the generalist approach; the generalist subscripts have a “local” character that immediately allows us to notice which excerpts of our derivation are problematic, since formulas and subformulas which receive an application of the \textit{reductio} are differentiated from the others by the classical subscript.

The author also presents classical versions of all the usual connectives, with the exception of negation \cite[pg.~11]{5}. The classical disjunction and existential quantifier are directly defined in terms of the double-negation of their intuitionistic counterparts, but the classical disjunction is defined as equivalent to an intuitionistic conjunction in which both conjuncts are double-negated, similarly to Dowek’s definition of classical disjunction. The classical universal quantifier is defined in terms of an intuitionistic universal quantification in which the predicate is double-negated, corroborating conjectures about the behavior of classical ecumenical universal quantifiers that we outlined at the end of section 4.1.. And the classical implication, surprisingly enough, is defined similarly to the alternative rules of type  $\to_1$ for PE. 

Although Krauss defined all the operators autonomously, everything points to the likelihood that implication, disjunction, and quantification can be defined using only a single pair of rules, considering our proof of equivalence between rules of natural deduction analogous to these rules of Krauss’ sequent calculus and our generalist rules for the assertion of classical formulas in general. The use of all these autonomous rules may bring forth unnecessary complications, and using the pure generalist system or this simplified inferentialism seems to provide the same results, but in a more concise manner. Therefore, Krauss’ rules for these three connectives apparently could be replaced by a pair of rules that either recovers the \textit{reductio} inference in all the formulas (which would be a generalist sequent calculus) or that recovers it specifically in disjunction, implication and  existential quantification. This could be done with restrictions on the application of the rule so that it only introduces disjunctive, implicative, or existential classical formulas (which would preserve the system’s inferentialist character).

By the end of the text, Krauss resumes his discussion on the importance of differentiation between constructive and non-constructive proofs by stating the following:

\begin{quote}
    “We should rather like to persuade classical mathematicians to carry out their proofs \textit{distinguishing} between inuitionistic (sic) ans classical logic operators depending on what they actually prove. This way they may abstain from eliminating double negations without leaving their familiar traditional tracks of reasoning. Moreover, this way their reasoning stays constructively valid and therefore preserves the possibility of computational interpretation.  For this more cautious form of classical reasoning we are proposing a formal framework presenting our system of first-order logic.
    
    Of course, to distinguish between two different kinds of logical operators requires some additional effort. However, this effort is only notational. It does not require new techniques of reasoning. Familiar classical reasoning just amounts to abolishing this distinction by permitting elimination of double negation. The price for this notational simplification is to abandon the possibility of a computational interpretation. In “pure abstract” mathematics this might not be of any concern. However, in computational mathematics attempting to take advantage of such “pure abstract”\ results it is of considerable interest to trace their origin in search of a computational interpretation. Our system of first-order logic is a simple practicable tool to do exactly this: It is a constructively valid refinement of classical reasoning.” (pg. 17)
\end{quote}


Once more, the inferentialist approach seems to be the most adequate for Krauss’ objectives. The constructive reinterpretation of the \textit{reductio} and the inclusion of subscripts/operators in formulas to which the classical inference is applied introduces a simple notational difference in the system, allowing us to differentiate between constructive and non-constructive proofs.

After contemplating all these similarities, we can conclude that Krauss is the only author whose concerns seem to be more aligned with generalism than with inferentialism, even though Krauss’s methodss are quite similar to those of the inferentialist authors.

Finally, in order to conclude the present exposition, we must briefly mention an article with ecumenical connotations written by Girard \cite{9}, in which he states the following at the beginning:

\begin{quote}
    
“By the turn of this century the situation concerning logic was quite simple:
there was basically one logic (classical logic) which could be used (by changing
the set of proper axioms) in various situations. Logic was about pure reasoning.
Brouwer’s criticism destroyed this dream of unity: classial logic was not suited for
constructive features and therefore it lost its universality. Now by the end of the  century we are faced with an incredible number of logics-some of them only
named ‘logic’ by antiphrasis, some of them introduced on serious grounds. Is
logic still about pure reasoning? In other words, could there by a way to reunify
logical systems-let us say those systems with a good sequent calculus- into a
single sequent calculus ? Is it possible to handle the (legitimate) distinction
classical/intuitionistic not through a change of system, but through a change of
formulas? Is it possible to obtain classical effects by a restriction to classical
formulas? Etc.” (pgs.1-2)

\end{quote}

The purposes made evident by the final questions seem to highlight the ecumenical character of Girard’s proposal. Unfortunately, the technical aspects of this predominantly formal article are beyond the scope of the present work, since the author creates his sequent calculus based on the Linear Logic, which is not featured in our  study. Therefore, we will refrain from exposing the author’s points of view, leaving this task to upcoming studies that analyze ecumenical systems which also include elements from the linear system.


\section{A new logic}

We can use the definitions and proofs of equivalence from Chapters 2 and 3 in order to create a new logical system that, in addition to clearly and intuitively organizing all the obtained information, has the advantages of both the inferentialist and the generalist approach. For this purpose, we will use the following inferential rules:

\begin{center}
\bigskip
\begin{bprooftree}
\AxiomC{$A$}
\AxiomC{$B$}
\RightLabel{\scriptsize{I $\land$}}
\BinaryInfC{$A \land B$}
\end{bprooftree}
\qquad
\begin{bprooftree}
\AxiomC{$A \land B$}
\RightLabel{\scriptsize{E $\land_e$}}
\UnaryInfC{$A$}
\end{bprooftree}
\qquad
\begin{bprooftree}
\AxiomC{$A \land B$}
\RightLabel{\scriptsize{E $\land_d$}}
\UnaryInfC{$B$}
\end{bprooftree}
\end{center}
\bigskip

\begin{bprooftree}
\AxiomC{}
\noLine
\UnaryInfC{}
\noLine
\UnaryInfC{}
\noLine
\UnaryInfC{}
\noLine
\UnaryInfC{}
\noLine
\UnaryInfC{}
\noLine
\UnaryInfC{$A$}
\RightLabel{\scriptsize{I $\lor_e$}}
\UnaryInfC{$A \lor B$}
\end{bprooftree}
\qquad
\begin{bprooftree}
\AxiomC{}
\noLine
\UnaryInfC{}
\noLine
\UnaryInfC{}
\noLine
\UnaryInfC{}
\noLine
\UnaryInfC{}
\noLine
\UnaryInfC{}
\noLine
\UnaryInfC{$B$}
\RightLabel{\scriptsize{I $\lor_d$}}
\UnaryInfC{$A \lor B$}
\end{bprooftree}
\qquad
\begin{bprooftree}
\AxiomC{$A \lor B$}
\AxiomC{$[A^n]$}
\noLine
\UnaryInfC{.}
\noLine
\UnaryInfC{.}
\noLine
\UnaryInfC{.}
\noLine
\UnaryInfC{$C$}
\AxiomC{$[B^m]$}
\noLine
\UnaryInfC{.}
\noLine
\UnaryInfC{.}
\noLine
\UnaryInfC{.}
\noLine
\UnaryInfC{$C$}
\RightLabel{\scriptsize{\{n\}, \{m\}, E $\lor$}}
\TrinaryInfC{$C$}
\end{bprooftree}

\bigskip
\bigskip

\begin{bprooftree}
\AxiomC{$[A^n]$}
\noLine
\UnaryInfC{.}
\noLine
\UnaryInfC{.}
\noLine
\UnaryInfC{.}
\noLine
\UnaryInfC{$B$}
\RightLabel{\scriptsize{\{n\}, I $\succ$}}
\UnaryInfC{$A \succ B$}
\end{bprooftree}
\begin{bprooftree}
\AxiomC{}
\noLine
\UnaryInfC{}
\noLine
\UnaryInfC{}
\noLine
\UnaryInfC{}
\noLine
\UnaryInfC{}
\noLine
\UnaryInfC{}
\noLine
\UnaryInfC{$A \succ B$}
\AxiomC{}
\noLine
\UnaryInfC{}
\noLine
\UnaryInfC{}
\noLine
\UnaryInfC{}
\noLine
\UnaryInfC{}
\noLine
\UnaryInfC{}
\noLine
\UnaryInfC{$A$}
\RightLabel{\scriptsize{E $\succ$}}
\BinaryInfC{$B$}
\end{bprooftree}
\begin{bprooftree}
\AxiomC{$[\neg A^n]$}
\noLine
\UnaryInfC{.}
\noLine
\UnaryInfC{.}
\noLine
\UnaryInfC{.}
\noLine
\UnaryInfC{$\bot$}
\RightLabel{\scriptsize{\{n\}, I $\boxdot$}}
\UnaryInfC{$\boxdot A$}
\end{bprooftree}
\begin{bprooftree}
\AxiomC{}
\noLine
\UnaryInfC{}
\noLine
\UnaryInfC{}
\noLine
\UnaryInfC{}
\noLine
\UnaryInfC{}
\noLine
\UnaryInfC{}
\noLine
\UnaryInfC{$\boxdot A$}
\AxiomC{}
\noLine
\UnaryInfC{}
\noLine
\UnaryInfC{}
\noLine
\UnaryInfC{}
\noLine
\UnaryInfC{}
\noLine
\UnaryInfC{}
\noLine
\UnaryInfC{$\neg A$}
\RightLabel{\scriptsize{E $\boxdot$}}
\BinaryInfC{$\bot$}
\end{bprooftree}

\bigskip
\bigskip

\qquad
\begin{bprooftree}
\AxiomC{}
\noLine
\UnaryInfC{}
\noLine
\UnaryInfC{}
\noLine
\UnaryInfC{}
\noLine
\UnaryInfC{}
\noLine
\UnaryInfC{}
\noLine
\UnaryInfC{$\bot$}
\RightLabel{\scriptsize{I $\oslash$}}
\UnaryInfC{$\oslash A$}
\end{bprooftree}
\qquad
\begin{bprooftree}
\AxiomC{}
\noLine
\UnaryInfC{}
\noLine
\UnaryInfC{}
\noLine
\UnaryInfC{}
\noLine
\UnaryInfC{}
\noLine
\UnaryInfC{}
\noLine
\UnaryInfC{$A$}
\RightLabel{\scriptsize{I $\oslash$}}
\UnaryInfC{$\oslash A$}
\end{bprooftree}
\qquad
\begin{bprooftree}
\AxiomC{$\oslash A$}
\AxiomC{$[A^n]$}
\noLine
\UnaryInfC{.}
\noLine
\UnaryInfC{.}
\noLine
\UnaryInfC{.}
\noLine
\UnaryInfC{$C$}
\AxiomC{$[\bot^m]$}
\noLine
\UnaryInfC{.}
\noLine
\UnaryInfC{.}
\noLine
\UnaryInfC{.}
\noLine
\UnaryInfC{$C$}
\RightLabel{\scriptsize{\{n\}, \{m\}, E $\oslash$}}
\TrinaryInfC{$C$}
\end{bprooftree}

\bigskip
\bigskip

\begin{bprooftree}
\AxiomC{$[A^n]$}
\noLine
\UnaryInfC{.}
\noLine
\UnaryInfC{.}
\noLine
\UnaryInfC{.}
\noLine
\UnaryInfC{$\oslash B$}
\RightLabel{\scriptsize{\{n\}, I $\to$}}
\UnaryInfC{$A \to B$}
\end{bprooftree}
\begin{bprooftree}
\AxiomC{}
\noLine
\UnaryInfC{}
\noLine
\UnaryInfC{}
\noLine
\UnaryInfC{}
\noLine
\UnaryInfC{}
\noLine
\UnaryInfC{}
\noLine
\UnaryInfC{$A \to B$}
\AxiomC{}
\noLine
\UnaryInfC{}
\noLine
\UnaryInfC{}
\noLine
\UnaryInfC{}
\noLine
\UnaryInfC{}
\noLine
\UnaryInfC{}
\noLine
\UnaryInfC{$A$}
\RightLabel{\scriptsize{E $\to$}}
\BinaryInfC{$\oslash B$}
\end{bprooftree}
\begin{bprooftree}
\AxiomC{$[ A^n]$}
\noLine
\UnaryInfC{.}
\noLine
\UnaryInfC{.}
\noLine
\UnaryInfC{.}
\noLine
\UnaryInfC{$\boxdot B$}
\RightLabel{\scriptsize{\{n\}, I $\supset$}}
\UnaryInfC{$A \supset B$}
\end{bprooftree}
\begin{bprooftree}
\AxiomC{}
\noLine
\UnaryInfC{}
\noLine
\UnaryInfC{}
\noLine
\UnaryInfC{}
\noLine
\UnaryInfC{}
\noLine
\UnaryInfC{}
\noLine
\UnaryInfC{$A \supset B$}
\AxiomC{}
\noLine
\UnaryInfC{}
\noLine
\UnaryInfC{}
\noLine
\UnaryInfC{}
\noLine
\UnaryInfC{}
\noLine
\UnaryInfC{}
\noLine
\UnaryInfC{$A$}
\RightLabel{\scriptsize{E $\supset$}}
\BinaryInfC{$\boxdot B$}
\end{bprooftree}

\bigskip
\bigskip

\begin{bprooftree}
\AxiomC{$[\neg A^n]$}
\noLine
\UnaryInfC{.}
\noLine
\UnaryInfC{.}
\noLine
\UnaryInfC{.}
\noLine
\UnaryInfC{$\boxdot B$}
\RightLabel{\scriptsize{\{n\}, I $\curlyvee$}}
\UnaryInfC{$A \curlyvee B$}
\end{bprooftree}
\begin{bprooftree}
\AxiomC{}
\noLine
\UnaryInfC{}
\noLine
\UnaryInfC{}
\noLine
\UnaryInfC{}
\noLine
\UnaryInfC{}
\noLine
\UnaryInfC{}
\noLine
\UnaryInfC{$A \curlyvee B$}
\AxiomC{}
\noLine
\UnaryInfC{}
\noLine
\UnaryInfC{}
\noLine
\UnaryInfC{}
\noLine
\UnaryInfC{}
\noLine
\UnaryInfC{}
\noLine
\UnaryInfC{$\neg A$}
\RightLabel{\scriptsize{E $\curlyvee$}}
\BinaryInfC{$\boxdot B$}
\end{bprooftree}
\begin{bprooftree}
\AxiomC{$[\neg B^n]$}
\noLine
\UnaryInfC{.}
\noLine
\UnaryInfC{.}
\noLine
\UnaryInfC{.}
\noLine
\UnaryInfC{$\boxdot A$}
\RightLabel{\scriptsize{\{n\}, I $\curlyvee^*$}}
\UnaryInfC{$A \curlyvee B$}
\end{bprooftree}
\begin{bprooftree}
\AxiomC{}
\noLine
\UnaryInfC{}
\noLine
\UnaryInfC{}
\noLine
\UnaryInfC{}
\noLine
\UnaryInfC{}
\noLine
\UnaryInfC{}
\noLine
\UnaryInfC{$A \curlyvee B$}
\AxiomC{}
\noLine
\UnaryInfC{}
\noLine
\UnaryInfC{}
\noLine
\UnaryInfC{}
\noLine
\UnaryInfC{}
\noLine
\UnaryInfC{}
\noLine
\UnaryInfC{$\neg B$}
\RightLabel{\scriptsize{E $\curlyvee^*$}}
\BinaryInfC{$\boxdot A$}
\end{bprooftree}

\bigskip
\bigskip

\begin{bprooftree}
\AxiomC{}
\noLine
\UnaryInfC{}
\noLine
\UnaryInfC{}
\noLine
\UnaryInfC{}
\noLine
\UnaryInfC{}
\noLine
\UnaryInfC{}
\noLine
\UnaryInfC{$A$}
\RightLabel{\scriptsize{I $\forall$}}
\UnaryInfC{$\forall x A[a/x]$}
\end{bprooftree}
\begin{bprooftree}
\AxiomC{}
\noLine
\UnaryInfC{}
\noLine
\UnaryInfC{}
\noLine
\UnaryInfC{}
\noLine
\UnaryInfC{}
\noLine
\UnaryInfC{}
\noLine
\UnaryInfC{$\forall x A$}
\RightLabel{\scriptsize{E $\forall$}}
\UnaryInfC{$A[x/a]$}
\end{bprooftree}
\begin{bprooftree}
\AxiomC{}
\noLine
\UnaryInfC{}
\noLine
\UnaryInfC{}
\noLine
\UnaryInfC{}
\noLine
\UnaryInfC{}
\noLine
\UnaryInfC{}
\noLine
\UnaryInfC{$A$}
\RightLabel{\scriptsize{I $\exists$}}
\UnaryInfC{$\exists x A[a/x]$}
\end{bprooftree}
\begin{bprooftree}
\AxiomC{$\exists x A$}
\AxiomC{$[A[x/a]^n]$}
\noLine
\UnaryInfC{.}
\noLine
\UnaryInfC{.}
\noLine
\UnaryInfC{.}
\noLine
\UnaryInfC{$B$}
\RightLabel{\scriptsize{\{n\}, E $\exists$}}
\BinaryInfC{$B$}
\end{bprooftree}

\bigskip

\begin{bprooftree}
\AxiomC{}
\noLine
\UnaryInfC{}
\noLine
\UnaryInfC{}
\noLine
\UnaryInfC{}
\noLine
\UnaryInfC{}
\noLine
\UnaryInfC{}
\noLine
\UnaryInfC{$\oslash A$}
\RightLabel{\scriptsize{I $\bigwedge$}}
\UnaryInfC{$\bigwedge x A[a/x]$}
\end{bprooftree}
\quad
\begin{bprooftree}
\AxiomC{}
\noLine
\UnaryInfC{}
\noLine
\UnaryInfC{}
\noLine
\UnaryInfC{}
\noLine
\UnaryInfC{}
\noLine
\UnaryInfC{}
\noLine
\UnaryInfC{$\bigwedge x A$}
\RightLabel{\scriptsize{E $\bigwedge$}}
\UnaryInfC{$\oslash A[x/a]$}
\end{bprooftree}
\quad
\begin{bprooftree}
\AxiomC{}
\noLine
\UnaryInfC{}
\noLine
\UnaryInfC{}
\noLine
\UnaryInfC{}
\noLine
\UnaryInfC{}
\noLine
\UnaryInfC{}
\noLine
\UnaryInfC{$\boxdot \exists x A$}
\RightLabel{\scriptsize{I $\bigvee$}}
\UnaryInfC{$\bigvee x A$}
\end{bprooftree}
\quad
\begin{bprooftree}
\AxiomC{}
\noLine
\UnaryInfC{}
\noLine
\UnaryInfC{}
\noLine
\UnaryInfC{}
\noLine
\UnaryInfC{}
\noLine
\UnaryInfC{}
\noLine
\UnaryInfC{$\bigvee x A$}
\RightLabel{\scriptsize{E $\bigvee$}}
\UnaryInfC{$\boxdot \exists x A$}
\end{bprooftree}

\bigskip

Restrictions on rules {\scriptsize{I $\forall$}} and {\scriptsize{I $\bigwedge$}}: the individual parameter “a” does not occur in any hypothesis on which “a” is dependent.

Restrictions on rule {\scriptsize{E $\exists$}}: the individual parameter “a” does not occur in $\exists x A$, in $B$ or in any hypothesis on which $A[x/a]$ is dependent, except the very formula $A[x/a]$.

New definition for the negation: $\neg A := A \succ \bot$\footnote{Which implication will be used for the definition of negation is irrelevant even with the inclusion of a minimal implication, which further broadens Pereira’s observations in  \cite{8}. We could define the negation as $A \supset \bot$ or $A \to \bot$ and still obtain the same results.}.


We begin interpreting formulas that contain applications of classical inferential methods as distinctive assertions of type $\boxdot A$, and after applying intuitionistic inferential methods we need to adopt the $\oslash A$ format for the conclusion\footnote{A quite interesting aspect of $\boxdot$ is its ability of simultaneously simulating applications of \textit{reductio} and of \textit{EFQ}, since \textit{EFQ} may be considered a special case of \textit{reductio}, as observed by Prawitz in \cite{18} and reiterated by our proof that $\bot \vdash A_c$. Thus, intuitionistic premises are not necessary for the definition of classical assertions, since $\boxdot$ fortunately already cover all the necessary inferences for the characterization of classical logic.}. Likewise, the minimal implication is thus represented as $A \succ B$; the intuitionistic implication is represented as $A \to B$; the classical implication is represented as $A \supset B$; the minimal disjunction is represented as $A \lor B$; the classical disjunction is represented as $A \curlyvee B$; the minimal universal quantifier is represented by $\forall x A$; the intuitionistic existential quantifier is represented by $\bigwedge x A$; the minimal existential quantifier is represented by $\exists x A$ and, finally, the classical existential quantifier is represented by $\bigvee x A$. The remaining constants are shared, although they can still be asserted in a different way using the rules for $\oslash$ and $\boxdot$.

The rules for $\curlyvee$ marked with $*$ are derived; however, its explicit prevision seems to be interesting because it creates a certain parallel with the minimal disjunction in terms of symmetry. The derivation follows the patterns of equivalence proof between the new formulations of the rule for classical disjunction in PE (see section 2.3.1.1). The incorporation of rules for classical connectives is quite interesting, but also optional regardless, since these connectives are equivalent to the assertion of the intuitionistic implication or the assertion of shared connectives preceded by the connective $\boxdot$. Nevertheless, removing intuitionistic connectives would be rather counterproductive, since the relations between  $\oslash$, $\to$ and $\bigwedge$ are not so simple.

We could also define the three implications in another interesting way if we stablish, as assertion conditions, the possibility of deriving a specific assertion of that logical system starting from another specific assertion of that logical system:

\bigskip
\bigskip
\bigskip

\begin{center}
\begin{bprooftree}
\AxiomC{$[\boxdot A^n]$}
\noLine
\UnaryInfC{.}
\noLine
\UnaryInfC{.}
\noLine
\UnaryInfC{.}
\noLine
\UnaryInfC{$\boxdot B$}
\RightLabel{\scriptsize{\{n\}, I $\supset_a$}}
\UnaryInfC{$A \supset B$}
\end{bprooftree}
\begin{bprooftree}
\AxiomC{}
\noLine
\UnaryInfC{}
\noLine
\UnaryInfC{}
\noLine
\UnaryInfC{}
\noLine
\UnaryInfC{}
\noLine
\UnaryInfC{}
\noLine
\UnaryInfC{$A \supset B$}
\AxiomC{}
\noLine
\UnaryInfC{}
\noLine
\UnaryInfC{}
\noLine
\UnaryInfC{}
\noLine
\UnaryInfC{}
\noLine
\UnaryInfC{}
\noLine
\UnaryInfC{$\boxdot A$}
\RightLabel{\scriptsize{E $\supset_a$}}
\BinaryInfC{$\boxdot B$}
\end{bprooftree}

\bigskip
\bigskip
\bigskip

\begin{bprooftree}
\AxiomC{$[\oslash A^n]$}
\noLine
\UnaryInfC{.}
\noLine
\UnaryInfC{.}
\noLine
\UnaryInfC{.}
\noLine
\UnaryInfC{$\oslash B$}
\RightLabel{\scriptsize{\{n\}, I $\to_a$}}
\UnaryInfC{$A \to B$}
\end{bprooftree}
\begin{bprooftree}
\AxiomC{}
\noLine
\UnaryInfC{}
\noLine
\UnaryInfC{}
\noLine
\UnaryInfC{}
\noLine
\UnaryInfC{}
\noLine
\UnaryInfC{}
\noLine
\UnaryInfC{$A \to B$}
\AxiomC{}
\noLine
\UnaryInfC{}
\noLine
\UnaryInfC{}
\noLine
\UnaryInfC{}
\noLine
\UnaryInfC{}
\noLine
\UnaryInfC{}
\noLine
\UnaryInfC{$\oslash A$}
\RightLabel{\scriptsize{E $\to_a$}}
\BinaryInfC{$\oslash B$}
\end{bprooftree}
\end{center}

\bigskip
\bigskip
\bigskip

An equivalence proof of the new formulation of $A \supset B$ can be found in section 2.3.1.1, since this new version is analogous to the definition of rules $\to_2$, which were proven to be equivalent to rule $\to_1$. In the case of the intuitionistic implication, we can briefly prove the equivalence directly using this new system:

\bigskip
\bigskip
\bigskip

\begin{center}
\begin{bprooftree}
\AxiomC{$[A^1]$}
\UnaryInfC{$\Pi^1$}
\UnaryInfC{$\oslash B$}
\RightLabel{\scriptsize{\{1\}, I $\to$}}
\UnaryInfC{$A \to B$}
\end{bprooftree}
$\Rightarrow$
\begin{bprooftree}
\AxiomC{$\oslash A^1$}
\AxiomC{$A^2$}
\UnaryInfC{$\Pi^1$}
\UnaryInfC{$\oslash B$}
\AxiomC{$\bot^3$}
\UnaryInfC{$\oslash B$}
\RightLabel{\scriptsize{\{2\},\{3\}, $E \oslash$}}
\TrinaryInfC{$\oslash B$}
\RightLabel{\scriptsize{\{1\}, I $\to_a$}}
\UnaryInfC{$A \to B$}

\end{bprooftree}

\bigskip
\bigskip
\bigskip

\begin{bprooftree}
\AxiomC{$[\oslash A^1]$}
\UnaryInfC{$\Pi^1$}
\UnaryInfC{$\oslash B$}
\RightLabel{\scriptsize{\{1\}, I $\to_a$}}
\UnaryInfC{$A \to B$}
\end{bprooftree}
$\Rightarrow$
\begin{bprooftree}
\AxiomC{$A^1$}
\UnaryInfC{$\oslash A$}
\UnaryInfC{$\Pi^1$}
\UnaryInfC{$\oslash B$}
\RightLabel{\scriptsize{\{1\}, I$\to$}}
\UnaryInfC{$A \to B$}
\end{bprooftree}

\bigskip
\bigskip
\bigskip

\begin{bprooftree}
\AxiomC{$\Pi^1$}
\UnaryInfC{$A \to B$}
\AxiomC{$\Pi^2$}
\UnaryInfC{$A$}
\RightLabel{\scriptsize{\scriptsize{E $\to$}}}
\BinaryInfC{$\oslash B$}
\end{bprooftree}
$\Rightarrow$
\begin{bprooftree}
\AxiomC{$\Pi^1$}
\UnaryInfC{$A \to B$}
\AxiomC{$\Pi^2$}
\UnaryInfC{$A$}
\UnaryInfC{$\oslash A$}
\RightLabel{\scriptsize{E $\to_a$}}
\BinaryInfC{$\oslash B$}
\end{bprooftree}

\bigskip
\bigskip
\bigskip

\begin{bprooftree}
\AxiomC{$\Pi^1$}
\UnaryInfC{$A \to B$}
\AxiomC{$\Pi^2$}
\UnaryInfC{$\oslash A$}
\RightLabel{\scriptsize{E $\to_a$}}
\BinaryInfC{$\oslash B$}
\end{bprooftree}
$\Rightarrow$
\begin{bprooftree}
\AxiomC{$\Pi^2$}
\UnaryInfC{$\oslash A$}
\AxiomC{$\Pi^1$}
\UnaryInfC{$A \to B$}
\AxiomC{$A^1$}
\RightLabel{$E \to$}
\BinaryInfC{$\oslash B$}
\AxiomC{$\bot^2$}
\UnaryInfC{$\oslash B$}
\RightLabel{\scriptsize{\{1\}, \{2\}}}
\TrinaryInfC{$\oslash B$}
\end{bprooftree}

\end{center}

\bigskip
\bigskip
\bigskip

These equivalences highlight some interesting relations between inferentialist connectives of a logical system and its generalist affirmations, due especially  to the format adopted by the rules of introduction and elimination of the different implications. The use of classical implications with constructive antecedents not only allows us to make weakened assertions of the consequent, as pointed out by Pereira in \cite{8}, but also to obtain these weakened consequents using ecumenical implications along with weakened affirmations of the antecedent, both in the classical and the intuitionistic case. To some extent, these new rules can lead us to the conclusion that there are, in fact, three distinct modalities of \textit{modus ponens}: the classical \textit{modus ponens}  ($\boxdot A, A \supset B \vdash \boxdot B)$, the intuitionistic \textit{modus ponens} ($\oslash A, A \to B \vdash \oslash B)$ and the minimal \textit{modus ponens} ($ A, A \succ B \vdash B)$.

There are at least two possibilities for the characterization of this new logical system. The first one follows the classical perspective and is based on visualizing this new system as a refined version of the natural deduction system for classical logic, similar to the constructive refinement of classical sequent calculus made by Krauss \cite{5}. Such interpretation can be justified by the fact that, as we have seen, every classical derivation can be represented in terms of derivations containing only assertions of type $\boxdot A$, so that assertions of type $\oslash A$ and $A$ could be recognized simply as specific (constructive) forms of asserting the same result $\boxdot A$. And, of course, this redefinition of connectives would be made only so that we could make a syntactic distinction between the quality of the proofs; we would not be “redefining” the classical constants, as suggested by Quine, but only proposing \textit{alternative} constants different from the classical ones for the description of the same phenomenon. This seems to be a productive and acceptable proposal for the proponents of classical reasoning, since this new system apparently describes classical reasoning in a semantically richer way than the classical formalism itself, which is incapable of differentiating constructive from non-constructive proofs\footnote{The value of such endeavor perhaps would be recognized by Quine himself, since he states the following at the end of his book: “Intuitionism is one school of constructivism. More generally, constructivism in mathematics is intolerance of methods that lead
to affirming the existence of things of some sort without showing
how to find one. This is not a sharp definition of constructivism;
there is none, or no unique one. My vague word 'find' could mean
'compute' in the case of a number, and 'construct', in some sense,
in the case of a geometric figure or a set. Now constructivism, in
some such sense, is congenial and admirable. Adherence to constructivist
restraints makes for enhanced understanding of what we manage
to accomplish within those restraints. Moreover, the paradoxes
of set theory put an added premium on constructivism; for what we
accomlplish within its restraints is pretty clearly immune to the threat
of contradiction that lingers outside. \textbf{Even mathematicians who
tolerate and use non-constructive methods recognize that a step
forward has been made when a constructive proof is found for a
theorem that had been proved non-constructively}.” \cite[pgs.~87-88]{11}}.


The second possibility for this characterization follows the intuitionistic perspective, consisting both in a constructive reinterpretation of logical reasoning and in a refinement of intuitionistic constants in Heyting’s system. The distinctions between  Heyting’s intuitionistic system and Johansson’s intuitionistic system start being directly included in the formal system, in a way that we can identify, for instance, if an implication $A \to B$ is being used in the sense of “A is impossible or it is possible to obtain a proof of B starting from A” (Heyting) or in the sense of “It is possible to obtain a proof of B starting from A, regardless of the possibility or impossibility of A” (Johansson). In the first case, we use $A \to B$; in the second, we use $A \succ B$.

Nevertheless, the most radical change comes from the constructive reinterpretation of classical logic. Heyting himself seemed to have had foreseen this possibility, indicating that classical mathematics might someday be accepted by intuitionists if its sense were clarified:

\begin{quote}
    
“FORM. Our discussion has assumed the form of a discussion of
values. I gather from your words that you are ready to acknowledge
the value of other conceptions of mathematics, but that
you claim for your conception a value of its own. Is that right?

INT. Indeed, the only positive contention in the foundation of
mathematics which I oppose is that classical mathematics has a
clear sense; I must confess that I do not understand that. But
even those who maintain that they do understand it might still be
able to grasp our point of view and to value our work.” \cite[pg.~11]{15}
\end{quote}

The solution, implicitly foreseen in the translation results between intuitionistic and classical logic and explicitly shown in the present work, is making intuitionists consider any classical (that is: non-constructive) assertion of $A$ as an intuitionistic assertion of $\neg \neg A$, thus avoiding confusion when making the correspondent semantical distinction.

Classical mathematicians, differently from intuitionists, use the term “proof” in order to characterize two constructively distinct assertions equally: their logic considers as “proof” both “constructive proofs”, which are constructions of mathematical objects, and “non-constructive proofs”, which are constructions demonstrating the \textit{a priori} possibility of construction of the same mathematical object. All this in spite of classical mathematicians admitting that “constructive proofs” possess more interesting features than “non-constructive proofs”, which would suggest a semantic distinction between them. Intuitionists, on the other hand, use the term “proof” only to refer to the first type of assertion; they don't have a specific word for this “proof of possibility”. Even so, this new concept is perfectly definable from the intuitionistic perspective as a “proof of the impossibility of the impossibility”, since the \textit{reductio} is nothing more than the demonstration that the negation of a formula is impossible.

Therefore, both approaches need only recognize this semantic difference and acknowledge the sense in which the term “proof” is being used in order to make coexistence possible, since the classical logician may admit intuitionistic considerations are correct when the term “proof” is interpreted in the restrict sense (even if the restriction is considered unnecessary or improper, as the classical logician accepts both types of assertion) and the intuitionist may admit classical considerations are correct when the term “proof” is interpreted in this broader sense (even if this conceptual extension is considered unnecessary or improper, since it will no longer correspond to the intuitive and restricted sense that the term has for intuitionists).


\section{Potential upcoming studies}

The present work was exclusively dedicated to analyze applications of the ecumenical approach to classical, intuitionistic and minimal logic on the syntactic level, which naturally suggests a possible upcoming sequel with a semantical perspective. Notwithstanding, the new logic defined in the previous section apparently admits a simple and intuitive interpretation based on Kripke’s semantics for minimal logic, which is something that may also be analyzed in the future.

Furthermore, upcoming studies may also address ecumenical systems aimed at the conciliation of other logical systems, as suggested in our exposition of the state of art with respect to Girard’s Linear Logic. Applying ecumenism to different systems might possibly bring us even more information about the ecumenical approach in general, in the same way that the distinction between the inferentialist and the generalist approach brought us to conclusions that we could not obtain while only focusing on the first one.

Future studies may also address the last system we presented, but in a more philosophical and less formal manner. This way, we will be able to analyze in greater depth the new logical connectives presented and identify the precise ways these new constants can be understood.

\section{Conclusion}

Even though logical ecumenism is a contemporary approach that is still rather scarce in the literature, it seems to be especially relevant in a context where pluralism has increasing prominence in the studies of mathematical logic. The development of many current logical systems will naturally lead us to the development of comparative analysis between these many systems, and ecumenism may be used both for clarifying the differences and similarities between each of these logics and for using the obtained information in order to create new integrated logic systems.

This work, intending to deepen the current literature concerning the topic, has shown how Prawitz’s approach for the integration of classical and intuitionistic logic can also be used to create systems that integrate intuitionistic and minimal logic, as well as providing minor contributions to Prawitz’s system with the creation of alternative rules equivalent to those already defined by ecumenical operators of disjunction and implication. These original contributions can be characterized as natural extensions of Prawitz’s work, preserving a certain relation of continuity with the article cited in \cite{7}.

On the other hand, our third contribution, which is the creation of the generalist ecumenical approach, represents much a greater departure from the already established literature, which always seems to converge to the ecumenical approach we call inferentialism. This change of focus, as we have seen, allows us to create distinctive ecumenical systems that are quite characteristic, since the spotlight is then switched from the inferentialist restoration of specific connectives to the generalist retrieval of general inferential rules. And, even though each approach uses a different perspective in order to analyze the ecumenical phenomenon, they are very similar and even equal in many aspects, as we have tried to demonstrate with the results proven in Chapters 2 and 3.

Finally, our work culminates in the creation of the system presented in Section 4.3, which merges elements from the generalist and inferentialist approaches and displays them under a new light. This brand new ecumenical logic integrates classical, intuitionistic, and minimal logic in a single environment and, in addition to possessing the advantages of inferentialism and generalism, also has some interesting features, since we can redefine rules for inferentialist connectives by using the connectives introduced by generalist rules when determining its assertion conditions.

Despite the focus on analyzing interactions between classical, intuitionistic, and minimal logic, the present work aims not only to promote the further development of studies that involve these specific systems, but also to provide resources for studies that aim at the further expansion of the ecumenical literature. Just as the joint analysis of the generalist and inferentialist approach allowed us to create a unified system that contains qualities from both, perhaps its transposition into other contexts will let us create new ecumenical systems that satisfactorily merge many logics by using procedures similar to those we have used.

Therewith, we hope these contributions not only integrate the specific literature of ecumenism involving the three analyzed systems, but also broaden the horizons of logical ecumenism as a whole. They were meant to allow the field to be increasingly expanded, explored, propagated, and deepened in the literature, which would undoubtedly constitute a valuable contribution to the development of logic as a field of knowledge.

  \arial
  \bibliography{tiny}
  \normalfont

\appendix
\chapter{Additional proofs}

A1.

\begin{center}
    \begin{bprooftree}
    \AxiomC{$A^1$}
    \AxiomC{$[\neg A^2]$}
    \BinaryInfC{$\bot$}
    \RightLabel{\scriptsize{\{2\}}}
    \UnaryInfC{$A_c$}
    \end{bprooftree}
\end{center}

\bigskip

\begin{center}
$\Rightarrow$
\begin{bprooftree}
\AxiomC{$[A_c^1]$}
\AxiomC{$[\neg A_c^2]$}
\BinaryInfC{$\bot$}
\RightLabel{\scriptsize{\{2\}}}
\UnaryInfC{$A_c{}_c$}
\RightLabel{\scriptsize{\{1\}}}
\UnaryInfC{$A_c \to A_c{}_c$}
\end{bprooftree}
\qquad \qquad
$\Leftarrow$
\begin{bprooftree}
\AxiomC{$[A^3_c{}_c]$}
\AxiomC{$[\neg A^1]$}
\AxiomC{$[A_c^2]$}
\BinaryInfC{$\bot$}
\RightLabel{\scriptsize{\{2\}}}
\UnaryInfC{$\neg A_c$}
\BinaryInfC{$\bot$}
\RightLabel{\scriptsize{\{1\}}}
\UnaryInfC{$A_c$}
\RightLabel{\scriptsize{\{3\}}}
\UnaryInfC{$A_c{}_c \to A_c$}
\end{bprooftree} 
\end{center}

\bigskip

A3.

\begin{center}
$\Rightarrow$
\begin{bprooftree}
\AxiomC{$[\bot_c^2]$}
\AxiomC{$[\bot^1]$}
\RightLabel{\scriptsize{\{1\}}}
\UnaryInfC{$\neg \bot$}
\BinaryInfC{$\bot$}
\RightLabel{\scriptsize{\{2\}}}
\UnaryInfC{$\bot_c \to \bot$}
\end{bprooftree}
\qquad \qquad
$\Leftarrow$
\begin{bprooftree}
\AxiomC{$[\bot^1]$}
\UnaryInfC{$\bot_c$}
\RightLabel{\scriptsize{\{1\}}}
\UnaryInfC{$\bot \to \bot_c$}
\end{bprooftree} 
\end{center}

\bigskip

A4.

\begin{center}
$\Rightarrow$
    \begin{bprooftree}
    \AxiomC{$[\neg A^1]$}
    \AxiomC{$[\neg \neg A^2]$}
    \BinaryInfC{$\bot$}
    \RightLabel{\scriptsize{\{2\}}}
    \UnaryInfC{$\neg_c A$}
    \RightLabel{\scriptsize{\{1\}}}
    \UnaryInfC{$\neg A \to \neg_c A $}
    \end{bprooftree}
    \qquad \qquad
    $\Leftarrow$
    \begin{bprooftree}
    \AxiomC{$[A^1]$}
    \AxiomC{$[\neg A^2]$}
    \BinaryInfC{$\bot$}
    \RightLabel{\scriptsize{\{2\}}}
    \UnaryInfC{$\neg \neg A$}
    \AxiomC{$[\neg_c A^3]$}
    \BinaryInfC{$\bot$}
    \RightLabel{\scriptsize{\{1\}}}
    \UnaryInfC{$\neg A$}
    \RightLabel{\scriptsize{\{3\}}}
    \UnaryInfC{$\neg_c A \to \neg A$}
    \end{bprooftree}
\end{center}

\bigskip

A5.

\begin{center}
\begin{bprooftree}
\AxiomC{$A \land _c B^3$}
\AxiomC{$[\neg A^2]$}
\AxiomC{$[A \land B^1]$}
\UnaryInfC{$A$}
\BinaryInfC{$\bot$}
\RightLabel{\scriptsize{\{1\}}}
\UnaryInfC{$\neg (A \land B)$}
\BinaryInfC{$\bot$}
\RightLabel{\scriptsize{\{2\}}}
\UnaryInfC{$A_c$}
\end{bprooftree}
\end{center}

\bigskip
\bigskip
\bigskip
\bigskip

A6.

\begin{center}
\begin{bprooftree}
\AxiomC{$A \land _c B^3$}
\AxiomC{$[\neg B^2]$}
\AxiomC{$[A \land B^1]$}
\UnaryInfC{$B$}
\BinaryInfC{$\bot$}
\RightLabel{\scriptsize{\{1\}}}
\UnaryInfC{$\neg (A \land B)$}
\BinaryInfC{$\bot$}
\RightLabel{\scriptsize{\{2\}}}
\UnaryInfC{$B_c$}
\end{bprooftree}
\end{center}

\bigskip

A7.

\begin{center}
\begin{bprooftree}
\AxiomC{$[A^1]$}
\AxiomC{$[B^2]$}
\BinaryInfC{$ A \land B$}
\AxiomC{$[\neg (A \land B)^3]$}
\BinaryInfC{$ \bot$}
\RightLabel{\scriptsize{\{1\}}}
\UnaryInfC{$\neg A$}
\AxiomC{$A_c^4$}
\BinaryInfC{$\bot$}
\RightLabel{\scriptsize{\{2\}}}
\UnaryInfC{$\neg B$}
\AxiomC{$B_c^5$}
\BinaryInfC{$\bot$}
\RightLabel{\scriptsize{\{3\}}}
\UnaryInfC{$A \land_c B$}
\end{bprooftree}
\end{center}

\bigskip

A8.

\begin{center}
    \begin{bprooftree}
    \AxiomC{$[B^1]$}
    \UnaryInfC{$A \to B$}
    \AxiomC{$[\neg (A \to B)^2]$}
    \BinaryInfC{$\bot$}
    \RightLabel{\scriptsize{\{1\}}}
    \UnaryInfC{$\neg B$}
    \AxiomC{$[A_c^3]$}
    \UnaryInfC{$\Pi^1$}
    \UnaryInfC{$B_c$}
    \BinaryInfC{$\bot$}
    \RightLabel{\scriptsize{\{3\}}}
    \UnaryInfC{$\neg A_c$}
    \AxiomC{$[A^4]$}
    \UnaryInfC{$\Pi^{A1}$}
    \UnaryInfC{$A_c$}
    \BinaryInfC{$\bot$}
    \UnaryInfC{$B$}
    \RightLabel{\scriptsize{\{4\}}}
    \UnaryInfC{$A \to B$}
    \AxiomC{$[\neg (A \to B)^2]$}
    \BinaryInfC{$\bot$}
    \RightLabel{\scriptsize{\{2\}}}
    \UnaryInfC{$A \to_c B$}
    \end{bprooftree}
\end{center}

\bigskip

A9.

\begin{center}
\begin{bprooftree}
\AxiomC{$[A \to B^1]$}
\AxiomC{$[A^2]$}
\BinaryInfC{$B$}
\AxiomC{$[\neg B^3]$}
\BinaryInfC{$\bot$}
\RightLabel{\scriptsize{\{2\}}}
\UnaryInfC{$\neg A$}
\AxiomC{$A_c^4$}
\BinaryInfC{$\bot$}
\RightLabel{\scriptsize{\{1\}}}
\UnaryInfC{$\neg (A \to B)$}
\AxiomC{$A \to_c B^5$}
\BinaryInfC{$\bot$}
\RightLabel{\scriptsize{\{3\}}}
\UnaryInfC{$B_c$}
\end{bprooftree}
\end{center}

\bigskip
\bigskip
\bigskip
\bigskip
\bigskip
\bigskip
\bigskip
\bigskip
\bigskip
\bigskip
\bigskip
\bigskip
\bigskip
\bigskip
\bigskip
\bigskip
\bigskip
\bigskip
\bigskip
\bigskip
\bigskip

A10.

\begin{center}
\begin{bprooftree}
\AxiomC{$[\forall x P_c A ^1]$}
\UnaryInfC{$P_c A[x/a]$}
\AxiomC{$[\neg PA[x/a]^2]$}
\BinaryInfC{$\bot$}
\RightLabel{\scriptsize{\{1\}}}
\UnaryInfC{$\neg \forall x P_c A$}
\AxiomC{$\forall_c x P_c A^3$}
\BinaryInfC{$\bot$}
\RightLabel{\scriptsize{\{2\}}}
\UnaryInfC{$P_c A[x/a]$}
\end{bprooftree} 
\end{center}

\bigskip

A11. 

\begin{center}
    \begin{bprooftree}
    \AxiomC{$\Gamma$}
    \UnaryInfC{$\Pi^a_\forall$}
    \UnaryInfC{$P_c A[x/a]$}
    \UnaryInfC{$\forall x P_c A$}
    \AxiomC{$[\neg \forall x P_c A^2]$}
    \BinaryInfC{$\bot$}
    \RightLabel{\scriptsize{\{2\}}}
    \UnaryInfC{$\forall_c x P_c A$}
    \end{bprooftree}
\end{center}

\bigskip

A12. 

\begin{center}
    \begin{bprooftree}
    \AxiomC{$\bot^1$}
    \AxiomC{$[\neg A^2]$}
        \RightLabel{\scriptsize{\{2\}}}
    \BinaryInfC{$A_c$}
    \end{bprooftree}
\end{center}

\bigskip

A13.

\begin{center}
    \begin{bprooftree}
    \AxiomC{$[\neg_c A^1]$}
    \UnaryInfC{$\Pi^1$}
    \UnaryInfC{$\bot$}
    \RightLabel{\scriptsize{\{1\}}}
    \UnaryInfC{$\neg (\neg_c A)$}
    \AxiomC{$\neg A^2$}
    \UnaryInfC{$\Pi^{A4}_\Rightarrow$}
    \UnaryInfC{$\neg_c A$}
    \BinaryInfC{$\bot$}
    \RightLabel{\scriptsize{\{2\}}}
    \UnaryInfC{$A_c$}
    \end{bprooftree}
\end{center}

\bigskip

A14.

\begin{center}
    \begin{bprooftree}
    \AxiomC{$A^1$}
    \RightLabel{\scriptsize{$I_i$}}
    \UnaryInfC{$A_i$}
    \end{bprooftree}
\end{center}

\bigskip

A15.

\begin{center}
$\Rightarrow$
\begin{bprooftree}
\AxiomC{$[A_i^1]$}
\RightLabel{$I_i$}
\UnaryInfC{$A_i{}_i$}
\RightLabel{\scriptsize{$\{1\}$}}
\UnaryInfC{$A_i \to A_i{}_i$}
\end{bprooftree}
\qquad \qquad
$\Leftarrow$
\begin{bprooftree}
\AxiomC{$[A_i{}_i^1]$}
\AxiomC{$[A_i^2]$}
\AxiomC{$[\bot^3]$}
\RightLabel{$I_i$}
\UnaryInfC{$A_i$}
\RightLabel{\scriptsize{\{2\},\{3\}, $E_i$}}
\TrinaryInfC{$A_i$}
\RightLabel{\scriptsize{\{1\}}}
\UnaryInfC{$A_i{}_i \to A_i$}
\end{bprooftree} 
\end{center}

\bigskip

A16.

\begin{center}
$\Rightarrow$
\begin{bprooftree}
\AxiomC{$[\bot_i^1]$}
\AxiomC{$[\bot^2]$}
\AxiomC{$[\bot^3]$}
\RightLabel{\scriptsize{\{2\},\{3\}, $E_i$}}
\TrinaryInfC{$\bot$}
\RightLabel{\scriptsize{\{1\}}}
\UnaryInfC{$\bot_i \to \bot$}
\end{bprooftree}
\qquad \qquad
$\Leftarrow$
\begin{bprooftree}
\AxiomC{$[\bot^1]$}
\RightLabel{$I_i$}
\UnaryInfC{$\bot_i$}
\RightLabel{\scriptsize{\{1\}}}
\UnaryInfC{$\bot \to \bot_i$}
\end{bprooftree} 
\end{center}

\bigskip

A17.

\begin{center}
$\Rightarrow$
    \begin{bprooftree}
    \AxiomC{$[\neg A^1]$}
    \RightLabel{$I_i$}
    \UnaryInfC{$\neg_i A$}
    \RightLabel{\scriptsize{\{1\}}}
    \UnaryInfC{$\neg A \to \neg_i A$}
    \end{bprooftree}
    \qquad \qquad
    $\Leftarrow$
\begin{bprooftree}
\AxiomC{$[\neg_i A^1]$}
\AxiomC{$[\neg A^2]$}
\AxiomC{$[\bot^3]$}
\UnaryInfC{$\neg A$}
\RightLabel{\scriptsize{\{2\},\{3\}, $E_i$}}
\TrinaryInfC{$\neg A$}
\RightLabel{\scriptsize{\{1\}}}
\UnaryInfC{$\neg_i A \to \neg A$}
\end{bprooftree} 
\end{center}

\bigskip
\bigskip
\bigskip

A18.

\begin{center}
\begin{bprooftree}
\AxiomC{$A_i \land_i B_i^1$}
\AxiomC{$[A_i \land B_i]^2$}
\UnaryInfC{$A_i$}
\AxiomC{$[\bot]^3$}
\UnaryInfC{$A_i$}
\RightLabel{\scriptsize{\{2\},\{3\}, $E_i$}}
\TrinaryInfC{$A_i$}
\end{bprooftree}
\end{center}

\bigskip

\bigskip

A19.

\begin{center}
\begin{bprooftree}
\AxiomC{$A_i \land_i B_i^1$}
\AxiomC{$[A_i \land B_i]^2$}
\UnaryInfC{$B_i$}
\AxiomC{$[\bot]^3$}
\UnaryInfC{$B_i$}
\RightLabel{\scriptsize{\{2\},\{3\}, $E_i$}}
\TrinaryInfC{$B_i$}
\end{bprooftree}
\end{center}

\bigskip

A20.

\begin{center}
\begin{bprooftree}
\AxiomC{$A_i^1$}
\AxiomC{$B_i^2$}
\BinaryInfC{$A_i \land B_i$}
\UnaryInfC{$A_i \land_i B_i$}
\end{bprooftree}
\end{center}

\bigskip

A21.

\begin{center}
    \begin{bprooftree}
    \AxiomC{$[A_i^1]$}
    \UnaryInfC{$\Pi^2$}
    \UnaryInfC{$B_i$}
    \RightLabel{\scriptsize{\{1\}}}
    \UnaryInfC{$A_i \to B_i$}
    \RightLabel{\scriptsize{$I_i$}}
    \UnaryInfC{$A_i \to_i B_i$}
    \end{bprooftree}
\end{center}

\bigskip

A22.

\begin{center}
    \begin{bprooftree}
    \AxiomC{$A_i \to_i B_i^1$}
    \AxiomC{$[A_i \to B_i^2]$}
    \AxiomC{$A_i^3$}
    \BinaryInfC{$B_i$}
    \AxiomC{$[\bot^4]$}
    \UnaryInfC{$B_i$}
\RightLabel{\scriptsize{\{2\},\{4\}, $E_i$}}
    \TrinaryInfC{$B_i$}
    \end{bprooftree}
\end{center}

\bigskip

A23.

\begin{center}
    \begin{bprooftree}
    \AxiomC{$A_i$}
    \UnaryInfC{$A_i \lor B_i$}
        \RightLabel{\scriptsize{$I_i$}}
    \UnaryInfC{$A_i \lor_i B_i$}
    \end{bprooftree}
\end{center}

\bigskip
\bigskip
\bigskip
\bigskip
\bigskip
\bigskip
\bigskip
\bigskip
\bigskip

A24.

\begin{center}
    \begin{bprooftree}
    \AxiomC{$B_i$}
    \UnaryInfC{$A_i \lor B_i$}
        \RightLabel{\scriptsize{$I_i$}}
    \UnaryInfC{$A_i \lor_i B_i$}
    \end{bprooftree}
\end{center}

\bigskip

A25.

\begin{center}
    \begin{bprooftree}
    \AxiomC{$\Gamma$}
    \UnaryInfC{$\Pi^1$}
    \UnaryInfC{$A_i \lor_i B_i$}
    \AxiomC{$[A_i \lor B_i^3]$}
    \AxiomC{$[A_i^1]$}
    \UnaryInfC{$\Pi^2$}
    \UnaryInfC{$C_i$}
    \AxiomC{$[B_i^2]$}
    \UnaryInfC{$\Pi^3$}
    \UnaryInfC{$C_i$}
    \RightLabel{\scriptsize{\{1\},\{2\}}}
    \TrinaryInfC{$C_i$}
    \AxiomC{$[\bot^4]$}
    \UnaryInfC{$C_i$}
        \RightLabel{\scriptsize{\{3\},\{4\}, $E_i$}}
    \TrinaryInfC{$C_i$}
    \end{bprooftree}
\end{center}

\bigskip

A26.

\begin{center}
    \begin{bprooftree}
    \AxiomC{$P_ia$}
    \UnaryInfC{$\exists x P_ix$}
        \RightLabel{\scriptsize{$I_i$}}
    \UnaryInfC{$\exists_i x P_ix$}
    \end{bprooftree}
\end{center}

\bigskip

A27.

\begin{center}
    \begin{bprooftree}
    \AxiomC{$\Gamma$}
    \UnaryInfC{$\Pi^1$}
    \UnaryInfC{$\exists_i x P_ix$}
    \AxiomC{$[\exists x P_ix^2]$}
    \AxiomC{$[P_ia^1]$}
    \UnaryInfC{$\Pi^2$}
    \UnaryInfC{$C_i$}
    \RightLabel{\scriptsize{\{1\}}}
    \BinaryInfC{$C_i$}
    \AxiomC{$[\bot^3]$}
    \RightLabel{$I_i$}
    \UnaryInfC{$C_i$}
    \RightLabel{\scriptsize{\{2\},\{3\}, $E_i$}}
    \TrinaryInfC{$C_i$}
    \end{bprooftree}
\end{center}

\bigskip

A28.

\begin{center}
    \begin{bprooftree}
    \AxiomC{$\Gamma$}
    \UnaryInfC{$\Pi^1$}
    \UnaryInfC{$P_ia$}
    \UnaryInfC{$\forall x P_ix$}
    \RightLabel{\scriptsize{$I_i$}}
    \UnaryInfC{$\forall_i x P_ix$}
    \end{bprooftree}
\end{center}

\bigskip

A29.

\begin{center}
    \begin{bprooftree}
    \AxiomC{$\forall_i x P_ix^1$}
    \AxiomC{$[\forall x P_ix^2]$}
    \UnaryInfC{$P_ia$}
    \AxiomC{$[\bot^3]$}
    \UnaryInfC{$P_ia$}
    \RightLabel{\scriptsize{\{2\},\{3\}, $E_i$}}
    \TrinaryInfC{$P_ia$}
    \end{bprooftree}
\end{center}

\bigskip

A30.

\begin{center}
    \begin{bprooftree}
    \AxiomC{$\bot$}
    \RightLabel{\scriptsize{$I_i$}}
    \UnaryInfC{$A_i$}
    \end{bprooftree}
\end{center}

\end{document}